\PassOptionsToPackage{hyphens}{url}
\documentclass[11pt,letterpaper]{article}
\usepackage[T1]{fontenc}
\usepackage{amsmath,amssymb,amsthm,mathtools}
\usepackage{newtxtext,newtxmath}
\usepackage{microtype}
\usepackage[margin=1in,headheight=14pt,headsep=18pt,footskip=30pt]{geometry}
\usepackage{array,booktabs,float,enumitem,needspace}
\usepackage{algorithm,algpseudocode}
\usepackage{caption}
\usepackage{natbib}
\usepackage{xcolor}
\definecolor{linkblue}{HTML}{174A83}
\usepackage[colorlinks=true,allcolors=linkblue,bookmarksnumbered=true,bookmarksdepth=3]{hyperref}
\usepackage[nameinlink,noabbrev]{cleveref}
\hypersetup{
  pdftitle={GOAL: Cost-aware Generated-Output Acquisition with Local Gating for M-Estimation},
  pdfauthor={Lingfeng Lyu, Jiahui Xie, Zitong Han, Mingshuo Liu, Siqi Li, Doudou Zhou}
}

\setlist[enumerate]{nosep,labelsep=.5em,leftmargin=*}
\allowdisplaybreaks
\newcommand{\shorttitle}{GOAL for M-Estimation}
\newcommand{\headeright}{Preprint}
\usepackage{fancyhdr}
\fancyheadoffset{0pt}
\makeatletter
\renewcommand{\@maketitle}{%
  \par\noindent\rule{\linewidth}{1.6pt}\par
  \vspace{9pt}
  {\centering\LARGE\bfseries\@title\par}
  \vspace{4pt}
  \noindent\rule{\linewidth}{1.6pt}\par
  \vspace{12pt}
  {\centering\@author\par}
  \vspace{10pt}}
\makeatother

\newtheorem{theorem}{Theorem}[section]
\newtheorem{proposition}[theorem]{Proposition}
\newtheorem{corollary}[theorem]{Corollary}
\newtheorem{lemma}[theorem]{Lemma}
\newtheorem{assumption}[theorem]{Condition}
\theoremstyle{definition}
\newtheorem{definition}[theorem]{Definition}
\theoremstyle{remark}
\newtheorem{remark}[theorem]{Remark}
\newtheorem{example}[theorem]{Example}

\crefname{assumption}{condition}{conditions}
\Crefname{assumption}{Condition}{Conditions}
\crefname{algorithm}{algorithm}{algorithms}
\Crefname{algorithm}{Algorithm}{Algorithms}

\newcommand{\sharedcref}[1]{\AddToHook{env/#1/begin}{\crefalias{theorem}{#1}}}
\sharedcref{proposition}\sharedcref{corollary}\sharedcref{lemma}\sharedcref{assumption}
\sharedcref{definition}\sharedcref{remark}\sharedcref{example}

\newcommand{\E}{\mathbb E}
\newcommand{\Pbb}{\mathbb P}
\newcommand{\R}{\mathbb R}
\newcommand{\Var}{\operatorname{Var}}
\newcommand{\Cov}{\operatorname{Cov}}
\newcommand{\tr}{\operatorname{tr}}
\newcommand{\diag}{\operatorname{diag}}
\newcommand{\wh}{\widehat}
\newcommand{\wt}{\widetilde}
\newcommand{\calA}{\mathcal A}
\newcommand{\calC}{\mathcal C}

\newcommand{\calS}{\mathcal S}
\newcommand{\calN}{\mathcal N}
\newcommand{\norm}[1]{\left\lVert #1\right\rVert}
\newcommand{\abs}[1]{\left\lvert #1\right\rvert}
\newcommand{\argmax}{\operatorname*{arg\,max}}
\newcommand{\dto}{\xrightarrow{d}}
\newcommand{\pto}{\xrightarrow{p}}
\newcommand{\ind}{\mathbf 1}

\title{GOAL: Cost-aware Generated-Output Acquisition\\
  with Local Gating for M-Estimation}
\author{%
  \textbf{Lingfeng Lyu}$^{1\dagger}$\quad
  \textbf{Jiahui Xie}$^{1\dagger}$\quad
  \textbf{Zitong Han}$^{2}$\quad
  \textbf{Mingshuo Liu}$^{3}$\quad
  \textbf{Siqi Li}$^{4}$\quad
  \textbf{Doudou Zhou}$^{1\ast}$\\[7pt]
  \small
  $^{1}$Department of Statistics and Data Science, National University of Singapore, Singapore\\[1pt]
  $^{2}$School of Management, University of Science and Technology of China, China\\[1pt]
  $^{3}$Department of Biomedical Data Science, Stanford University, United States\\[1pt]
  $^{4}$Centre for Biomedical Data Science, Duke-NUS Medical School, Singapore}
\date{}

\begin{document}
\maketitle
\begingroup
  \renewcommand{\thefootnote}{\fnsymbol{footnote}}
  \footnotetext[2]{Lingfeng Lyu and Jiahui Xie contributed equally to this work and share first authorship.}
  \footnotetext[1]{Address for correspondence: Doudou Zhou, Department of Statistics and Data Science, National University of Singapore, Block S16, 6 Science Drive 2, Singapore 117546. \href{mailto:ddzhou@nus.edu.sg}{ddzhou@nus.edu.sg}}
\endgroup

\begin{abstract}
Pretrained models and other reusable systems generate outputs for a large sample, whereas the response is observed only for a small labeled subset. These outputs are obtained on demand under a budget and need not predict the response, so the analyst must decide which to acquire, where to trust them, and how to combine them. We propose GOAL (cost-aware Generated-Output Acquisition with Local gating), which answers these questions with a single criterion for smooth M-estimation. Outputs enter the estimating function as control variates, gated by selectors that down-weight them where they are unreliable, and each affordable set of gated outputs is ranked by its inferential value, which measures asymptotic variance reduction after optimal weighting. This criterion rewards alignment with the target and discounts redundancy, and under optimal weighting no set is asymptotically less precise than labeled-only estimation for any linear combination of parameters. We estimate this value from labeled data, search these sets exactly or greedily, and show that the cross-fitted estimator is asymptotically normal provided the selected set and its weights converge to a fixed limit. Simulations and applications with object detectors and satellite products show the largest gains when outputs are complementary or vary in reliability.

\end{abstract}

\section{Introduction}\label{sec:introduction}
Many scientific and social studies collect raw covariates, such as images or text, on a large sample but observe the response on only a small subset.
Pretrained models and other reusable systems can now generate outputs from these covariates on demand.
For example, geospatial models transform satellite imagery into flood, crop, and land-cover products \citep{jakubik2023geospatial}; vision models identify and count wild animals in camera-trap images \citep{norouzzadeh2018camera}; and language models return stance and topic annotations for text in policy research \citep{gilardi2023annotation}.
These outputs are cheaper and faster to obtain than human labels, but they still cost money or computing time, and the same observation can often be processed by several systems with different costs.
A survey site, for instance, is covered by several satellite land-cover products built from different numbers of satellite measurements, and an image can be processed by detectors with different running times.
With a limited budget, the analyst must decide which outputs to acquire.
Unlike the auxiliary variables of survey sampling or semi-supervised inference, which are fixed before the analysis, these outputs are produced by actions that the analyst chooses and pays for.

A generated output may predict the response, as a detector's person count does, or measure a related quantity, such as a tree-cover fraction that serves as a proxy for surveyed woodland.
It may also include a confidence score or an assigned land-cover class.
Even a direct prediction may be biased or miscalibrated, and using it in place of the response can invalidate inference \citep{wang2020correcting,motwani2023revisiting}.
Prediction-powered inference \citep[PPI;][]{angelopoulos2023ppi} and its extensions use a small labeled sample to correct the estimate built from the outputs, so that inference remains valid whatever their quality.
These methods leave open two decisions, namely where each output should be used and which outputs are worth acquiring.
An output may be accurate on some observations and noisy on others, and down-weighting it there can improve efficiency.
How much an output adds also depends on the outputs already acquired, not only on its accuracy and cost.
An accurate or expensive output may add little to cheaper ones already in hand, for example when the systems share training data, whereas a less accurate one may capture variation that the others miss.
In the simulation of Section~\ref{sec:sim_action_selection}, two specialist outputs together reduce the variance about as much as one generalist of equal cost when used on every observation, but about three times as much when each specialist is used only where it is accurate, so the better choice of outputs depends on where they are used, and the two decisions should be made together.

In this paper, we propose GOAL, a framework for cost-aware Generated-Output Acquisition with Local gating in smooth M-estimation.
We observe a labeled sample $\{(X_i,Y_i)\}_{i=1}^n$ and an unlabeled sample $\{\wt X_u\}_{u=1}^N$, and the target $\theta_0$ solves $\E\{\psi_\theta(X,Y)\}=0$ for a smooth estimating function $\psi_\theta$, such as $\psi_\theta=Y-\theta$ for a mean.
Each \emph{action} $a$ in a library $\mathcal A$, such as running a detector or retrieving a satellite product, turns a covariate $X$ into an output $H_a$ at a known cost per observation, and a score map converts the output, together with $X$, into a quantity aligned with $\psi_\theta$.
A \emph{selector}, which may read both the covariates and the output, then down-weights this quantity on observations where the output is unreliable.
We run every candidate action on the labeled sample, treating this cost as fixed, and a budget $B$ caps the deployment cost per unlabeled observation.
We then choose a \emph{design}, that is, a set of actions to deploy, each with one selector, and, as in PPI, add to the estimating function the difference between the unlabeled and labeled means of their features, multiplied by a weight matrix $\Lambda$ (Section~\ref{sec:method}).

We make both decisions with a single criterion, the \emph{inferential value} of a design.
The value measures the reduction in the asymptotic variance of the estimator that the design guarantees when $\Lambda$ is set to its ridge-regularized optimum (Section~\ref{sec:oracle_design}).
Because the value is computed from the gated features, a new action is credited only with the alignment with the estimating function that its gated feature adds to those already chosen, not with its accuracy in predicting the response.
With this $\Lambda$, every design is asymptotically at least as precise as labeled-only estimation for every linear combination of $\theta_0$, however poor its outputs.
We estimate the value from labeled data and maximize it over affordable designs, exactly for small libraries and greedily for larger ones (Section~\ref{sec:algorithm}).
Because exact search compares estimated values, the design it finds falls short of the best affordable design by at most twice the largest error in these estimates, which vanishes as the labeled sample grows (Section~\ref{sec:theory}).
Cross-fitting keeps the learned design from biasing the estimating~function.

When the control variates fitted in different folds stabilize to a common limit, the cross-fitted estimator is asymptotically normal with a consistent sandwich variance estimator, and learning the design has no first-order cost (Section~\ref{sec:inference}).
We evaluate GOAL in simulations (Section~\ref{sec:simulations}) and in two applications (Section~\ref{sec:real_applications}): in COCO, four pretrained detectors help estimate the mean number of people per image, and in LUCAS, six satellite land-cover products help estimate the protected-area coefficient in a woodland regression.
In every setting, GOAL has the lowest RMSE among the competing methods.
The gains are largest in COCO, where at the two larger budgets its RMSE is 11--20\% below that of the strongest competitor and less than half that of labeled-only estimation.

\subsection{Related work}\label{sec:related_work}
Model-assisted survey sampling and augmented estimating equations for missing data add to an estimator a mean-zero correction built from auxiliary variables \citep{sarndal1992modelassisted,robins1994estimation}, and semi-supervised inference extends this idea to means, regression coefficients, and general M-estimands \citep{chakrabortty2018semisupervised,zhang2019semisupervised,song2024mestimation}.
PPI applies the same principle to predictions from machine learning models, and recent work characterizes when such corrections are efficient \citep{xu2025unified,lee2026optimality}, but in all of this work the auxiliary variables are given in advance.

Existing PPI methods differ in how given predictions enter the correction.
One direction refines how predictions are weighted or recalibrated, from a scalar weight in PPI++ to coordinatewise and matrix weights in PSPA and PDC, a recalibrated score in RePPI, and ridge-regularized post-hoc regression when labels are scarce \citep{angelopoulos2023ppiplus,miao2025pspa,gan2024pdc,ji2025reppi,eyre2025ridge}.
Another lets the use of a prediction vary across the covariate space: FPPI learns where a fixed prediction is reliable, and StratPPI tunes it within strata \citep{xu2026fppi,fisch2024stratified}.
A third combines several supplied predictions through global weights, as in SADA, PPI-MOE, and SPI+ \citep{shan2026sada,gu2026moe,chen2025surrogate}.
Each direction takes the predictions as given and decides only how to use them, so none of them asks whether local use changes which outputs are worth acquiring.

Work on costs has mostly concerned labels, as in active statistical inference and related multiwave sampling designs, which decide which observations to label within a budget \citep{zrnic2024active,li2025robustasi,ma2026opal,marksanglin2025sampling,kluger2026multiwave,chen2025surrogate}.
We instead take the labeled sample as given and spend the budget on generated outputs, so the two approaches are complementary.
The work closest to ours allocates a budget across sources of different cost, as in cost-optimal AI evaluation, MultiPPI, and AM-PPI \citep{angelopoulos2025costoptimal,cowenbreen2026multiprediction,brawand2026amppi} and, outside PPI, in multifidelity and approximate control-variate estimation \citep{peherstorfer2016multifidelity,gorodetsky2020control}.
These methods decide how many, or which, observations each source should evaluate, as when AM-PPI assigns each observation a subset of predictors. None of them, however, adjusts the contribution of an acquired output according to what the output itself shows, as GOAL's selectors do with confidence scores, assigned land-cover classes, or extreme~counts.

\section{Problem setup}\label{sec:method}
Consider a set of labeled observations $\{(X_i,Y_i)\}_{i=1}^n$ drawn independently from an unknown, fixed population $P_{XY}$, where $X_i\in\mathcal X$ and $Y_i\in\mathcal Y\subseteq\R^{d_Y}$.
Independently, let $\{\wt X_u\}_{u=1}^N$ be unlabeled draws from the covariate marginal $P_X$, with $r_n=n/N\to r\in[0,\infty)$.
The target parameter $\theta_0\in\Theta\subseteq\R^p$ is a locally unique solution of
\begin{equation}
 \Psi(\theta):=\E\{\psi_\theta(X,Y)\}=0,
 \label{eq:target}
\end{equation}
where the estimating function $\psi_\theta:\mathcal X\times\mathcal Y\to\R^p$ is, for example, $Y-\theta$ for mean estimation or $X(Y-X^{\mathsf T}\theta)$ for least-squares regression.

Each system or pipeline that the analyst may run, such as the detectors and satellite products of Section~\ref{sec:introduction}, is an \emph{action} $a$ in a finite library $\mathcal A$.
Applied to a covariate $X$, action $a$ returns an output $H_a\in\mathcal H_a$ at a known cost $\kappa_a>0$ per observation.
The output need not be a prediction of $Y$ and may be a related quantity or a structured vector that includes, for instance, a confidence score or an assigned class.

We introduce the score map $\Gamma_{a,\theta}:\mathcal X\times\mathcal H_a\to\R^{d_a}$, which transforms the output into the form of the target estimating function.
When $H_a$ contains a prediction $\wh Y_a$ of $Y$, a natural score map replaces $Y$ by $\wh Y_a$ in the estimating function, as in the example below and our regression applications.
Like the regressors in a linear model, the score map is specified by the analyst in advance.
Learning it would be a representation-learning problem, which the small labeled sample cannot support.
The labels are better spent on learning which outputs to use, where to trust each one and how to combine them.

The reliability of an output varies across observations and cannot be checked on the unlabeled observations, where the response is missing.
We therefore let $Z_a\equiv Z_a(X,H_a)\in\mathcal Z_a$ be a quantity computed from the covariates and the output that indicates where the output is likely to be reliable, such as a confidence score, an assigned class or a few covariates.
The selector $g_a:\mathcal Z_a\to[0,1]$ uses $Z_a$ to down-weight the transformed output on observations where the output is likely to be unreliable.
Unlike the score map, the selector is chosen with the labels, so $Z_a$ should be low-dimensional enough for the small labeled sample to show where the output is reliable.
Restricting the gate to $[0,1]$ makes it a measure of how much the output is trusted on each observation and leaves the scale and sign of its contribution to $\Lambda$.
Applying the score map and the selector gives the feature $\Phi_{(a,g_a),\theta}(X,H_a)=g_a(Z_a)\Gamma_{a,\theta}(X,H_a)\in\R^{d_a}$.

\begin{example}
    Let $Y\in\R$ and $X=(1,X_1)^{\mathsf T}$, and let action \(a\) return $H_a=(\widehat{Y}_a,Z_a)$, where \(\widehat Y_a\) is a prediction of \(Y\) and \(Z_a\in[0,1]\) is a confidence measure.
    The score map is $\Gamma_{a,\theta}=X(\wh Y_a-X^{\mathsf T}\theta)\in\R^2$.
    Applying the selector $g_a(z)=\ind\{z\ge0.9\}$ to $Z_a$ gives the feature $\Phi_{(a,g_a),\theta}(X,H_a)=\ind\{Z_a\ge0.9\}\,X(\wh Y_a-X^{\mathsf T}\theta)$, so the action contributes only on observations where it reports high confidence.
\end{example}

Since one action is always coupled with a selector, we define the configuration $c=(a,g_a)$. The selector of action $a$ is chosen from a finite set $\mathcal G_a^{\rm fin}$ of candidate gates, either prespecified or fitted from labeled observations (Section~\ref{sec:honest}), so that only finitely many designs need to be valued and compared. In both cases, $\mathcal G_a^{\rm fin}$ contains the constant gate $g_a\equiv1$, so leaving an output ungated is always an option.
Let $\calC=\bigcup_{a\in\calA}\{(a,g_a):g_a\in\mathcal G_a^{\rm fin}\}$ collect all available action--selector pairs. A design $S\subseteq\calC$ contains at most one configuration $(a,g_a)$ for each action $a$. Each configuration inherits the cost of its action, $\kappa_c=\kappa_a$, and the cost of a design is $\kappa(S)=\sum_{c\in S}\kappa_c$.
Write $H_{a,i}$ for the output of action $a$ on the labeled covariate $X_i$, and $\wt H_{a,u}$ for its output on the unlabeled covariate $\wt X_u$. We collect them as $H_i=(H_{a,i})_{a\in\calA}$ and $\wt H_u=(\wt H_{a,u})_{a\in\calA}$, set $O_i=(X_i,H_i)$ and $\wt O_u=(\wt X_u,\wt H_u)$, and write $O=(X,H)$ with $H=(H_a)_{a\in\calA}$ for a generic copy. Given a design $S$, define $\Phi_{S,\theta}(O)\in\R^{d_S}$ by stacking $\{\Phi_{(a,g_a),\theta}(X,H_a)\}_{(a,g_a)\in S}$, where $d_S=\sum_{(a,g_a)\in S}d_a$. For a fixed weight $\Lambda\in\R^{p\times d_S}$, the target parameter $\theta_0$ is then estimated by a local root of the augmented estimating function,
\begin{equation}
 \wh\Psi_{S,\Lambda}(\theta)
 =\frac1n\sum_i\psi_\theta(X_i,Y_i)
 +\Lambda\left\{\frac1N\sum_u\Phi_{S,\theta}(\wt O_u)
                 -\frac1n\sum_i\Phi_{S,\theta}(O_i)\right\}.
 \label{eq:augmented_score}
\end{equation}
Because each action is applied in the same way to labeled and unlabeled covariates and its output carries no information about the response beyond the covariates (Condition~\ref{cond:sampling}), the labeled and unlabeled feature means have the same expectation, and $\E\wh\Psi_{S,\Lambda}(\theta)=\Psi(\theta)$ whenever the expectations exist.
The condition fails, for example, when a system has been trained on the labeled observations.
Our primary task is then to optimize the design $S$ and the weight $\Lambda$ subject to $\kappa(S)\le B$, where $B$ caps the deployment cost per unlabeled observation; only the actions in $S$ are evaluated on the unlabeled sample. Every candidate action is also run once on the labeled observations, and this exploration cost does not depend on the design, so we treat it as a fixed overhead.

\section{Oracle design: weights and inferential value}\label{sec:oracle_design}

\subsection{Variance criterion for designs}\label{sec:criterion}
We first study the design problem at the population level.
Fix a design $S$, write $\psi_0=\psi_{\theta_0}(X,Y)$ and $\Phi_{S,0}=\Phi_{S,\theta_0}(O)$ for brevity, and suppose that the data have finite second moments.
By standard M-estimation theory, the labeled-only estimator $\wh\theta$ based on $\{(X_i,Y_i)\}_{i=1}^n$ satisfies
\begin{align*}
    \sqrt{n}(\wh\theta-\theta_0)=\frac{-A_0^{-1}}{\sqrt{n}}\sum_{i=1}^n\psi_{\theta_0}(X_i,Y_i)+o_p(1),\quad A_0=\E\dot\psi_{\theta_0}.
\end{align*}
So its asymptotic covariance is $A_0^{-1}\operatorname{Var}(\psi_{0})A_0^{-\mathsf T}$. The asymptotic covariance of the augmented estimating function $\sqrt n\,\wh\Psi_{S,\Lambda}(\theta_0)$ in \eqref{eq:augmented_score} has the form 
\begin{equation}
 \Omega_S(\Lambda)=\Var(\psi_0-\Lambda\Phi_{S,0})+r\Var(\Lambda\Phi_{S,0}),
 \label{eq:omega}
\end{equation}
where the first term is contributed by the labeled observations after subtracting the control variate $\Lambda\Phi_{S,0}$, whereas the second term is from the unlabeled observations. Hence, the regular root of \eqref{eq:augmented_score} has asymptotic covariance $A_0^{-1}\Omega_S(\Lambda)A_0^{-\mathsf T}$.

Since designs generally cannot be ranked by their resulting covariance matrices, 
we use a fixed positive semidefinite matrix $W$ that turns the matrix-valued precision of a design into a scalar reflecting the parameter directions of interest. Put $W_0=A_0^{-\mathsf T}WA_0^{-1}$. Then the trace $\tr\{W_0\Omega_S(\Lambda)\}$ is the weighted parameter variance: the $p\times p$ identity matrix $W=I_p$ weights coordinates equally, while $W=\ell\ell^{\mathsf T}$ targets a fixed linear combination $\ell^{\mathsf T}\theta_0$, $\ell\in\R^p\setminus\{0\}$. For $\rho>0$, consider the ridge risk
\begin{equation}
 Q_{\rho,W}(S,\Lambda)=\tr\{W_0\Omega_S(\Lambda)\}
                   +(1+r)\rho\tr(W_0\Lambda\Lambda^{\mathsf T}).
 \label{eq:ridge_risk}
\end{equation}
Here we introduce the ridge $\rho$ to stabilize weights when features are nearly redundant or their covariance is singular. Because the penalty depends on the units of the features, we standardize each feature coordinate to unit variance at $\theta_0$, as is usual in ridge regression, and keep writing $\Phi_{S,0}$ for the standardized feature (Supplement Section~\ref{supp:scaling}). The factor $1+r$ matches the coefficient of $\Var(\Lambda\Phi_{S,0})$ in the expansion of $\Omega_S(\Lambda)$ in \eqref{eq:omega}. Choosing the design and its weight therefore becomes the nested problem of minimizing the ridge risk \eqref{eq:ridge_risk} over $S$ and $\Lambda$,
\begin{equation}\label{eq:oracle_problem}
    \min_{S\in\mathcal{S}_B}\min_{\Lambda}Q_{\rho,W}(S,\Lambda),
\end{equation}
where $\mathcal{S}_B:=\left\{S\subseteq\calC:
  \sum_{c\in S}\kappa_c\le B,\;
  \sum_{g_a\in\mathcal G_a^{\rm fin}}\ind\{(a,g_a)\in S\}\le1
  \text{ for all }a\right\}$ is the collection of feasible designs under budget $B$.

\subsection{Oracle weight and inferential value}\label{sec:oracle}
\begin{definition}[Oracle weight and inferential value]
    Let $C_S=\Cov(\psi_0,\Phi_{S,0})$ and $\Sigma_{SS}=\Var(\Phi_{S,0})$.
    Over all weight matrices $\Lambda\in\R^{p\times d_S}$, the unrestricted oracle weight and the regularized inferential value are
\begin{align}
 \Lambda^\star_{S,\rho}=(1+r)^{-1}C_S(\Sigma_{SS}+\rho I)^{-1},\quad 
 V_{\rho,W}(S)=\tr\{W_0C_S(\Sigma_{SS}+\rho I)^{-1}C_S^{\mathsf T}\}.
 \label{eq:oracle_value}
\end{align}
\end{definition}

\begin{proposition}[Oracle identity]\label{prop:oracle}
Suppose $\psi_0$ and $\Phi_{S,0}$ have finite second moments, $A_0$ is nonsingular, and $W\succeq0$, $W\ne0$.
For every feasible $S\in\mathcal{S}_B$ and $\Lambda\in\R^{p\times d_S}$,
\begin{equation}
 \begin{aligned}
 Q_{\rho,W}(S,\Lambda)
 &=\tr\{W_0\Var(\psi_0)\}\\
 &\quad +(1+r)\tr\{W_0(\Lambda-\Lambda^\star_{S,\rho})
 (\Sigma_{SS}+\rho I)(\Lambda-\Lambda^\star_{S,\rho})^{\mathsf T}\}\\
 &\quad -\frac{V_{\rho,W}(S)}{1+r}.
 \end{aligned}
 \label{eq:completed_quadratic}
\end{equation}
Thus, $\Lambda^\star_{S,\rho}$ minimizes $Q_{\rho,W}(S,\cdot)$, the set of minimizers is $\{\Lambda^\star_{S,\rho}+\Delta:W_0\Delta=0\}$, so the minimizer is unique when $W$ is positive definite. Moreover, $V_{\rho,W}(\varnothing)=0$ and $V_{\rho,W}(S)\le V_{\rho,W}(S')$ for feasible designs $S\subseteq S'$, so $V_{\rho,W}$ is nonnegative.
\end{proposition}
\Cref{prop:oracle} splits the oracle problem \eqref{eq:oracle_problem} into two layers. In the inner layer, the optimal weight has a closed-form expression $\Lambda^\star_{S,\rho}$, and this solution does not involve $W$.
The same expansion shows that $\Lambda^\star_{S,\rho}$ minimizes the penalized covariance $\Omega_S(\Lambda)+(1+r)\rho\Lambda\Lambda^{\mathsf T}$ in the positive semidefinite order, so it is optimal for every parameter direction simultaneously, and $W$ matters only when designs are compared. Substituting $\Lambda^\star_{S,\rho}$ gives 
\begin{equation}
  \min_{\Lambda}Q_{\rho,W}(S,\Lambda)
  =\tr\{W_0\Var(\psi_0)\}-\frac{V_{\rho,W}(S)}{1+r},
  \label{eq:profiled}
\end{equation}
so the outer layer reduces to the oracle design problem
\begin{equation}
  S^\star_B\in\argmax_{S\in\calS_B}V_{\rho,W}(S).
  \label{eq:oracle_design}
\end{equation}
Thus, the best affordable design is the one with largest inferential value, and Section \ref{sec:algorithm} develops two search strategies for this problem.

The inferential value shows how alignment and overlap trade off when a new configuration is added. For $c\notin S$ with $S\cup\{c\}\in\calS_B$, write $M_S=\Sigma_{SS}+\rho I$, $C_c=\Cov(\psi_0,\Phi_{c,0})$, $\Sigma_{Sc}=\Cov(\Phi_{S,0},\Phi_{c,0})=\Sigma_{cS}^{\mathsf T}$, and
\[
  \wt C_c=C_c-C_SM_S^{-1}\Sigma_{Sc},
  \quad
  \wt M_c=\Sigma_{cc}+\rho I-\Sigma_{cS}M_S^{-1}\Sigma_{Sc}.
\]
The block inverse of $\Sigma_{S\cup\{c\},S\cup\{c\}}+\rho I$ gives
\begin{equation}
 \delta(c\mid S):=V_{\rho,W}(S\cup\{c\})-V_{\rho,W}(S)
 =\tr\{W_0\wt C_c\wt M_c^{-1}\wt C_c^{\mathsf T}\}.
 \label{eq:marginal_value}
\end{equation}
As $\rho\to0$, $\wt C_c$ and $\wt M_c-\rho I$ become the covariance between $\psi_0$ and the residual of $\Phi_{c,0}$ after linear projection on $\Phi_{S,0}$, and the variance of that residual. A new configuration is therefore valued by the alignment with the estimating function that it adds beyond the already selected features, not by its predictive accuracy alone.

For mean estimation with $\psi_\theta=Y-\theta$, $W=1$, $\rho=0$, and nonsingular $\Sigma_{SS}$, we have $V_{0,1}(S)=\Var(Y)R_S^2$, where $R_S^2$ is the squared multiple correlation between $Y$ and $\Phi_{S,0}$, so the marginal value in \eqref{eq:marginal_value} is $\Var(Y)(R_{S\cup\{c\}}^2-R_S^2)$. Since the outputs carry no information about $Y$ beyond $X$, no design can explain more of $\Var(Y)$ than $\E(Y\mid X)$ does. The same ceiling holds in general.
\begin{proposition}[Efficiency bound]\label{prop:efficiency_bound}
Under the conditions of \Cref{prop:oracle} and \Cref{cond:sampling}, every design $S$ and every $\rho>0$ satisfy
\[
 V_{\rho,W}(S)\le V^\ast_W:=\tr\bigl[W_0\Var\{\E(\psi_0\mid X)\}\bigr].
\]
\end{proposition}
The oracle-weighted control variate is a function of $O=(X,H)$, and $\E(\psi_0\mid O)=\E(\psi_0\mid X)$ because $H$ and $Y$ are conditionally independent given $X$, so no design can remove more of $\psi_0$ than $\E(\psi_0\mid X)$ does. By \eqref{eq:profiled}, the bound corresponds to the weighted asymptotic variance $\tr[W_0\{\Var(\psi_0)-\Var\{\E(\psi_0\mid X)\}/(1+r)\}]$, which is the semiparametric efficiency bound for $\theta_0$ when $n$ labeled observations and $N$ unlabeled covariates are available \citep{chakrabortty2018semisupervised,zhang2019semisupervised,xu2025unified}. By \eqref{eq:oracle_weighted_safety} below, the oracle-weighted estimator of a design therefore attains at least the fraction $V_{\rho,W}(S)/V^\ast_W$ of the largest possible reduction in weighted asymptotic variance.

\subsection{Oracle safety}\label{sec:safety}
\begin{theorem}[Oracle safety]\label{cor:oracle_safety}
Under the conditions of Proposition~\ref{prop:oracle}, it holds
\begin{equation}
 \Omega_S(\Lambda^\star_{S,\rho})
 =\Var(\psi_0)-\frac{1}{1+r}C_S(\Sigma_{SS}+\rho I)^{-1}(\Sigma_{SS}+2\rho I)(\Sigma_{SS}+\rho I)^{-1}C_S^{\mathsf T}
 \preceq\Var(\psi_0),
 \label{eq:oracle_safety}
\end{equation}
and
\begin{equation}
 \tr\{W_0\Omega_S(\Lambda^\star_{S,\rho})\}
 =\tr\{W_0\Var(\psi_0)\}-\frac{V_{\rho,W}(S)}{1+r}
 -\frac{\rho}{1+r}\tr(W_0C_S(\Sigma_{SS}+\rho I)^{-2}C_S^{\mathsf T}).
 \label{eq:oracle_weighted_safety}
\end{equation}
Here $\preceq$ is the positive semidefinite order.
\end{theorem}
By \eqref{eq:oracle_safety}, whatever design is selected and however poor its outputs, the oracle-weighted estimator is at least as precise as the labeled-only estimator for every linear combination of $\theta_0$, and this holds for every ridge level $\rho>0$. Equation~\eqref{eq:oracle_weighted_safety} shows that $V_{\rho,W}(S)/(1+r)$ is a guaranteed reduction of the weighted asymptotic variance itself, not only of the penalized criterion. Maximizing this value is therefore a conservative way of maximizing precision.

Because the oracle weight does not involve $W$, \Cref{cor:oracle_safety} holds for every $W$, including a singular one such as $W=\ell\ell^{\mathsf T}$ with $p>1$.
This choice can concentrate the budget on $\ell^{\mathsf T}\theta_0$ without making any other linear combination less precise than under labeled-only estimation.

\subsection{Joint choice of actions and selectors}\label{sec:joint}
The oracle design problem \eqref{eq:oracle_design} chooses the actions and their selectors jointly. A natural two-step alternative first decides which actions to acquire, either by ungated value or by adding actions of smallest mean squared error $\E(Y-H_a)^2$ within the budget, and then chooses a selector for each acquired action. This subsection shows that such a two-step choice can lose almost all of the inferential value that the joint choice attains.

For mean estimation ($\psi_\theta=Y-\theta$, $W=1$), write $X=(X_0,Z)$ with $Z$ independent of $(X_0,Y)$, so $m(X)=\E(Y\mid X)=\E(Y\mid X_0)$ and $V^\ast_1=v:=\Var\{m(X)\}>0$ (\Cref{prop:efficiency_bound}). All actions share $Z_a=Z$, whose range is partitioned into $K\ge2$ disjoint measurable regions $R_1,\ldots,R_K$, each of probability at most $\pi_{\max}<1$.
The library contains $K$ specialists of unit cost and one generalist of cost $K$, with outputs
\[
 H_k=m(X)+\sigma_k(Z)U_k\quad(k=1,\ldots,K),\qquad H_0=m(X)+\sigma_gU_0,
\]
where $U_0,\ldots,U_K$ have mean zero and unit variance and are independent of each other and of $(X,Y)$, and $\sigma_k(Z)\le\sigma_s$ on $R_k$ and $\sigma_k(Z)\ge\sigma_b$ elsewhere.
Suppose each action uses $\Gamma_a=H_a$, the budget is $B=K$, the selector candidates are functions of $Z$ with values in $[0,1]$, and $\ind\{Z\in R_k\}$ is always included for specialist $k$.
Designs are compared by $V_{0,1}(S)=\lim_{\rho\downarrow0}V_{\rho,1}(S)$, which equals $\Var(Y)R_S^2$ when $\Sigma_{SS}$ is nonsingular.

\begin{theorem}[Cost of choosing actions before selectors]\label{thm:joint}
In the setting above,
\begin{enumerate}[label=(\roman*)]
\item With constant gates, the generalist has value $v^2/(v+\sigma_g^2)$, and the $K$ specialists have value at most $Kv^2/\{(1-\pi_{\max})\sigma_b^2\}$ jointly.
\item With the selectors $\ind\{Z\in R_k\}$, the $K$ specialists have value at least $v^2/(v+\sigma_s^2)$ jointly.
\item With any of its selector candidates, the generalist has value at most $v^2/\sigma_g^2$.
\end{enumerate}
Consequently, if $\sigma_b^2>K(v+\sigma_g^2)/(1-\pi_{\max})$, a two-step choice by either criterion acquires only the generalist and attains value at most $v^2/\sigma_g^2$, whereas the oracle design attains at least $v^2/(v+\sigma_s^2)$, a fraction at least $v/(v+\sigma_s^2)$ of $V^\ast_1$. The ratio of the two values is at most $(v+\sigma_s^2)/\sigma_g^2$, which tends to zero as $\sigma_g\to\infty$.
\end{theorem}
Outside its own region, a specialist's noise swamps its signal, so the specialists look worse than the generalist by either ungated criterion. With the selectors $\ind\{Z\in R_k\}$, each specialist contributes only where it is accurate, whereas no selector can help the generalist, whose noise is the same everywhere. The same conclusion holds at a fixed $\rho>0$ for the centered score maps $\Gamma_{a,\theta}=H_a-\theta$: the condition on $\sigma_b^2$ gains a factor $1+\rho$, and the bound $(v+\sigma_s^2)/\sigma_g^2$ on the ratio is unchanged (Supplement \Cref{cor:supp_joint_ridge}). The setting of \Cref{sec:sim_action_selection} has this structure with $K=2$, although its $\sigma_b$ does not meet the condition of the theorem. Supplement \Cref{supp:joint} gives the proofs and extends the theorem to estimating functions that are affine in the response, such as those of linear and logistic regression.

\section{Empirical design and cross-fitting}\label{sec:algorithm}

The oracle design problem \eqref{eq:oracle_design} maximizes $V_{\rho,W}$ over $\mathcal{S}_{B}$. The empirical implementation replaces $V_{\rho,W}$ by a training-sample analog, selects a feasible set and its weight on the training data, and evaluates the estimating function on held-out data. Section~\ref{sec:emp_value} describes the empirical inferential value and the budgeted search, Section~\ref{sec:honest} constructs the selector candidates, and Section~\ref{sec:crossfitting} describes the sample splitting and the cross-fitted estimator.

\subsection{Empirical inferential value estimation and budgeted search}\label{sec:emp_value}

Consider a valuation sample of $m$ labeled observations, independent of the observations used to fit selector candidates (Section~\ref{sec:crossfitting} describes how the labeled sample is split). Let $\wt\theta_m$ be a pilot estimator of $\theta_0$ and define the sample covariance matrices at $\wt\theta_m$ by $\wh C_{S,m}=\wh\Cov_m(\psi_{\wt\theta_m},\Phi_{S,\wt\theta_m})$ and $\wh\Sigma_{SS,m}=\wh\Var_m(\Phi_{S,\wt\theta_m})$. Put $\wh A_m=m^{-1}\sum_i\dot\psi_{\wt\theta_m}(X_i,Y_i)$ and $\wh W_m=\wh A_m^{-\mathsf T}W\wh A_m^{-1}$, with $\wh W_m=0$ when $\wh A_m$ is singular. The empirical inferential value is the plug-in analogue of \eqref{eq:oracle_value},
\begin{equation}
 \wh V_{\rho,W,m}(S)=\tr\{\wh W_m\wh C_{S,m}
        (\wh\Sigma_{SS,m}+\rho I)^{-1}\wh C_{S,m}^{\mathsf T}\}.
 \label{eq:empirical_value}
\end{equation}

To implement the search for an optimal design over $\mathcal{S}_B$ by \eqref{eq:empirical_value}, we consider two cases. Exact selection searches the entire feasible family of $\calS_B$, whereas greedy search adds one feasible configuration at a time.

\par\addvspace{6pt}\noindent\textbf{Exact selection.}
The \textit{exact budgeted empirical optimizer} is defined by
\begin{equation}
  \wh S^{\rm ex}_{B,m}\in\argmax_{S\in\calS_B}\wh V_{\rho,W,m}(S).
  \label{eq:exact}
\end{equation}
Exact search is practical for small action and selector libraries. When several designs attain the same best inferential value, it returns the cheapest, or the one with the fewest configurations. 

\par\addvspace{6pt}\noindent\textbf{Greedy search.}
For larger libraries, let $\wh s_m=\tr\{\wh W_m\wh\Var_m(\psi_{\wt\theta_m})\}$ estimate the weighted asymptotic variance of the labeled-only estimator. Let $\calC_B(S)=\{c\notin S:S\cup\{c\}\in\calS_B\}$ be the set of feasible additions to $S$, and let $\wh\delta_m(c\mid S)$ be the empirical counterpart of the marginal value $\delta(c\mid S)$ in \eqref{eq:marginal_value}. For a tolerance $\tau\ge0$, a configuration $c\in\calC_B(S)$ is eligible for addition to $S$ if $\wh\delta_m(c\mid S)/\wh s_m>\tau$, where the marginal value divided by $\wh s_m$ makes $\tau$ free of the units of the target.  If $\wh s_m=0$, no configuration is eligible. The eligible set is denoted by $\wh\calC_{B,\tau}(S)$. 

Initializing the empty design $\wh S_0=\wh S^{\rm val}_0=\varnothing$, we consider two greedy paths. The first adds the configuration with the largest estimated gain per unit cost,
\begin{equation}
 \wh c_t\in\argmax_{c\in\wh\calC_{B,\tau}(\wh S_{t-1})}\frac{\wh\delta_m(c\mid\wh S_{t-1})}{\kappa_c},
 \label{eq:greedy}
\end{equation}
and the second adds one with the largest absolute gain,
\begin{equation}
 \wh c^{\,\rm val}_t\in\argmax_{c\in\wh\calC_{B,\tau}(\wh S^{\rm val}_{t-1})}\wh\delta_m(c\mid\wh S^{\rm val}_{t-1}).
 \label{eq:greedy_absolute}
\end{equation}
Eligibility is recomputed after each addition. Each path stops when no eligible configuration remains, and Greedy returns the end point with larger estimated inferential value, denoted by $\wh S^{\rm gr}_{B,\tau,m}$. The first path favors economical gains, whereas the second can retain a valuable expensive action. This two-path strategy follows a familiar budgeted-search idea \citep{khuller1999budgeted,leskovec2007cost}.
The applications use $\tau=2\nu/m$, a choice motivated by Mallows' $C_p$ \citep{mallows1973} and discussed in Supplement Section~\ref{supp:greedy_details}, where $\nu$ is the number of weight coefficients that a configuration adds per target coordinate, and $\nu=1$ when a configuration adds one scalar weight, as in Section~\ref{sec:real_lucas}.

\subsection{Selector candidates}\label{sec:honest}

Both search rules need a finite set of selector candidates for each action, which can be prespecified or fitted from labeled observations.

One construction, used in the simulations of Section~\ref{sec:simulations}, builds the gates from the fitted prediction error of each action.
For a response-prediction action with prediction $\wh Y_a$, we fit $q_a(z)\approx\E\{(Y-\wh Y_a)^2\mid Z_a=z\}$ on the construction sample (Section~\ref{sec:crossfitting}), so a large value of $q_a(Z_a)$ marks an observation where the action is expected to be inaccurate.
Threshold gates $\ind\{q_a(z)\le t\}$ keep the output only where the fitted error is at most $t$, for a few quantiles $t$ of the fitted errors.
Soft gates $\exp\{-\eta\,\wt q_a(z)\}$ keep every observation and give less weight where the fitted error is larger, where $\wt q_a\in[0,1]$ rescales $q_a$ between two of its quantiles and $\eta>0$ takes a few fixed values.
These gates and the constant gate form the selector candidates of action $a$ (Supplement Section~\ref{supp:sim_selectors}).

\subsection{Sample splitting and cross-fitting}\label{sec:crossfitting}
The labeled sample serves three purposes, namely fitting the selector candidates, valuing and choosing the design and its weight, and evaluating the estimating function.
A gate valued on the observations used to fit it looks better than it is, and a design chosen on the observations that enter the estimating function biases the correction.
We therefore adapt cross-prediction-powered inference \citep{zrnic2024crossppi} by partitioning the labeled and unlabeled observations into $K$ balanced outer folds $I_k$ and $J_k$, with sizes $n/K+O(1)$ and $N/K+O(1)$, and splitting each labeled training complement further as $I_k^c=\mathcal{F}_k\mathbin{\dot\cup}\mathcal{V}_k$, where $\mathbin{\dot\cup}$ denotes disjoint union.
The construction part $\mathcal F_k$ fits the pilot estimator of Section~\ref{sec:emp_value} and the selector candidates, and the valuation part $\mathcal V_k$ computes \eqref{eq:empirical_value}, chooses the design $\wh S_k$ and estimates its ridge weight $\wh\Lambda_k$.
When the selector candidates are prespecified or fitted without responses, as in Section~\ref{sec:real_coco}, they cannot overfit the responses, so no inner split is needed and $\mathcal V_k=I_k^c$.
The held-out folds then give the fold-$k$ estimating function
\begin{equation}
\wh\Psi_k(\theta)=\frac{1}{|I_k|}\sum_{i\in I_k}\psi_\theta(X_i,Y_i)
    +\wh\Lambda_k\left\{
       \frac{1}{|J_k|}\sum_{u\in J_k}\Phi_{\wh S_k,\theta}(\wt O_u)
       -\frac{1}{|I_k|}\sum_{i\in I_k}\Phi_{\wh S_k,\theta}(O_i)
    \right\}.
    \label{eq:fold_score}
\end{equation}
and the cross-fitted estimator $\wh\theta_{\rm cf}$ is a local root of $\wh\Psi_{\rm cf}(\theta)=K^{-1}\sum_k\wh\Psi_k(\theta)$.
Each labeled observation thus enters the final estimating function exactly once, and no labeled response is used both to fit the selector candidates and to choose the design.
Algorithm~\ref{alg:crossfit} summarizes the procedure.

\begin{algorithm}[t]
\caption{Cross-fitted GOAL (cost-aware Generated-Output Acquisition with Local gating)}\label{alg:crossfit}
\begin{algorithmic}[1]
\State \textbf{Input:} labeled data with cached candidate-action outputs; unlabeled covariates; costs, candidate rules, $B$, $W$, $\rho$, search mode, tolerance rule, and folds $(I_k,J_k)$.
\For{$k=1,\ldots,K$}
\State\label{step:cf_split}\label{step:cf_construct} On $\mathcal{F}_k$, fit a pilot $\wt\theta_k$ and finite selector candidates.
If the candidate selectors are prespecified or use no responses, use $\mathcal V_k=I_k^c$ and fit the pilot and any output-only thresholds there.
\State\label{step:cf_scale} At the pilot, estimate coordinate scales on $\mathcal{F}_k$ (or on $\mathcal V_k$ when $\mathcal{V}_k=I_k^c$).
Freeze thresholds and scales and standardize features for all remaining steps of this fold.
\State\label{step:cf_select} On $\mathcal V_k$, let $m=|\mathcal V_k|$, compute \eqref{eq:empirical_value}, and select $\wh S_k$ by Exact or the two-path Greedy rule with tolerance $\tau(m)$.
\State\label{step:cf_weight} On the same valuation sample, set
$\wh\Lambda_k=(1+r_n)^{-1}\wh C_{\wh S_k,-k}(\wh\Sigma_{\wh S_k\wh S_k,-k}+\rho I)^{-1}$.
The subscript $-k$ denotes these training estimates.
\State\label{step:cf_evaluate} Query the selected actions only on $J_k$, use cached outputs on $I_k$, and form the held-out estimating function \eqref{eq:fold_score}.
\EndFor
\State Solve $\wh\Psi_{\rm cf}(\theta)=K^{-1}\sum_k\wh\Psi_k(\theta)=0$ locally and report $\wh\theta_{\rm cf}$ with covariance \eqref{eq:sandwich} divided by~$n$.
\end{algorithmic}
\end{algorithm}

Let $\mathscr F_{-k}$ be the $\sigma$-field generated by the construction and valuation observations of fold $k$, their cached outputs, and any randomness used to fit the rule.
Then $\wh S_k$ and $\wh\Lambda_k$ are $\mathscr F_{-k}$-measurable, whereas both held-out folds are independent of $\mathscr F_{-k}$, so
\begin{equation}
 \E\{\wh\Psi_k(\theta_0)\mid\mathscr F_{-k}\}=0.
 \label{eq:conditional_centering}
\end{equation}
Learning the design and its weight therefore adds no bias to the estimating function, even in finite samples.

The feature scales estimated in Step~\ref{step:cf_scale} can change which design is selected but not the centering \eqref{eq:conditional_centering}, because they are fixed before the held-out folds are used. For a restricted weight class, such as the scalar blocks of Section~\ref{sec:real_lucas}, Steps~\ref{step:cf_select} and~\ref{step:cf_weight} use the value and minimizer of \eqref{eq:ridge_risk} over that class (Supplement Section~\ref{supp:general_oracle}).

\section{Theoretical guarantees}\label{sec:theory}

\begin{assumption}[Sampling and action validity]\label{cond:sampling}
The labeled augmented observations $(X_i,Y_i,H_i)$ are independent and identically distributed, with $(X_i,Y_i)\sim P_{XY}$ and $H_i\mid X_i,Y_i\overset d=H_i\mid X_i$.
Independently, the unlabeled observations $(\wt X_u,\wt H_u)$ are independent draws from the corresponding $(X,H)$ marginal.
As $n,N\to\infty$, $r_n=n/N\to r\in[0,\infty)$.
The action library and costs, budget $B$ and feature dimensions, matrix $W\succeq0$, and ridge $\rho>0$ are always fixed.
\end{assumption}

\Needspace{4\baselineskip}
\begin{assumption}[Local M-estimation regularity]\label{cond:score}
The point $\theta_0$ is interior to $\Theta$ and is the unique zero of $\Psi$ in an open neighborhood $\calN$.
The estimating function $\psi_\theta$ is continuously differentiable on $\calN$.
There are random envelopes $F_\psi,L_\psi$ with finite fourth moments such that, almost surely, for all $\theta,\theta'\in\calN$,
\begin{gather*}
 \sup_{\theta\in\calN}\{\|\psi_\theta\|_2+\|\dot\psi_\theta\|_{\rm F}\}\le F_\psi,\quad \|\psi_\theta-\psi_{\theta'}\|_2+
 \|\dot\psi_\theta-\dot\psi_{\theta'}\|_{\rm F}
 \le L_\psi\|\theta-\theta'\|_2.
\end{gather*}
The Jacobian $A_0=\E\dot\psi_{\theta_0}$ is nonsingular, and the pilot satisfies $\wt\theta_m\pto\theta_0$.
\end{assumption}

\begin{assumption}[Feature regularity and bounded candidate size]\label{cond:feature}
The candidate library contains at most a fixed number $M_0<\infty$ of configurations.
Uniformly over its feasible designs, $\Phi_{S,\theta}$ is continuously differentiable on $\calN$, and, almost surely,
\begin{gather*}
 \sup_{S\in\calS_B,\,\theta\in\calN}
 \{\|\Phi_{S,\theta}\|_2+\|\dot\Phi_{S,\theta}\|_{\rm F}\}\le F_\Phi,\\
 \sup_{S\in\calS_B}\{
 \|\Phi_{S,\theta}-\Phi_{S,\theta'}\|_2+
 \|\dot\Phi_{S,\theta}-\dot\Phi_{S,\theta'}\|_{\rm F}\}
 \le L_\Phi\|\theta-\theta'\|_2.
\end{gather*}
For prespecified features, $F_\Phi,L_\Phi$ have finite fourth moments.
For training-fitted features, the bounds hold conditional on their fitting observations, with conditional fourth moments bounded in probability, uniformly over the fixed number of folds.
Norms of a fitted feature are evaluated on an independent draw from the $(X,H)$ marginal.
\end{assumption}

Condition~\ref{cond:sampling} guarantees that the labeled and unlabeled feature averages have the same population mean and gives the common feature law needed for centering.
Condition~\ref{cond:score} supplies local identification and a stable linearization, and no global compactness of $\Theta$ is assumed.
Condition~\ref{cond:feature} controls empirical moments uniformly over a bounded number of designs. Discontinuous gates in $Z_a$ are allowed because smoothness here concerns $\theta$, with the fitted gate frozen.
These conditions control three sources of error.
Pilot error perturbs the estimated covariances, valuation error arises from estimating inferential value, and selection error grows with the number of feasible designs being compared. The fixed bound $M_0$ keeps this comparison finite uniformly in the sample size.

\subsection{Value estimation and search guarantees}
Let $\Delta_m=\sup_{S\in\calS_B}|\wh V_{\rho,W,m}(S)-V_{\rho,W}(S)|$ be the uniform value-estimation error. The following theorem bounds $\Delta_m$ and translates it into a regret bound for exact selection.
\begin{theorem}[Inferential value estimation and exact-selection regret]\label{thm:exact}\hfill\break
Under Conditions~\ref{cond:sampling}--\ref{cond:feature}, for a prespecified finite collection of feature maps,
\begin{equation}
 \Delta_m=O_p\{\|\wt\theta_m-\theta_0\|_2+m^{-1/2}\}=o_p(1).
 \label{eq:uniform_rate}
\end{equation}
On every event $\{\Delta_m\le\varepsilon\}$, for $\varepsilon\ge0$, the exact empirical optimizer satisfies
\begin{equation}
 V_{\rho,W}(\wh S^{\rm ex}_{B,m})
 \ge V_{\rho,W}(S^{\rm b})-2\varepsilon
 \quad\text{for every }S^{\rm b}\in\calS_B.
 \label{eq:exact_regret}
\end{equation}
In particular, its regret relative to $S_B^\star$ has the order in \eqref{eq:uniform_rate}.
\end{theorem}

Under bounded envelopes, a high-probability version of \eqref{eq:uniform_rate} shows that the valuation error grows with $\{\log|\mathcal{S}_B|/m\}^{1/2}$, so a larger budget or a finer selector library, which enlarges $\mathcal{S}_B$, also enlarges this error (Supplement Sections~\ref{supp:localized_rate} and~\ref{supp:selector}).

When the selector candidates and feature scales are fitted on an independent construction sample, \Cref{thm:exact} holds conditionally on that sample and compares the selected design with the best design in the realized library. For the clipped gates of Section~\ref{sec:real_coco}, whose thresholds are computed on the valuation sample, \eqref{eq:uniform_rate} still holds if the thresholds converge at rate $m^{-1/2}$ (Supplement Section~\ref{supp:quantile_gates}).

\begin{theorem}[Greedy stopping guarantee]\label{thm:greedy}
Let $\varepsilon\ge0$, let $\wh\tau\ge0$ be any possibly data-dependent tolerance, and let $\wh S$ be the end point of either greedy path defined in Section~\ref{sec:emp_value}.
On $\{\Delta_m\le\varepsilon\}$, every feasible addition $c\in\calC_B(\wh S)$ satisfies
\begin{equation}
 V_{\rho,W}(\wh S\cup\{c\})-V_{\rho,W}(\wh S)
 \le\wh\tau\wh s_m+2\varepsilon,
 \label{eq:near_stationary}
\end{equation}
where $\wh s_m=\tr\{\wh W_m\wh\Var_m(\psi_{\wt\theta_m})\}$. The same bound holds for the returned end point $\wh S^{\rm gr}_{B,\wh\tau,m}$.
\end{theorem}
This theorem certifies that up to estimation error, no single feasible addition to the terminal design offers substantial population gain. The bound is deterministic on $\{\Delta_m\le\varepsilon\}$ and holds for whatever value $\wh\tau$ takes, so a tolerance tuned on the valuation sample does not invalidate it.

\subsection{Inference after adaptive design}\label{sec:inference}\label{sec:inference_stabilized}

Let $\wh h_{k,\theta}=\wh\Lambda_k\Phi_{\wh S_k,\theta}$ denote the control variate fitted for fold $k$. In ordinary cross-fitting, a labeled observation evaluated in one fold also helps fit the control variates of the other folds. The fold estimating functions in \eqref{eq:fold_score} are therefore dependent, even though each is centered given its own training data by \eqref{eq:conditional_centering}. This dependence is asymptotically negligible when the fitted control variates converge to a common limit.
Designs with equal inferential value but different control variates can keep being selected distinctly across folds, and the average of the fold estimating functions $\wh \Psi_{\rm cf}(\theta)$ then need not be asymptotically Gaussian.
The following condition requires the fitted control variate of every fold, and its derivative, to approach a fixed function near $\theta_0$.

\begin{samepage}
\begin{assumption}[Stabilization of the fitted control variate]\label{cond:design}
There is a deterministic, continuously differentiable function $h^\circ_\theta(O)\in\R^p$ on a neighborhood $\calN_0\subseteq\calN$ of $\theta_0$, such that $h^\circ_\theta$ and $\dot h^\circ_\theta$ have finite fourth-moment envelopes and
\begin{gather*}
 \max_{1\le k\le K}\left[
 \left\|\sup_{\theta\in\calN_0}\|\wh h_{k,\theta}-h^\circ_\theta\|_2\right\|_{L_2}
 +\left\|\sup_{\theta\in\calN_0}\|\dot{\wh h}_{k,\theta}-\dot h^\circ_\theta\|_{\rm F}\right\|_{L_2}
 \right]\pto0,\\*
 \max_{1\le k\le K}\left\|\sup_{\theta\in\calN_0}
 \{\|\wh h_{k,\theta}\|_2+\|\dot{\wh h}_{k,\theta}\|_{\rm F}\}\right\|_{L_4}=O_p(1).
\end{gather*}
For each fold these conditional $L_q$ norms, $q=2,4$, integrate an independent draw $O$ conditional on $\mathscr F_{-k}$: for a scalar random function $f$, $\|f\|_{L_q}=\{\E(|f(O)|^q\mid\mathscr F_{-k})\}^{1/q}$.
The displayed suprema are inside that expectation.
\end{assumption}
\end{samepage}

For a fixed finite candidate collection, \Cref{cond:design} holds in two cases (Supplement Section~\ref{supp:stabilization}). In the first, the folds recover a common design, as when exact selection has a unique population optimum or the empirical greedy paths eventually follow the population paths. In the second, which covers our default tolerance $2\nu/m$, the selected designs may differ across folds only in configurations that receive zero limiting weight. Neither case covers designs with equal population value but different control variates, between which the selection can keep switching as the training sample changes.

\begin{theorem}[Cross-fitted M-estimation]\label{thm:crossfit}
Suppose Conditions~\ref{cond:sampling}, \ref{cond:score}, \ref{cond:feature}, and~\ref{cond:design} hold and $K$ is fixed.
Suppose there is a compact convex neighborhood $\mathcal K_0\subset\calN_0$ of $\theta_0$ such that a root $\wh\theta_{\rm cf}$ of $\wh\Psi_{\rm cf}$ lies in $\mathcal K_0$ with probability tending to one.
Then $\wh\theta_{\rm cf}\pto\theta_0$ and
\begin{equation}
 \sqrt n(\wh\theta_{\rm cf}-\theta_0)
 =-A_0^{-1}\sqrt n\,\wh\Psi^\circ(\theta_0)+o_p(1)
 \dto N(0,\Sigma^\circ),
 \label{eq:crossfit_clt}
\end{equation}
where
\begin{gather*}
 \wh\Psi^\circ(\theta)=\frac1n\sum_i\{\psi_\theta(X_i,Y_i)-h^\circ_\theta(O_i)\}
                  +\frac1N\sum_u h^\circ_\theta(\wt O_u),\\
 \Sigma^\circ=A_0^{-1}\Omega^\circ A_0^{-\mathsf T},\quad
 \Omega^\circ=\Var(\psi_0-h^\circ_{\theta_0})+r\Var(h^\circ_{\theta_0}).
\end{gather*}
\end{theorem}
Thus fitting the control variate has no first-order cost when the stabilization condition holds. If $h^\circ_\theta=\Lambda^\star_{S^\circ,\rho}\Phi_{S^\circ,\theta}$ for a fixed design $S^\circ$, the limiting covariance also inherits the unrestricted oracle safety of Theorem~\ref{cor:oracle_safety}.

To estimate $\Sigma^\circ$, set $\xi_{i,k}=\psi_{\wh\theta_{\rm cf}}(X_i,Y_i)-\wh h_{k,\wh\theta_{\rm cf}}(O_i)$
and $\eta_{u,k}=\wh h_{k,\wh\theta_{\rm cf}}(\wt O_u)$, and let $\wh\Var_{I_k}$ and $\wh\Var_{J_k}$ denote centered sample covariances within the indicated folds. Define
\begin{equation}
 \begin{aligned}
 \wh\Omega_{\rm cf}&=\frac1K\sum_k
       \{\wh\Var_{I_k}(\xi_{i,k})+r_n\wh\Var_{J_k}(\eta_{u,k})\},\\
 \wh A_{\rm cf}&=\frac1n\sum_i\dot\psi_{\wh\theta_{\rm cf}}(X_i,Y_i),\qquad
 \wh\Sigma_{\rm cf}=\wh A_{\rm cf}^{-1}\wh\Omega_{\rm cf}\wh A_{\rm cf}^{-\mathsf T}.
 \end{aligned}
 \label{eq:sandwich}
\end{equation}
\begin{corollary}\label{cor:Sigma_circ}
    Under the conditions of Theorem \ref{thm:crossfit}, $\wh\Sigma_{\rm cf}\pto\Sigma^\circ$.
\end{corollary}
Consequently, for a fixed $\ell\in\R^p$ with $\ell^{\mathsf T}\Sigma^\circ\ell>0$, the Wald interval $\ell^{\mathsf T}\wh\theta_{\rm cf}\pm z_{1-\alpha/2}(\ell^{\mathsf T}\wh\Sigma_{\rm cf}\ell/n)^{1/2}$ has asymptotic coverage $1-\alpha$, and so does the joint Wald ellipsoid for $\theta_0$ when $\Sigma^\circ\succ0$.

\section{Simulation studies}\label{sec:simulations}\label{sec:sim_general}
We use $n\in\{200,500,1000\}$, $N=3n$, $\rho=0.05$, and $R=8{,}000$ Monte Carlo repetitions, sharing observations and cached outputs across methods.
GOAL uses five balanced outer folds and Exact selection \eqref{eq:exact}, splitting each labeled training complement at random into equal construction and valuation halves ($m=0.4n$) for selector fitting and action choice.
Oracle uses the same outer folds, selector library, budget, and search rule, but learns its selectors, moments, and weights from large independent samples.
All main targets have dimension at most two, so unrestricted weights involve few coefficients and oracle safety applies to every linear combination of $\theta_0$.
Every queried action costs $\kappa_a$ per unlabeled observation even where its gate is zero, with labeled exploration treated as fixed overhead.

We compare GOAL with Labeled-only, PPI++, FPPI, SADA, PPI-MOE, and (for mean targets) MultiPPI; following their original formulations, each comparator is fitted on all $n$ labeled observations.
Because PPI++, FPPI, SADA, and PPI-MOE do not perform budgeted selection natively, we let PPI++ and FPPI pick the affordable action and SADA and PPI-MOE pick the affordable subset with the smallest estimated variance, applying that choice uniformly to all unlabeled observations.
In contrast, MultiPPI pools the budget $NB$ and allocates unlabeled observations across subsets to minimize its variance criterion, so some observations may receive subsets costing more than $B$ provided the average cost does not exceed $B$.
RMSE is the root mean squared Euclidean error, and coverage refers to nominal 95\% intervals for scalars and joint Wald regions for vectors; implementation details and paired Monte Carlo comparisons appear in \Cref{supp:sim_baselines,supp:sim_full,supp:sim_action_selection}.

\subsection{Local gating for mean and regression targets}\label{sec:sim_full}\label{sec:sim_full_mean}\label{sec:sim_full_linear}\label{sec:sim_full_results}
We first study a setting in which each action is accurate on only half of the covariate space, so that gains depend on learning where to use each action.
We generate independent standard normal $X_1,X_2,\varepsilon,U_1,U_2$ and set $Y=L+Q+\varepsilon$, with $L=X_1+X_2$ and $Q=X_1X_2$.
The two unit-cost actions return
\[
 \renewcommand{\arraystretch}{1.0}
 H_1=\left\{\begin{array}{@{}l@{\quad}l@{}}L+Q+0.5U_1,&Q\ge0,\\ L+4U_1,&Q<0,\end{array}\right.
 \qquad
 H_2=\left\{\begin{array}{@{}l@{\quad}l@{}}L+4U_2,&Q\ge0,\\ L+Q+0.5U_2,&Q<0.\end{array}\right.
\]
Thus $H_1$ is accurate where $Q\ge0$ and $H_2$ where $Q<0$, and $B=2$ allows both.

The selector of action $a$ uses $Z_a=(Q,H_a-L)$: on the construction sample, a ridge regression of $(Y-H_a)^2$ on quadratic terms in $Z_a$ estimates the action's squared error, yielding (beyond the constant gate) three threshold gates at the 25\%, 50\%, and 75\% error quantiles and three exponentially decaying soft gates (Supplement Section~\ref{supp:sim_selectors}).
We consider two targets: the mean of $Y$ ($\theta_0=0$, $\psi_\theta=Y-\theta$, $\Gamma_a=H_a$, $W=1$), and the linear-regression coefficient vector of $Y$ on $R(X)=(X_1,X_2)^{\mathsf T}$, with $\theta_0=(1,1)^{\mathsf T}$, $W=I_2$, $\psi_\theta=R(X)\{Y-R(X)^{\mathsf T}\theta\}$, and $\Gamma_{a,\theta}=R(X)\{H_a-R(X)^{\mathsf T}\theta\}$.

\begin{table}[!htbp]
\centering\footnotesize
\renewcommand{\arraystretch}{1.15}
\setlength{\tabcolsep}{4pt}
\caption{RMSE (Panel A) and coverage/average length of nominal 95\% intervals (Panel B) for the mean and linear-regression targets over 8,000 repetitions.
For regression, coverage is for the joint Wald region and length is averaged over the two coefficients.
A dash indicates that the method is not used for the target.}
\label{tab:sim_full_availability_external}\label{tab:sim_compact}\label{tab:sim_inference_compact}
\begin{tabular*}{\textwidth}{@{\extracolsep{\fill}}lccc@{\hspace{14pt}}ccc@{}}
\toprule
&\multicolumn{3}{c}{Mean}&\multicolumn{3}{c}{Linear regression}\\
\cmidrule(lr){2-4}\cmidrule(lr){5-7}
Method&$n=200$&$n=500$&$n=1000$&$n=200$&$n=500$&$n=1000$\\
\midrule
\multicolumn{7}{@{}l}{\emph{Panel A: RMSE}}\\[2pt]
GOAL&0.111&0.068&0.048&0.156&0.096&0.066\\
Oracle&0.107&0.068&0.048&0.144&0.093&0.065\\
\addlinespace[3pt]
Labeled-only&0.144&0.091&0.063&0.198&0.126&0.088\\
PPI++&0.136&0.086&0.060&0.192&0.123&0.087\\
FPPI&0.126&0.080&0.056&0.179&0.112&0.079\\
SADA&0.131&0.082&0.057&0.172&0.110&0.077\\
PPI-MOE&0.133&0.083&0.058&0.192&0.122&0.086\\
MultiPPI&0.131&0.082&0.057&--&--&--\\
\midrule
\multicolumn{7}{@{}l}{\emph{Panel B: Coverage/average length of nominal 95\% intervals}}\\[2pt]
GOAL&0.946/0.425&0.950/0.265&0.952/0.187&0.940/0.432&0.940/0.263&0.948/0.183\\
Oracle&0.948/0.417&0.949/0.264&0.952/0.187&0.942/0.400&0.945/0.254&0.950/0.179\\
\addlinespace[3pt]
Labeled-only&0.945/0.554&0.945/0.350&0.951/0.248&0.929/0.533&0.940/0.345&0.949/0.246\\
PPI++&0.941/0.514&0.944/0.327&0.948/0.232&0.922/0.513&0.939/0.333&0.944/0.238\\
FPPI&0.939/0.476&0.943/0.303&0.942/0.215&0.925/0.478&0.939/0.303&0.939/0.215\\
SADA&0.945/0.497&0.944/0.315&0.948/0.223&0.926/0.458&0.940/0.298&0.949/0.213\\
PPI-MOE&0.944/0.504&0.943/0.320&0.949/0.226&0.926/0.508&0.941/0.330&0.945/0.235\\
MultiPPI&0.946/0.498&0.944/0.316&0.948/0.223&--&--&--\\
\bottomrule
\end{tabular*}
\end{table}

GOAL attains the lowest RMSE and shortest intervals among all data-driven methods at every sample size for both targets, with coverage approaching the nominal 0.95 level as $n$ grows (\Cref{tab:sim_compact}), aligning with \Cref{thm:crossfit}.
Because both actions are affordable, this experiment isolates the contribution of the selectors: unlike SADA, which combines the two actions globally, GOAL concentrates gate weight on each action's accurate half and down-weights the noisy half (Supplement Section~\ref{supp:sim_full}).
The gap between GOAL and Oracle, which reflects the cost of learning the design from labeled data, narrows steadily with $n$ and vanishes for the mean by $n=500$, consistent with \Cref{thm:exact}.

\Needspace{7\baselineskip}
\subsection{Cost-aware action selection}\label{sec:sim_action_selection}
We next study budgeted acquisition from a library differing in accuracy, redundancy, and cost.
We generate mutually independent standard normal $X_0,\varepsilon,U_1,\ldots,U_5$ and $Z\sim\operatorname{Unif}(-1,1)$, set $X=(X_0,Z)$ and $Y=X_0+\varepsilon$, and target $\theta_0=\E(Y)=0$ ($\psi_\theta=Y-\theta$, $\Gamma_a=H_a$, $W=1$).
With $\iota=\ind\{Z\ge0\}$, the five actions and costs are
\begin{gather*}
 H_1=X_0+(3-2.9\iota)U_1,\quad H_2=X_0+(0.2+2.8\iota)U_2,\quad H_3=H_1+U_3,\\
 H_4=X_0+1.5U_4,\quad H_5=(0.2+4|Z|)U_5,\qquad
 (\kappa_1,\ldots,\kappa_5)=(1,1,1,2,1).
\end{gather*}
Specialists $H_1$ and $H_2$ complement each other ($Z\ge0$ vs.\ $Z<0$), $H_3$ is a noisier copy of $H_1$, $H_4$ is a moderately accurate generalist costing two units, and $H_5$ is uninformative despite small squared error near $Z=0$.
Selectors are built as in \Cref{sec:sim_full} by regressing $(Y-H_a)^2$ on $Z$ and $Z^2$, and $B=2$ affords either two unit-cost actions or $H_4$ alone.
At $\rho=0.05$, without selectors, $\{H_1,H_2\}$ and $H_4$ have nearly equal inferential value (0.295 and 0.293). With selectors, restricting each of $H_1$ and $H_2$ to its accurate region raises their value to 0.929 against the efficiency bound $V^\ast_1=\Var(X_0)=1$, whereas no selector of $H_4$ raises its value above 0.293, making $\{H_1,H_2\}$ over three times as valuable at equal cost. This setting mirrors \Cref{thm:joint} with $K=2$, except that $\sigma_b^2=9$ is below the theorem's threshold: ungated value nearly ties the two options, while mean squared error picks $H_4$ (Supplement Section~\ref{supp:sim_action_selection}).

\begin{table}[!htbp]
\centering\small
\setlength{\tabcolsep}{8pt}
\caption{Percentage of the 40,000 outer-fold fits of GOAL and Oracle, and of the 8,000 repetitions of the other methods, acquiring the complementary pair $\{H_1,H_2\}$ or the expensive action $H_4$ in the five-action experiment.
PPI++ and FPPI use a single action.}
\label{tab:action_sets}
\begin{tabular}{lcccccc}
\toprule
&\multicolumn{3}{c}{$\{H_1,H_2\}$}&\multicolumn{3}{c}{$\{H_4\}$}\\
\cmidrule(lr){2-4}\cmidrule(lr){5-7}
Method&$n=200$&$n=500$&$n=1000$&$n=200$&$n=500$&$n=1000$\\
\midrule
GOAL&92.7&99.2&99.9&0.3&0.0&0.0\\
Oracle&100.0&100.0&100.0&0.0&0.0&0.0\\
\midrule
PPI++&--&--&--&77.0&92.9&98.8\\
FPPI&--&--&--&64.8&83.2&94.3\\
SADA&42.6&47.8&49.2&44.8&46.4&49.0\\
PPI-MOE&42.6&47.8&49.2&44.8&46.4&49.0\\
\bottomrule
\end{tabular}
\end{table}

GOAL again achieves the lowest RMSE and shortest intervals among data-driven methods at every $n$, with coverage near 0.95 throughout (Supplement Tables~\ref{tab:sim_action_selection_rmse}--\ref{tab:sim_action_selection_ci}).
As \Cref{tab:action_sets} shows, GOAL overwhelmingly selects the complementary pair $\{H_1,H_2\}$ and approaches Oracle as $n$ grows.
Single-action PPI++ and FPPI mostly acquire $H_4$, whereas SADA and PPI-MOE lack selectors and split nearly evenly between $\{H_1,H_2\}$ and $\{H_4\}$ because the two options have nearly equal ungated value.
MultiPPI instead allocates unlabeled observations across subsets (mostly $\{H_4\}$ and $\{H_1,H_2\}$), improving on SADA and PPI-MOE but remaining less accurate than GOAL (Supplement Section~\ref{supp:sim_action_selection}).

\section{Real-data applications}\label{sec:real_applications}
We apply GOAL to two real datasets with complete responses, treating each dataset as a fixed pool of size $M$ whose pool parameter is the target.
In each of 8,000 repetitions, we draw disjoint labeled ($n\in\{500,1000\}$) and unlabeled ($N=3n$) samples without replacement, observing responses on the labeled sample only.
GOAL and the comparators follow Section~\ref{sec:simulations} with the same per-observation budget, except that GOAL uses the two-path Greedy search of Section~\ref{sec:emp_value}; because candidate selectors here do not use responses, each fold selects and weights its design on the full labeled training complement (\Cref{alg:crossfit}).

\par\addvspace{6pt}\noindent\textbf{Fixed-pool intervals.}\label{sec:fixed_pool}
Because samples are drawn without replacement from a finite pool, \eqref{eq:sandwich} overstates the covariance of $\wh\theta_{\rm cf}$.
We replace $\wh\Omega_{\rm cf}$ by $\wh\Omega_{\rm cf}-(n/M)\wh S_\psi$, where $\wh S_\psi$ is the labeled sample covariance of $\psi_{\wh\theta_{\rm cf}}$ (reducing to subtracting the labeled response variance divided by $M$ for a mean).
Supplement Corollary~\ref{cor:finite_pool} justifies this finite-pool correction under disjoint simple random sampling when $n/M$ stays bounded below one and Conditions~\ref{cond:score}--\ref{cond:design} hold with pool averages.
For each comparator, we apply the same correction to its standard variance estimator at its own estimate and Jacobian (Supplement Sections~\ref{supp:app_intervals} and~\ref{supp:lucas_details}).

\subsection{Person counts in COCO}\label{sec:real_coco}\label{sec:coco_data}\label{sec:coco_protocol}\label{sec:coco_results}
We first consider the 5,000 images of the COCO 2017 validation set \citep{lin2014coco}, where $Y$ is the number of individually annotated people (excluding uncountable crowd regions) and the pool mean is 2.155 people per image.
The actions are four pretrained TorchVision detectors with published weights trained on the disjoint COCO training split, priced by their single-device mean runtime per image: SSDLite320--MobileNetV3-Large (118.1~ms), Faster R-CNN--MobileNetV3-Large-FPN (67.6~ms), Mask R-CNN--ResNet50-FPN (255.8~ms), and Mask R-CNN--ResNet50-FPN v2 (293.4~ms) (Supplement Section~\ref{supp:coco_details}).
Each detector outputs its predicted person count $H_a$.
We evaluate three budgets---185.7, 293.4, and 734.9~ms per image---corresponding to the two cheapest detectors together, the most expensive detector alone, and all four.

For detector $a$, the selector acts on $H_a$ with candidates comprising the constant gate and $g_{a,k,q}(z)=\min\{1,\wh t_{a,k,q}/z\}$ for $q\in\{0.90,0.95\}$ ($g_{a,k,q}(0)=1$), where $\wh t_{a,k,q}$ is the empirical $q$-quantile of $H_a$ in fold $k$'s labeled training complement.
The gated output $\min\{H_a,\wh t_{a,k,q}\}$ caps extreme predicted counts, curbing outliers from images with crowd regions.

\begin{table}[!htbp]
\centering\footnotesize
\renewcommand{\arraystretch}{1.15}
\setlength{\tabcolsep}{4pt}
\caption{RMSE (Panel A) and coverage/average length of nominal 95\% finite-pool intervals (Panel B), in people per image, in the COCO application at budgets of 185.7 (Small), 293.4 (Medium), and 734.9 (Large) ms per image.}
\label{tab:coco_main_rmse}\label{tab:coco_main_ci}
\begin{tabular*}{\textwidth}{@{\extracolsep{\fill}}lccc@{\hspace{14pt}}ccc@{}}
\toprule
&\multicolumn{3}{c}{$n=500$}&\multicolumn{3}{c}{$n=1000$}\\
\cmidrule(lr){2-4}\cmidrule(lr){5-7}
Method&Small&Medium&Large&Small&Medium&Large\\
\midrule
\multicolumn{7}{@{}l}{\emph{Panel A: RMSE}}\\[2pt]
GOAL&0.0821&0.0728&0.0711&0.0457&0.0381&0.0363\\
\addlinespace[3pt]
Labeled-only&0.1488&0.1488&0.1488&0.0989&0.0989&0.0989\\
PPI++&0.0874&0.0855&0.0855&0.0503&0.0495&0.0495\\
FPPI&0.1485&0.1492&0.1492&0.1130&0.1147&0.1147\\
SADA&0.0870&0.0854&0.0812&0.0499&0.0495&0.0453\\
PPI-MOE&0.0973&0.0972&0.0933&0.0581&0.0590&0.0550\\
MultiPPI&0.0830&0.0821&0.0811&0.0467&0.0461&0.0453\\
\midrule
\multicolumn{7}{@{}l}{\emph{Panel B: Coverage/average length of nominal 95\% intervals}}\\[2pt]
GOAL&0.946/0.319&0.954/0.287&0.951/0.280&0.948/0.178&0.949/0.147&0.947/0.141\\
\addlinespace[3pt]
Labeled-only&0.951/0.585&0.951/0.585&0.951/0.585&0.952/0.390&0.952/0.390&0.952/0.390\\
PPI++&0.945/0.338&0.945/0.329&0.945/0.329&0.947/0.195&0.943/0.189&0.943/0.189\\
FPPI&0.791/0.393&0.779/0.387&0.779/0.387&0.663/0.240&0.646/0.236&0.646/0.236\\
SADA&0.946/0.336&0.946/0.329&0.945/0.313&0.947/0.193&0.941/0.189&0.943/0.174\\
PPI-MOE&0.944/0.373&0.941/0.369&0.944/0.356&0.945/0.224&0.940/0.222&0.945/0.210\\
MultiPPI&0.944/0.321&0.944/0.317&0.946/0.313&0.945/0.180&0.943/0.177&0.943/0.174\\
\bottomrule
\end{tabular*}
\end{table}

\Cref{tab:coco_main_rmse} reports RMSE and finite-pool interval performance.
GOAL achieves the lowest RMSE and shortest intervals in every setting, with 35 of the 36 paired 95\% Monte Carlo MSE-ratio intervals against comparators lying below one (Supplement Section~\ref{supp:coco_comparisons}).
GOAL does not always spend its full budget: it most often selects Faster R-CNN alone at the small budget (spending about 71~ms per image), Mask R-CNN v2 alone at the medium budget, and Faster R-CNN with both Mask R-CNN detectors at the large budget (Supplement Section~\ref{supp:coco_selections}).
At the small budget, capping Faster R-CNN lets GOAL beat PPI++, which uses raw counts; at the large budget, GOAL beats SADA even though SADA almost always runs all four detectors, and GOAL at the small budget is nearly as accurate as SADA at the large budget.
MultiPPI is the strongest comparator and accounts for the sole exception among the paired MSE-ratio intervals, at the small budget and $n=500$ (ratio 0.979, interval $(0.955,1.002)$; at $n=1000$, GOAL is significantly better).
Pooling the budget lets MultiPPI spend nearly the full 185.7~ms small budget by running a Mask R-CNN detector costing more than $B$ on about half of the unlabeled images; at the medium and large budgets, however, GOAL pulls well ahead by curbing crowd-count outliers through local gating.

In Panel B, all methods except FPPI maintain coverage close to the nominal 0.95 level. FPPI undercovers severely because, following Algorithm 1 of \citet{xu2026fppi}, its nearest-neighbor filter is evaluated in sample on the labeled images, which biases the difference correction (Supplement Section~\ref{supp:coco_fppi}).

\subsection{Woodland and protected-area status in LUCAS}\label{sec:real_lucas}\label{sec:lucas_data}\label{sec:lucas_protocol}\label{sec:lucas_results}
We next apply GOAL to 57,838 sites of the 2022 LUCAS survey in Spain, Poland, Sweden, and Italy \citep{eurostatlucas}, where $Y$ indicates surveyor-recorded woodland.
We fit a logistic regression of $Y$ on an indicator of the Natura 2000 protected-area network \citep{eeanatura2022}, elevation, slope, travel time to cities, and three country indicators, reporting results for the Natura 2000 coefficient $\theta_{\mathrm N}$ (pool value 0.374).
The actions are six satellite land-cover products priced by the log number of satellite measurements per prediction: MODIS MCD12Q1 (cost 1), CGLS-LC100 (2), ESA WorldCover (2), single-date Dynamic World (7), annual-composite Dynamic World (13), and Esri annual (13) (Supplement Section~\ref{supp:lucas_details}).
Each returns a woodland indicator, tree-cover fraction, or tree probability $H_a$.
We consider budgets $B\in\{12,13,38\}$ per site, matching the four cheaper products together, either expensive product alone, and all six.

Each product uses the score map $\Gamma_{a,\theta}=R(X)\{H_a-\operatorname{expit}(R(X)^{\mathsf T}\theta)\}$, where $\operatorname{expit}(t)=e^t/(1+e^t)$ and $R(X)\in\R^8$ contains the intercept and seven regressors.
Besides the constant gate, products with a confidence $w_a\in[0,1]$ include $w_a$, $w_a^2$, and $(1+w_a^2)/2$, while products assigning a land-cover class $C_a$ include gates turning the product off in one common class. Thus $Z_a$ comprises $w_a$, $C_a$, or both (Supplement Section~\ref{supp:lucas_selectors}).
To limit estimated weights, we restrict each product's weight to $\lambda_aI_8$ and set $W=I_8$, so oracle safety protects the sum of coefficient variances rather than $\theta_{\mathrm N}$ alone (Supplement Corollary~\ref{cor:lucas_oracle}).

\begin{table}[!htbp]
\centering\footnotesize
\renewcommand{\arraystretch}{1.15}
\setlength{\tabcolsep}{4pt}
\caption{RMSE (Panel A) and coverage/average length of nominal 95\% finite-pool intervals (Panel B) for the Natura 2000 coefficient in LUCAS at budgets 12, 13, and 38.}
\label{tab:lucas_main_rmse}\label{tab:lucas_main_ci}
\begin{tabular*}{\textwidth}{@{\extracolsep{\fill}}lccc@{\hspace{14pt}}ccc@{}}
\toprule
&\multicolumn{3}{c}{$n=500$}&\multicolumn{3}{c}{$n=1000$}\\
\cmidrule(lr){2-4}\cmidrule(lr){5-7}
Method&$B=12$&$B=13$&$B=38$&$B=12$&$B=13$&$B=38$\\
\midrule
\multicolumn{7}{@{}l}{\emph{Panel A: RMSE}}\\[2pt]
GOAL&0.3406&0.3408&0.3356&0.2355&0.2356&0.2332\\
\addlinespace[3pt]
Labeled-only&0.4226&0.4226&0.4226&0.2869&0.2869&0.2869\\
PPI++&0.3509&0.3464&0.3464&0.2436&0.2426&0.2426\\
FPPI&0.3870&0.3839&0.3839&0.2686&0.2696&0.2696\\
SADA&0.3552&0.3547&0.3571&0.2384&0.2384&0.2387\\
PPI-MOE&0.3583&0.3580&0.3531&0.2457&0.2457&0.2450\\
\midrule
\multicolumn{7}{@{}l}{\emph{Panel B: Coverage/average length of nominal 95\% intervals}}\\[2pt]
GOAL&0.956/1.355&0.955/1.356&0.956/1.343&0.952/0.930&0.953/0.930&0.951/0.921\\
\addlinespace[3pt]
Labeled-only&0.951/1.614&0.951/1.614&0.951/1.614&0.955/1.114&0.955/1.114&0.955/1.114\\
PPI++&0.952/1.358&0.954/1.347&0.954/1.347&0.950/0.950&0.952/0.944&0.952/0.944\\
FPPI&0.940/1.428&0.943/1.422&0.943/1.422&0.935/0.989&0.935/0.988&0.935/0.988\\
SADA&0.931/1.269&0.930/1.269&0.919/1.228&0.939/0.897&0.939/0.897&0.934/0.877\\
PPI-MOE&0.959/1.419&0.959/1.417&0.961/1.403&0.954/0.968&0.954/0.968&0.957/0.962\\
\bottomrule
\end{tabular*}
\end{table}

\Cref{tab:lucas_main_rmse} reports RMSE and finite-pool interval performance for $\theta_{\mathrm N}$.
GOAL is the most accurate method in every setting, with all 30 paired 95\% Monte Carlo MSE-ratio intervals below one (Supplement Section~\ref{supp:lucas_details}); the closest comparator is PPI++ at $n=500$ and SADA at $n=1000$.
GOAL frequently uses nonconstant gates; for instance, at $B=12$, it leaves WorldCover unused on sites assigned to shrubland in most fits that acquire this product.
It also avoids acquiring expensive products unnecessarily: at $B=13$, GOAL rarely selects either cost-13 product (under 2\% of fits at $n=500$ and under 0.2\% at $n=1000$), whereas PPI++ switches to one in roughly half of repetitions with little RMSE gain.
At $B=38$, GOAL adds both expensive products in most fits for only a small RMSE gain over $B=12$, and remains more accurate than SADA even though SADA uses all six products in nearly every repetition.

In Panel B, SADA yields the shortest intervals but undercovers, and FPPI also falls slightly below nominal coverage.
Among methods maintaining coverage near 0.95, GOAL gives the shortest intervals in every setting except $n=500$ at $B=13$, where PPI++ is slightly shorter.

\section{Discussion}\label{sec:discussion}
In this paper, we have developed GOAL, a framework that jointly decides which generated outputs to acquire, where each is used, and how the acquired outputs are weighted, by ranking affordable designs according to their inferential value for a specified target.
For a finite library and a fixed parameter dimension, the unrestricted oracle weight makes every feasible design at least as precise as labeled-only estimation for every linear combination of $\theta_0$, the value of a design never exceeds the ceiling $V^\ast_W$ corresponding to the semiparametric efficiency bound, and choosing the actions before their selectors can lose almost all of this value. Exact selection attains the best affordable value up to the valuation error, greedy search stops only when no single feasible addition offers a substantial gain beyond the tolerance and that error, and, when the fitted control variates stabilize, the cross-fitted estimator is asymptotically normal with a consistent sandwich variance estimator, so learning the design has no first-order cost.

The experiments point to two sources of the gains.
Local gating helps when an output is reliable only on a subset of observations: in the simulations, the fitted gates concentrated the weight of each action on the half where it was accurate; in COCO, capping extreme predicted counts gave a lower RMSE at the small budget than PPI++, which used the raw count; and in LUCAS, GOAL most often left WorldCover unused at the sites that this product assigns to shrubland.
Cost-aware selection helps when expensive outputs add little beyond cheaper ones: in the five-action simulation, GOAL overwhelmingly chose the complementary pair over the expensive generalist; in COCO, it most often used fewer detectors than it could afford at the small and large budgets; and in LUCAS, it rarely acquired either of the two most expensive products at budget 13.

Several limitations point to future work.
First, the deployment cap treats labeled exploration as overhead and applies uniformly across unlabeled observations; incorporating an exploration budget or combining local gating with pooled-budget sample allocation \citep{cowenbreen2026multiprediction,brawand2026amppi}---particularly effective when $n/N$ is small---remains open.
Second, growing candidate libraries require additional complexity control, and growing parameter dimensions, stochastic costs, and nonsmooth estimating equations require further analysis.
Third, our Gaussian limit for cross-fitting assumes that the selected design and its weights stabilize, and inference without this condition is left for future work.

\section*{Data availability}
The COCO images and annotations are available at \url{https://cocodataset.org}, and the LUCAS 2022 survey is available from Eurostat.
The Natura 2000 boundaries are available from the European Environment Agency, and the satellite products were obtained through Google Earth Engine and the Microsoft Planetary Computer.
The replication package contains the code and derived data needed to reproduce the tables.

\section*{Acknowledgements}
\noindent\textbf{Declaration of Generative AI Use.} The authors used Claude Opus 5.5 (Anthropic) and GPT-6 Astra (OpenAI) in compliance with their terms of use to check notation and technical consistency, verify, organize, and polish the proofs, refine language and LaTeX formatting, and generate simulation code. The authors directed these tasks, reviewed, verified, and revised all AI-assisted outputs, and take full responsibility for the originality, integrity, and accuracy (including references) of the entire work.

\clearpage
\rhead{}
\setcounter{section}{0}
\setcounter{equation}{0}
\setcounter{table}{0}
\setcounter{figure}{0}
\setcounter{algorithm}{0}
\renewcommand{\theHsection}{S\arabic{section}}
\renewcommand{\theHequation}{S\arabic{equation}}
\renewcommand{\theHtable}{S\arabic{table}}
\renewcommand{\theHfigure}{S\arabic{figure}}
\renewcommand{\thealgorithm}{S\arabic{algorithm}}
\renewcommand{\thesection}{S\arabic{section}}
\renewcommand{\theequation}{S\arabic{equation}}
\renewcommand{\thetable}{S\arabic{table}}
\renewcommand{\thefigure}{S\arabic{figure}}

\renewcommand{\thepart}{\Alph{part}}
\renewcommand{\part}[1]{%
  \refstepcounter{part}%
  \addcontentsline{toc}{part}{\protect\numberline{\thepart}#1}%
  \section*{Part \thepart.\enspace #1}}

\makeatletter
\renewcommand{\tableofcontents}{%
  \par\addvspace{8pt}%
  {\large\bfseries\noindent\contentsname\par}\nobreak
  \@starttoc{toc}}
\renewcommand*\l@part[2]{%
  \addvspace{3.5pt}%
  {\bfseries\def\@dotsep{1000}\@dottedtocline{0}{0em}{1.6em}{#1}{#2}}\nobreak}
\renewcommand*\l@section[2]{%
  \@dottedtocline{1}{1.6em}{2.6em}{{\hypersetup{linkcolor=black}#1}}{#2}}
\makeatother
\pdfbookmark[0]{Supplement}{supplement}
\addtocontents{toc}{\protect\setcounter{tocdepth}{1}}

\thispagestyle{plain}
{\centering\LARGE\bfseries
  Supplement to ``GOAL: Cost-aware Generated-Output\\
  Acquisition with Local Gating for M-Estimation''\par}
\vspace{9pt}
\begingroup
\small\noindent
This supplement has five parts.
Part~A proves the results of Sections~\ref{sec:oracle_design} and~\ref{sec:theory} of the main paper.
Part~B extends them to general penalties and restricted weights, estimated feature scales and thresholds, selector classes, and fixed pools.
Part~C states the implementation and comparison protocol shared by the simulations and the applications.
Part~D gives the details of the two simulations of \Cref{sec:simulations} and reports one further simulation, for a logistic regression target (\Cref{supp:sim_full_logistic}).
Part~E gives the details of the two applications of \Cref{sec:real_applications}.
\Cref{tab:supp_navigation} lists where each main-paper result and study is supported.\par
\endgroup

\begingroup
  \setcounter{tocdepth}{-1}
  \hypersetup{linktoc=all}
  \small\setlength{\baselineskip}{11.5pt}
  \tableofcontents
  \setcounter{tocdepth}{3}
\endgroup

\begingroup
\setlength{\intextsep}{9pt}
\begin{table}[H]
\centering\small
\captionsetup{skip=5pt}
\caption{Where the supplement supports each main-paper result and study.}
\label{tab:supp_navigation}
\begin{tabular}{@{}>{\raggedright\arraybackslash}p{.56\linewidth}@{\hspace{.04\linewidth}}>{\raggedright\arraybackslash}p{.40\linewidth}@{}}
\toprule
\textbf{Main paper} & \textbf{Supplement} \\
\midrule
\Cref{prop:oracle} and \Cref{cor:oracle_safety} & \Cref{supp:oracle} \\
\Cref{prop:efficiency_bound} and \Cref{thm:joint}, fixed-ridge version & \Cref{supp:joint} \\
\Cref{thm:exact} & \Cref{supp:value} \\
\Cref{thm:greedy} & \Cref{supp:greedy} \\
Sufficient routes to \Cref{cond:design} & \Cref{supp:stabilization} \\
\Cref{thm:crossfit} and the centering property \eqref{eq:conditional_centering} & \Cref{supp:crossfit} \\
Restricted weights in \Cref{sec:real_lucas} & \Cref{supp:general_oracle} \\
Estimated scales and output thresholds (\Cref{sec:honest}) & \Cref{supp:plugin} \\
Selector classes beyond a finite library & \Cref{supp:selector} \\
Fixed-pool intervals in \Cref{sec:real_applications} & \Cref{supp:finite_pool_theory} and \Cref{supp:app_intervals} \\
\midrule
\Cref{sec:sim_full} & \Cref{supp:sim_protocol,supp:sim_full} \\
\Cref{sec:sim_action_selection} & \Cref{supp:sim_protocol,supp:sim_action_selection} \\
Further simulation, logistic regression & \Cref{supp:sim_full_logistic} \\
\Cref{sec:real_coco} & \Cref{supp:app_protocol,supp:coco_details} \\
\Cref{sec:real_lucas} & \Cref{supp:app_protocol,supp:lucas_details} \\
\bottomrule
\end{tabular}
\end{table}
\endgroup

\clearpage
\part{Proofs of the main results}

\section{Notation and auxiliary facts}
\label{supp:notation}

For a random vector $U$, write $\|U\|_{L_q}=(\E\|U\|_2^q)^{1/q}$, where $\|\cdot\|_2$ is the $\ell_2$ norm.
We denote the Frobenius norm of a matrix by $\|\cdot\|_{\rm F}$, whereas $\|\cdot\|_{\rm op}$ and $\sigma_{\min}(\cdot)$ denote the operator norm and smallest singular value.
For labeled records $\{O_i\}_{i=1}^n$, let $\mathbb P_n f=n^{-1}\sum_{i=1}^n f(O_i)$, whereas $\wt{\mathbb{P}}_Nf=N^{-1}\sum_{u=1}^Nf(\wt{O}_u)$ for unlabeled records $\{\wt O_u\}_{u=1}^N$.
All statements for random candidate libraries are understood conditionally on the construction records; the resulting library is then fixed and the valuation records remain independent.

We repeatedly use the resolvent identity
\begin{equation}
 (G+\rho I)^{-1}-(G'+\rho I)^{-1}
 =(G+\rho I)^{-1}(G'-G)(G'+\rho I)^{-1}.
 \label{eq:supp_resolvent}
\end{equation}
For positive semidefinite $G,G'$ and $\rho>0$, this gives
\begin{equation}
 \norm{(G+\rho I)^{-1}-(G'+\rho I)^{-1}}_{\rm op}
 \le \rho^{-2}\norm{G-G'}_{\rm op}.
 \label{eq:supp_resolvent_bound}
\end{equation}

\begin{lemma}[Perturbation of the target metric]
\label{lem:B_perturb}
If $\norm{\wh A-A_0}_{\rm op}\le\sigma_{\min}(A_0)/2$, then $\wh A$ is nonsingular,
\[
 \norm{\wh A^{-1}}_{\rm op}\le2\norm{A_0^{-1}}_{\rm op},
\]
and, for $B(A)=A^{-\mathsf T}WA^{-1}$,
\[
 \norm{B(\wh A)-B(A_0)}_{\rm op}
 \le C_A\norm{\wh A-A_0}_{\rm op},
\]
where $C_A$ depends only on $\norm W_{\rm op}$ and $\norm{A_0^{-1}}_{\rm op}$.
\end{lemma}

\begin{proof}
First, Weyl's singular-value inequality yields
\begin{align*}
\left|
\sigma_{\min}(\widehat A)-\sigma_{\min}(A_0)
\right|
\le
\|\widehat A-A_0\|_{\mathrm{op}}.
\end{align*}
Therefore,
\begin{align*}
    \sigma_{\min}(\widehat A)\ge \sigma_{\min}(A_0)-\|\widehat A-A_0\|_{\mathrm{op}}.
\end{align*}
By assumption, it follows that
\begin{align*}
     \sigma_{\min}(\widehat A)\ge\sigma_{\min}(A_0)-\frac{\sigma_{\min}(A_0)}{2}=\frac{\sigma_{\min}(A_0)}{2}>0.
\end{align*}
Hence, $\widehat A$ is non-singular.

Second, for any nonsingular matrix $A$,
\begin{align*}
    \|A^{-1}\|_{\mathrm{op}}=\frac{1}{\sigma_{\min}(A)}.
\end{align*}
Consequently,
\begin{align*}
    \|\widehat A^{-1}\|_{\mathrm{op}}=\frac{1}{\sigma_{\min}(\widehat A)}\le\frac{2}{\sigma_{\min}(A_0)}=2\|A_0^{-1}\|_{\mathrm{op}}.
\end{align*}

Third, the inverse identity $\wh A^{-1}-A_0^{-1}=\wh A^{-1}(A_0-\wh A)A_0^{-1}$ gives
\[
 \norm{\wh A^{-1}-A_0^{-1}}_{\rm op}
 \le2\norm{A_0^{-1}}_{\rm op}^2
      \norm{\wh A-A_0}_{\rm op}.
\]
Adding and subtracting $\wh A^{-\mathsf T}WA_0^{-1}$ gives
\begin{align*}
 B(\wh A)-B(A_0)
 ={}&\wh A^{-\mathsf T}W(\wh A^{-1}-A_0^{-1})
 +(\wh A^{-\mathsf T}-A_0^{-\mathsf T})WA_0^{-1}.
\end{align*}
Therefore, we obtain
\begin{align*}
    \|B(\wh A)-B(A_0)\|_{\rm op}\le \|\wh A^{-1}\|_{\rm op}\|W\|_{\rm op}\|\wh A^{-1}-A_0^{-1}\|_{\rm op}+\|W\|_{\rm op}\|A_0^{-1}\|_{\rm op}\|\wh A^{-1}-A_0^{-1}\|_{\rm op}.
\end{align*}
Combining the above results, we have
\begin{align*}
    \|B(\wh A)-B(A_0)\|_{\rm op}\le 6\|W\|_{\rm op}\|A_0^{-1}\|_{\rm op}^3\|\wh A-A_0\|_{\rm op}.
\end{align*}
This completes the proof of the lemma.
\end{proof}

\section{Fixed-feature M-estimation}
\label{supp:fixed}

The following results justify the covariance criterion used in the main paper for a fixed feasible set $S$ and a fixed matrix $\Lambda$.
Write $\mathbb{P}_mf=m^{-1}\sum_{i=1}^mf(O_i)$ for any function $f$.

\begin{lemma}[Local uniform laws]
\label{lem:supp_ulln}
Let $\mathcal K\subset\calN$ be compact.
Under Conditions~\ref{cond:score}--\ref{cond:feature}, for a fixed feasible $S$,
\begin{align*}
 \sup_{\theta\in\mathcal K}
 \norm{\mathbb P_n\psi_\theta-\E\psi_\theta}_2&\pto0,
 &
 \sup_{\theta\in\mathcal K}
 \norm{\mathbb P_n\dot\psi_\theta-\E\dot\psi_\theta}_{\rm F}&\pto0,\\
 \sup_{\theta\in\mathcal K}
 \norm{\mathbb P_n\Phi_{S,\theta}-\E\Phi_{S,\theta}}_2&\pto0,
 &
 \sup_{\theta\in\mathcal K}
 \norm{\mathbb P_n\dot\Phi_{S,\theta}-\E\dot\Phi_{S,\theta}}_{\rm F}&\pto0.
\end{align*}
The same two feature statements hold for the independent unlabeled empirical measure $\wt{\mathbb P}_N$.
\end{lemma}

\begin{proof}
We prove the first statement; the others can be proved by a parallel argument.
Fix $\eta>0$ and let $\theta_1,\ldots,\theta_J$ be a finite $\eta$-net of $\mathcal K$.
If $L_\psi$ is the Lipschitz envelope from \Cref{cond:score}, then for every $\theta\in\mathcal{K}$, there exists an index $j(\theta)$ such that
\begin{align*}
    \|\theta-\theta_{j(\theta)}\|_2\le\eta.
\end{align*}
The Lipschitz-envelope condition gives
\begin{align*}
    \|\psi_\theta-\psi_{\theta_{j(\theta)}}\|_2\le L_\psi\|\theta-\theta_{j(\theta)}\|_2\le\eta L_\psi.
\end{align*}
Decompose
\begin{align*}
    (\mathbb P_n-\mathbb{E})\psi_\theta=(\mathbb P_n-\mathbb{E})\psi_{\theta_{j(\theta)}}+\mathbb P_n(\psi_\theta-\psi_{\theta_{j(\theta)}})-\mathbb{E}(\psi_\theta-\psi_{\theta_{j(\theta)}}).
\end{align*}
By the triangle inequality,
\begin{align*}
    \|(\mathbb P_n-\mathbb{E})\psi_\theta\|_2\le\|(\mathbb P_n-\mathbb{E})\psi_{\theta_{j(\theta)}}\|_2+\|\mathbb P_n(\psi_\theta-\psi_{\theta_{j(\theta)}})\|_2+\|\mathbb{E}(\psi_\theta-\psi_{\theta_{j(\theta)}})\|_2.
\end{align*}
Observe that
\begin{align*}
    \|\mathbb P_n(\psi_\theta-\psi_{\theta_{j(\theta)}})\|_2\le \mathbb{P}_n\|\psi_\theta-\psi_{\theta_{j(\theta)}}\|_2\le \eta\mathbb{P}_nL_{\psi},
\end{align*}
and
\begin{align*}
    \|\mathbb{E}(\psi_\theta-\psi_{\theta_{j(\theta)}})\|_2\le\mathbb{E}\|\psi_\theta-\psi_{\theta_{j(\theta)}}\|_2\le\eta\mathbb{E}L_{\psi}.
\end{align*}
It follows that
\begin{align*}
 \sup_{\theta\in\mathcal K}
 \norm{(\mathbb P_n-\mathbb{E})\psi_\theta}_2
 \le{}&\max_{1\le j\le J}\norm{(\mathbb P_n-\mathbb{E})\psi_{\theta_j}}_2
 +\eta\{\mathbb P_nL_\psi+\mathbb{E}L_\psi\}.
\end{align*}
For fixed $J$, since $\mathbb{E}(L_{\psi})<\infty$, the maximum tends to zero by the weak law of large numbers, and the envelope average is $O_p(1)$.
One then lets $n\to\infty$ and subsequently $\eta\downarrow0$.
Finite-dimensional norms are equivalent, so the coordinatewise argument gives the asserted vector and matrix statements.
\end{proof}

\begin{proposition}[Fixed-feature score limit]
\label{prop:supp_fixed_score}
Under Conditions~\ref{cond:sampling}--\ref{cond:feature} of the main paper,
\[
 \sqrt n\,\wh\Psi_{S,\Lambda}(\theta_0)
 \dto N\{0,\Omega_S(\Lambda)\},
\]
where $\Omega_S(\Lambda)$ is defined in \eqref{eq:omega}.
\end{proposition}

\begin{proof}
Let $\mu_S=\E\Phi_{S,0}(O)$.
Equation \eqref{eq:augmented_score} gives
\begin{align*}
 \sqrt n\,\wh\Psi_{S,\Lambda}(\theta_0)
 ={}&\frac1{\sqrt n}\sum_{i=1}^n
 \{\psi_0(X_i,Y_i)-\Lambda(\Phi_{S,0}(O_i)-\mu_S)\}\\
 &+\sqrt{\frac nN}\frac1{\sqrt N}\sum_{u=1}^N
 \Lambda\{\Phi_{S,0}(\wt O_u)-\mu_S\}.
\end{align*}
The summands have finite second moments by the fourth-moment envelope assumptions.
Since the two sums are independent and each is centered, the multivariate Lindeberg--L\'evy central limit theorem therefore gives independent Gaussian limits.
Since $n/N\to r$, Slutsky's theorem gives covariance
\begin{align*}
 &\Var\{\psi_0-\Lambda(\Phi_{S,0}-\mu_S)\}
 +r\Var\{\Lambda(\Phi_{S,0}-\mu_S)\}\\
 &\hspace{2cm}=\Var(\psi_0-\Lambda\Phi_{S,0})
 +r\Var(\Lambda\Phi_{S,0})=\Omega_S(\Lambda).
\end{align*}
\end{proof}

Accordingly, the following proposition converts the CLT of the estimating function into the CLT of its root $\wh\theta_{S,\Lambda}$.

\begin{proposition}[Fixed-feature root]
\label{prop:supp_fixed_root}
Under the conditions of \Cref{prop:supp_fixed_score}, let $\wh\theta_{S,\Lambda}$ be a root of \eqref{eq:augmented_score} such that $\wh\theta_{S,\Lambda}\pto\theta_0$.
Then
\[
 \sqrt n(\wh\theta_{S,\Lambda}-\theta_0)
 =-A_0^{-1}\sqrt n\,\wh\Psi_{S,\Lambda}(\theta_0)+o_p(1),
\]
and its limiting covariance is $A_0^{-1}\Omega_S(\Lambda)A_0^{-\mathsf T}$.
\end{proposition}

\begin{proof}
Recall the estimating function satisfies
\begin{align*}
    \widehat\Psi_{S,\Lambda}(\theta)=\mathbb P_n\psi_\theta+\Lambda\left\{\widetilde{\mathbb P}_N\Phi_{S,\theta}-\mathbb P_n\Phi_{S,\theta}\right\}.
\end{align*}
Its Jacobian $\dot{\wh\Psi}_{S,\Lambda}\in \mathbb{R}^{p\times p}$ with respect to $\theta$ is
\begin{align*}
    \dot{\widehat\Psi}_{S,\Lambda}(\theta)=\mathbb P_n\dot\psi_\theta+\Lambda\left\{\widetilde{\mathbb P}_N\dot\Phi_{S,\theta}-\mathbb P_n\dot\Phi_{S,\theta}\right\}.
\end{align*}
Here
\begin{align*}
    \mathbb{P}_n\dot\psi_\theta\in\mathbb{R}^{p\times p},\quad \dot\Phi_{S,\theta}\in\mathbb{R}^{d_S\times p},\quad \Lambda\dot\Phi_{S,\theta}\in\mathbb{R}^{p\times p}.
\end{align*}

Let
\begin{align*}
    \theta_t=\theta_0+t(\widehat\theta_{S,\Lambda}-\theta_0),\quad 0\le t\le1.
\end{align*}
Basic calculus gives the exact identity
\begin{align*}
    \wh\Psi_{S,\Lambda}(\wh\theta_{S,\Lambda})-\wh\Psi_{S,\Lambda}(\theta_0)=\left\{\int_0^1\dot{\wh\Psi}_{S,\Lambda}
 (\theta_t)\,dt\right\}
 (\wh\theta_{S,\Lambda}-\theta_0).
\end{align*}
Since $\wh\theta_{S,\Lambda}$ is a root of \eqref{eq:augmented_score}, it follows that $\wh\Psi_{S,\Lambda}(\wh\theta_{S,\Lambda})=0$.
Therefore,
\[
 0=\wh\Psi_{S,\Lambda}(\theta_0)
 +\left\{\int_0^1\dot{\wh\Psi}_{S,\Lambda}
 (\theta_0+t(\wh\theta_{S,\Lambda}-\theta_0))\,dt\right\}
 (\wh\theta_{S,\Lambda}-\theta_0).
\]
This integral form is important for vector-valued estimating equations.
In general, there need not be a single intermediate point \(\bar\theta\) satisfying a multivariate mean-value identity.

Choose a compact ball $\mathcal K\subset\calN$ centered at $\theta_0$.
By assumption, we have
\begin{align*}
    \Pr(\widehat\theta_{S,\Lambda}\in\mathcal K)\to1.
\end{align*}
Because a ball is convex, whenever both \(\theta_0\) and \(\widehat\theta_{S,\Lambda}\) lie in \(\mathcal K\), the entire segment
\begin{align*}
    \{\theta_t:0\le t\le1\}
\end{align*}
also lies in $\mathcal{K}$.
On the event that the entire line segment lies in $\mathcal K$, which has probability tending to one, \Cref{lem:supp_ulln} implies that
\begin{align*}
    \widetilde{\mathbb P}_N\dot\Phi_{S,\theta}=P_O\dot\Phi_{S,\theta}+o_p(1),
\end{align*}
and
\begin{align*}
    \mathbb P_n\dot\Phi_{S,\theta}=P_O\dot\Phi_{S,\theta}+o_p(1),
\end{align*}
uniformly over $\theta\in\mathcal{K}$.
Both population expectations are the same because the labeled and unlabeled augmented observations have the same covariate-action law $P_O$.
Therefore,
\begin{align*}
    \wt{\mathbb P}_N\dot\Phi_{S,\theta}-\mathbb P_n\dot\Phi_{S,\theta}=P_O\dot\Phi_{S,\theta}-P_O\dot\Phi_{S,\theta}+o_p(1)=o_p(1).
\end{align*}
Since $\Lambda$ is fixed, we have
\begin{align*}
    \sup_{\theta\in\mathcal K}\left\|\Lambda\left\{\widetilde{\mathbb P}_N\dot\Phi_{S,\theta}-\mathbb P_n\dot\Phi_{S,\theta}\right\}\right\|_{\rm F}=o_p(1).
\end{align*}
Consequently, we obtain
\begin{align*}
    \dot{\wh\Psi}_{S,\Lambda}(\theta)
 ={}&\mathbb P_n\dot\psi_\theta
 +o_p(1).
\end{align*}
On the other hand, \Cref{lem:supp_ulln} also implies that
\begin{align*}
    \sup_{\theta\in\mathcal K}\left\|\mathbb P_n\dot\psi_\theta-\mathbb{E}\dot\psi_\theta\right\|=o_p(1),
\end{align*}
uniformly over \(\theta\in\mathcal K\).
Therefore,
\begin{align}\label{eq_prf_prop_fixed_root_Psi}
    \dot{\wh\Psi}_{S,\Lambda}(\theta)
 ={}&\mathbb E\dot\psi_\theta
 +o_p(1).
\end{align}
At the target,
\begin{align*}
    A_0=\mathbb E\dot\psi_{\theta_0},
\end{align*}
the Lipschitz condition gives
\begin{align*}
    \|\mathbb{E}\dot\psi_\theta-A_0\|\le\mathbb{E} L_\psi\,\|\theta-\theta_0\|.
\end{align*}
Along the segment \(\theta_t\),
\begin{align*}
    \sup_{0\le t\le1}\|\theta_t-\theta_0\|\le\|\widehat\theta_{S,\Lambda}-\theta_0\|=o_p(1).
\end{align*}
Hence,
\begin{align*}
    \sup_{0\le t\le1}\|\mathbb{E}\dot\psi_{\theta_t}-A_0\|_{\rm F}=o_p(1).
\end{align*}
Combining the above estimate with \eqref{eq_prf_prop_fixed_root_Psi}, we have
\begin{align*}
    \sup_{0\le t\le1}\left\|\dot{\widehat\Psi}_{S,\Lambda}(\theta_t)-A_0\right\|=o_p(1).
\end{align*}
Integrating over $t\in[0,1]$ gives
\begin{align*}
\int_0^1
\dot{\widehat\Psi}_{S,\Lambda}(\theta_t)\,dt=A_0+o_p(1).
\end{align*}
Consequently, for
\[
 \wh J_n=\int_0^1\dot{\wh\Psi}_{S,\Lambda}
 (\theta_0+t(\wh\theta_{S,\Lambda}-\theta_0))\,dt,
\]
we have $\wh J_n\pto A_0$.
Since $A_0$ is nonsingular, $\wh J_n$ is nonsingular with probability tending to one and $\wh J_n^{-1}\pto A_0^{-1}$.
The exact expansion now gives
\[
 \sqrt n(\wh\theta_{S,\Lambda}-\theta_0)
 =-\wh J_n^{-1}\sqrt n\,\wh\Psi_{S,\Lambda}(\theta_0).
\]
Finally, \Cref{prop:supp_fixed_score} has established
\begin{align*}
    \sqrt n\,\widehat\Psi_{S,\Lambda}(\theta_0)\overset{d}{\longrightarrow}N\{0,\Omega_S(\Lambda)\}.
\end{align*}
In particular,
\begin{align*}
    \sqrt n\,\widehat\Psi_{S,\Lambda}(\theta_0)=O_p(1).
\end{align*}
Consider $\sqrt{n}(\wh{\theta}_{S,\Lambda}-\theta_0)$ and decompose
\begin{align*}
   \sqrt n(\widehat\theta_{S,\Lambda}-\theta_0)
={}-A_0^{-1}
\sqrt n\,\widehat\Psi_{S,\Lambda}(\theta_0)-(\widehat J_n^{-1}-A_0^{-1})
\sqrt n\,\widehat\Psi_{S,\Lambda}(\theta_0).
\end{align*}
The second term is $o_p(1)$.
Thus,
\begin{align*}
    \sqrt n(\widehat\theta_{S,\Lambda}-\theta_0)=-A_0^{-1}\sqrt n\,\widehat\Psi_{S,\Lambda}(\theta_0)+o_p(1).
\end{align*}
By Slutsky's theorem,
\begin{align*}
    \sqrt n(\widehat\theta_{S,\Lambda}-\theta_0)\overset{d}{\longrightarrow}N\!\left(0,\,A_0^{-1}\Omega_S(\Lambda)A_0^{-\mathsf T}\right).
\end{align*}
This completes the proof.
\end{proof}

\section{Oracle identity}
\label{supp:oracle}

\begin{proof}[Proof of \Cref{prop:oracle}]
Expanding \eqref{eq:omega} gives
\[
 \Omega_S(\Lambda)=\Var(\psi_0)-C_S\Lambda^{\mathsf T}
 -\Lambda C_S^{\mathsf T}+(1+r)\Lambda\Sigma_{SS}\Lambda^{\mathsf T}.
\]
After adding the ridge term in \eqref{eq:ridge_risk}, the part depending on $\Lambda$ is
\[
 (1+r)\tr\{W_0\Lambda(\Sigma_{SS}+\rho I)\Lambda^{\mathsf T}\}
 -2\tr(W_0\Lambda C_S^{\mathsf T}).
\]
Set $M_S=\Sigma_{SS}+\rho I$ and $\Lambda^\star=(1+r)^{-1}C_SM_S^{-1}$.
Since $(1+r)\Lambda^\star M_S=C_S$, direct expansion gives
\begin{align*}
 &(1+r)\tr\{W_0(\Lambda-\Lambda^\star)M_S
                   (\Lambda-\Lambda^\star)^{\mathsf T}\}\\
 &\quad=(1+r)\tr(W_0\Lambda M_S\Lambda^{\mathsf T})
 -2\tr(W_0\Lambda C_S^{\mathsf T})
 +\frac1{1+r}\tr(W_0C_SM_S^{-1}C_S^{\mathsf T}).
\end{align*}
Substituting the above expression into \eqref{eq:ridge_risk} yields \eqref{eq:completed_quadratic}.
First consider positive-definite $W$.
Then $W_0$ and $M_S$ are also positive definite and the quadratic term equals $(1+r)\|W_0^{1/2}(\Lambda-\Lambda^\star)M_S^{1/2}\|^2$ which is nonnegative and vanishes only at $\Lambda^\star$.
Setting $\Lambda=\Lambda^\star$ gives the minimum $\tr\{W_0\Var(\psi_0)\}-V_{\rho,W}(S)/(1+r)$ stated in \Cref{prop:oracle}.
Before taking trace, the same expansion reads
\[ \Omega_S(\Lambda)+(1+r)\rho\Lambda\Lambda^{\mathsf T} =\Var(\psi_0)-\frac{1}{1+r}C_SM_S^{-1}C_S^{\mathsf T} +(1+r)(\Lambda-\Lambda^\star)M_S(\Lambda-\Lambda^\star)^{\mathsf T},\]
whose last term is positive semidefinite for every $\Lambda$.
Hence $\Lambda^\star$ minimizes the penalized covariance in the positive-semidefinite order, as stated after \Cref{prop:oracle}.

For $S=\varnothing$, the cross-covariance is empty and $V_{\rho,W}(S)=0$.
If $S\subseteq T$, pad any coefficient matrix for $S$ with zero columns for the coordinates in $T\setminus S$.
This produces the same value of the criterion for $T$.
Minimization over the larger coefficient space therefore cannot increase the profiled risk.
The completed-quadratic identity then implies $V_{\rho,W}(S)\le V_{\rho,W}(T)$.
\end{proof}

\begin{proof}[Proof of \Cref{cor:oracle_safety}]
Fix $S\in\calS_B$ and write $M_S=\Sigma_{SS}+\rho I$.
Substitution of $\Lambda^\star_{S,\rho}=(1+r)^{-1}C_SM_S^{-1}$ into the expansion of $\Omega_S(\Lambda)$ in the preceding proof gives
\begin{align*}
 \Omega_S(\Lambda^\star_{S,\rho})
 ={}&\Var(\psi_0)
 -\frac{1}{1+r}C_S
   \{2M_S^{-1}-M_S^{-1}\Sigma_{SS}M_S^{-1}\}C_S^{\mathsf T}\\
 ={}&\Var(\psi_0)
 -\frac{1}{1+r}C_SM_S^{-1}(\Sigma_{SS}+2\rho I)
   M_S^{-1}C_S^{\mathsf T},
\end{align*}
where the second equality uses $M_S=\Sigma_{SS}+\rho I$.
The middle matrix $M_S^{-1}(\Sigma_{SS}+2\rho I)M_S^{-1}$ is positive definite because $M_S$ and $\Sigma_{SS}+2\rho I$ are positive definite.
Its congruence by $C_S$ is therefore positive semidefinite, which proves \eqref{eq:oracle_safety}.
Congruence by the nonsingular matrix $A_0^{-1}$ preserves the positive-semidefinite order and gives the corresponding comparison of asymptotic covariance matrices.

Finally,
\[
 M_S^{-1}(\Sigma_{SS}+2\rho I)M_S^{-1}
 =M_S^{-1}+\rho M_S^{-2}.
\]
Taking the $W_0$-weighted trace in \eqref{eq:oracle_safety} and using the definition of $V_{\rho,W}(S)$ yields the equality in \eqref{eq:oracle_weighted_safety}.
Since $C_SM_S^{-2}C_S^{\mathsf T}$ is positive semidefinite and $W_0$ is positive definite, its $W_0$-weighted trace is nonnegative.
The asserted inequality follows.
\end{proof}

\subsection{Marginal inferential value}
\label{supp:marginal_value}

\begin{remark}[Marginal inferential value]
\label{rem:marginal_value}
Let $S\in\calS_B$ and $c\notin S$ with $S\cup\{c\}\in\calS_B$.
Write $M_S=\Sigma_{SS}+\rho I$, $C_c=\Cov(\psi_0,\Phi_{c,0})$, $\Sigma_{Sc}=\Cov(\Phi_{S,0},\Phi_{c,0})=\Sigma_{cS}^{\mathsf T}$, and
\[
  \wt C_c=C_c-C_SM_S^{-1}\Sigma_{Sc},
  \qquad
  \wt M_c=\Sigma_{cc}+\rho I-\Sigma_{cS}M_S^{-1}\Sigma_{Sc}.
\]
The block inverse of $\Sigma_{S\cup\{c\},S\cup\{c\}}+\rho I$ gives
\[
  V_{\rho,W}(S\cup\{c\})-V_{\rho,W}(S)
  =\tr\{W_0\wt C_c\wt M_c^{-1}\wt C_c^{\mathsf T}\}.
\]
If $\Sigma_{SS}$ is nonsingular, as $\rho\to0$, $\wt C_c$ and $\wt M_c-\rho I$ become the covariance between $\psi_0$ and the residual of $\Phi_{c,0}$ after linear projection on $\Phi_{S,0}$, and the variance of that residual.
A configuration therefore adds value only through the part of its feature that the design does not already contain, and a feature that is already nearly a linear function of the selected ones adds little, however accurate it is as a prediction.
\end{remark}

\subsection{Positive-semidefinite design weights}\label{supp:psd_proof}

The proof of \Cref{prop:oracle} above assumed that $W$, and hence $W_0=A_0^{-\mathsf T}WA_0^{-1}$, is positive definite.
Our main results allow any nonzero $W\succeq0$, for example the rank-one weight $W=\ell\ell^{\mathsf T}$ of \Cref{prop:psd_weight}.
This subsection extends the preceding proofs to singular $W$.
Throughout, $M_S=\Sigma_{SS}+\rho I$, which is positive definite because $\rho>0$, and $W_0^{1/2}$ denotes the symmetric square root of $W_0\succeq0$.

\begin{corollary}[Targeting a single linear combination]
\label{prop:psd_weight}
Let $W=\ell\ell^{\mathsf T}$ for some $\ell\in\R^p\setminus\{0\}$, and write $\varphi_\ell=\ell^{\mathsf T}A_0^{-1}\psi_0$.
For every $S\in\calS_B$,
\[
 V_{\rho,\ell\ell^{\mathsf T}}(S)=\Cov(\varphi_\ell,\Phi_{S,0})(\Sigma_{SS}+\rho I)^{-1}\Cov(\Phi_{S,0},\varphi_\ell),
\]
and the oracle-weighted estimator of $\ell^{\mathsf T}\theta_0$ has asymptotic variance
\[
 \ell^{\mathsf T}A_0^{-1}\Omega_S(\Lambda^\star_{S,\rho})A_0^{-\mathsf T}\ell
 \le\Var(\varphi_\ell)-\frac{V_{\rho,\ell\ell^{\mathsf T}}(S)}{1+r}.
\]
\end{corollary}
Up to sign, $\varphi_\ell$ is the influence function of the labeled-only estimator of $\ell^{\mathsf T}\theta_0$:
\[
 \ell^{\mathsf T}(\hat\theta-\theta_0)
 =-n^{-1}\sum_i\varphi_\ell(X_i,Y_i)+o_p(n^{-1/2}).
\]
Thus $V_{\rho,\ell\ell^{\mathsf T}}$ is a ridge-regularized squared covariance between this influence function and the selected features.
A rank-one $W$ therefore ranks designs by what they contribute to the linear combination of interest, while \Cref{cor:oracle_safety} still guarantees that the matrix weight does not inflate the variance of any other linear combination.
With restricted weights, as in \Cref{sec:real_lucas}, the weight itself depends on $W$, and \Cref{cor:lucas_oracle} gives the corresponding statement.

\begin{proof}[Proof of \Cref{prop:oracle} for singular $W$, and of \Cref{prop:psd_weight}]\hfill\break
We first check the identity \eqref{eq:completed_quadratic}.
The expansion in the proof of \Cref{prop:oracle} only uses that $W_0$ and $M_S$ are symmetric and that $M_S$ is invertible; neither step requires $W_0$ to be nonsingular.
Thus \eqref{eq:completed_quadratic} holds for every $W\succeq0$.
Then, the quadratic term of \eqref{eq:completed_quadratic} can be written as
\[ (1+r)\tr\bigl\{W_0(\Lambda-\Lambda^\star_{S,\rho})M_S(\Lambda-\Lambda^\star_{S,\rho})^{\mathsf T}\bigr\} =(1+r)\bigl\|W_0^{1/2}(\Lambda-\Lambda^\star_{S,\rho})M_S^{1/2}\bigr\|_{\rm F}^2,\]
which is nonnegative.
Hence $\Lambda^\star_{S,\rho}$ minimizes $Q_{\rho,W}(S,\cdot)$.
The term vanishes if and only if $W_0^{1/2}(\Lambda-\Lambda^\star_{S,\rho})M_S^{1/2}=0$.
Because $M_S^{1/2}$ is invertible, this is equivalent to $W_0^{1/2}(\Lambda-\Lambda^\star_{S,\rho})=0$, and, multiplying by $W_0^{1/2}$ or using that $W_0$ and $W_0^{1/2}$ have the same kernel, to $W_0(\Lambda-\Lambda^\star_{S,\rho})=0$.
The set of minimizers is therefore $\{\Lambda^\star_{S,\rho}+\Delta:W_0\Delta=0\}$, which reduces to $\{\Lambda^\star_{S,\rho}\}$ exactly when $W_0$, equivalently $W$, is nonsingular.
Setting $\Lambda=\Lambda^\star_{S,\rho}$ in \eqref{eq:completed_quadratic} gives the minimum $\tr\{W_0\Var(\psi_0)\}-V_{\rho,W}(S)/(1+r)$ stated in \Cref{prop:oracle}.

Next, we consider the inferential value.
Writing $V_{\rho,W}(S)=\tr\{W_0^{1/2}C_SM_S^{-1}C_S^{\mathsf T}W_0^{1/2}\}$ shows that $V_{\rho,W}(S)\ge0$, since $M_S^{-1}\succ0$.
For $S=\varnothing$ there are no selected features, so $V_{\rho,W}(\varnothing)=0$.
For monotonicity, this minimum gives $V_{\rho,W}(S)=(1+r)[\tr\{W_0\Var(\psi_0)\}-\min_\Lambda Q_{\rho,W}(S,\Lambda)]$.
If $S\subseteq T$, any weight for $S$ can be padded with zero columns for the coordinates in $T\setminus S$ without changing the criterion, so the minimum over weights for $T$ is at most the minimum over weights for $S$.
We can still conclude that $V_{\rho,W}(S)\le V_{\rho,W}(T)$.

Now, we examine the safety.
The matrix identity \eqref{eq:oracle_safety} of \Cref{cor:oracle_safety} is a statement about $\Lambda^\star_{S,\rho}$ alone, which does not involve $W$, so it holds unchanged.
In the weighted identity \eqref{eq:oracle_weighted_safety}, the only place where definiteness was used is the sign of the last term, and\[ \tr\{W_0C_SM_S^{-2}C_S^{\mathsf T}\}=\tr\{W_0^{1/2}C_SM_S^{-2}C_S^{\mathsf T}W_0^{1/2}\}\ge0\]for every $W_0\succeq0$.
Therefore, the safety is guaranteed.
Moreover, the proofs of \Cref{lem:B_perturb}, \Cref{thm:exact}, \Cref{prop:supp_explicit}, \Cref{prop:selector_reduction}, and \Cref{thm:greedy} use $W$ and $W_0$ only through the upper bounds $\norm{W}_{\rm op}$ and $\norm{W_0}_{\rm op}$ and through the perturbation bound $\norm{\wh W_m-W_0}_{\rm op}$.
None of them uses a lower bound on the eigenvalues of $W$, so they apply verbatim to singular $W$, with constants that depend on $W$ only through its norm.

Finally, for \Cref{prop:psd_weight}, let $W=\ell\ell^{\mathsf T}$ and $b=A_0^{-\mathsf T}\ell$.
Then $W_0=A_0^{-\mathsf T}\ell\ell^{\mathsf T}A_0^{-1}=bb^{\mathsf T}$, and $b^{\mathsf T}\psi_0=\ell^{\mathsf T}A_0^{-1}\psi_0=\varphi_\ell$.
Using $\tr(bb^{\mathsf T}X)=b^{\mathsf T}Xb$,\[ V_{\rho,\ell\ell^{\mathsf T}}(S)=b^{\mathsf T}C_SM_S^{-1}C_S^{\mathsf T}b, \qquad C_S^{\mathsf T}b=\Cov(\Phi_{S,0},b^{\mathsf T}\psi_0)=\Cov(\Phi_{S,0},\varphi_\ell),\]which is the displayed formula for the value.
For the variance bound, note that $\ell^{\mathsf T}A_0^{-1}\Omega A_0^{-\mathsf T}\ell=b^{\mathsf T}\Omega b=\tr(W_0\Omega)$ for every matrix $\Omega$, and in particular $\tr\{W_0\Var(\psi_0)\}=\Var(b^{\mathsf T}\psi_0)=\Var(\varphi_\ell)$.
The bound is therefore \eqref{eq:oracle_weighted_safety} with $W=\ell\ell^{\mathsf T}$, which has been established before.
\end{proof}

\subsection{Efficiency bound and the joint choice of actions and selectors}
\label{supp:joint}

This subsection proves \Cref{prop:efficiency_bound} and \Cref{thm:joint}, gives a fixed-ridge version of the theorem, and extends it to estimating functions that are affine in the response.
Throughout, $\Sigma^+$ denotes the Moore--Penrose inverse of a positive semidefinite matrix $\Sigma$.

\par\addvspace{6pt}\noindent\textbf{Two facts about the value.}
Fix a design $S$ and write $C=C_S$ and $\Sigma=\Sigma_{SS}$.
First, the rows of $C$ lie in the range of $\Sigma$. Indeed, if $\Sigma u=0$, then $\Var(u^{\mathsf T}\Phi_{S,0})=0$, so $u^{\mathsf T}\Phi_{S,0}$ is almost surely constant and $Cu=\Cov(\psi_0,u^{\mathsf T}\Phi_{S,0})=0$.
Let $L=C\Sigma^+(\Phi_{S,0}-\E\Phi_{S,0})$. Then $\Cov(\psi_0-L,\Phi_{S,0})=C-C\Sigma^+\Sigma=0$, because $\Sigma^+\Sigma$ is the projection onto the range of $\Sigma$, so $L$ is the linear projection of $\psi_0$ on the centered features, and $\Var(L)=C\Sigma^+C^{\mathsf T}$.

Second, write $\Sigma=\sum_j\lambda_je_je_j^{\mathsf T}$ with $\lambda_j\ge0$. Because the rows of $C$ lie in the span of the $e_j$ with $\lambda_j>0$,
\begin{equation}
 C(\Sigma+\rho I)^{-1}C^{\mathsf T}=\sum_{j:\lambda_j>0}\frac{Ce_je_j^{\mathsf T}C^{\mathsf T}}{\lambda_j+\rho}
 \preceq\sum_{j:\lambda_j>0}\frac{Ce_je_j^{\mathsf T}C^{\mathsf T}}{\lambda_j}=C\Sigma^+C^{\mathsf T},
 \label{eq:supp_joint_limit}
\end{equation}
and the left-hand side increases to the right-hand side as $\rho\downarrow0$. Hence $V_{\rho,W}(S)\le\tr(W_0C\Sigma^+C^{\mathsf T})$ for every $\rho>0$, and the limit $V_{0,W}(S)=\lim_{\rho\downarrow0}V_{\rho,W}(S)=\tr(W_0C\Sigma^+C^{\mathsf T})$ exists. This limit does not change when the features are standardized, because standardization does not change their linear span. For scalar $\psi_0$ and $W_0=1$, the Cauchy--Schwarz inequality gives the variational form
\begin{equation}
 V_{0,1}(S)=\Var(L)=\sup_b\frac{\Cov(\psi_0,b^{\mathsf T}\Phi_{S,0})^2}{\Var(b^{\mathsf T}\Phi_{S,0})},
 \label{eq:supp_joint_sup}
\end{equation}
with the supremum over $b$ such that $\Var(b^{\mathsf T}\Phi_{S,0})>0$, and with equality at $b^{\mathsf T}(\Phi_{S,0}-\E\Phi_{S,0})=L$. In particular, the value of a design is at least the value of any single linear combination of its features.

\begin{proof}[Proof of \Cref{prop:efficiency_bound}]
By the second fact, it suffices to show $C\Sigma^+C^{\mathsf T}=\Var(L)\preceq\Var\{\E(\psi_0\mid X)\}$.
The projection $L$ is a function of $O$. Write $\mu_O=\E(\psi_0\mid O)$. Since $\psi_0-\mu_O$ is uncorrelated with every square-integrable function of $O$, and $\psi_0-L$ is uncorrelated with $\Phi_{S,0}$ and hence with $L$,
\[
 \Cov(L,\mu_O-L)=\Cov(L,\psi_0-L)-\Cov(L,\psi_0-\mu_O)=0.
\]
Therefore $\Var(\mu_O)=\Var(L)+\Var(\mu_O-L)\succeq\Var(L)$.
Finally, $\psi_0$ is a function of $(X,Y)$, and $H$ and $Y$ are conditionally independent given $X$ under \Cref{cond:sampling}, so $\mu_O=\E(\psi_0\mid X,H)=\E(\psi_0\mid X)$.
Taking the $W_0$-weighted trace, which preserves the positive semidefinite order because $W_0\succeq0$, gives the result.
\end{proof}

\begin{proof}[Proof of \Cref{thm:joint}]
Write $\varepsilon=Y-m(X)$, which is uncorrelated with every function of $X$, and $\tau_k^2=\E\{\sigma_k(Z)^2\}$. Because $Z$ is independent of $(X_0,Y)$ and $\Pbb(Z\notin R_k)\ge1-\pi_{\max}$, we have $\tau_k^2\ge(1-\pi_{\max})\sigma_b^2$. Because the $U_a$ have mean zero and are independent of each other and of $(X,Y)$, every term that contains exactly one factor $U_a$ has mean zero. We use \eqref{eq:supp_joint_sup} throughout, with $\psi_0=Y-\theta_0$.

\emph{Part (i).} For the generalist with the constant gate, $\Cov(Y,H_0)=\Cov(m+\varepsilon,m+\sigma_gU_0)=v$ and $\Var(H_0)=v+\sigma_g^2$, so its value is $v^2/(v+\sigma_g^2)$. For the specialists with constant gates, $\Cov(Y,H_k)=v$, $\Var(H_k)=v+\tau_k^2$, and $\Cov(H_j,H_k)=v$ for $j\ne k$. With $D=\diag(\tau_1^2,\ldots,\tau_K^2)$ and $\mathbf1=(1,\ldots,1)^{\mathsf T}$, the feature covariance is $v\mathbf1\mathbf1^{\mathsf T}+D\succeq D\succ0$, so
\[
 V_{0,1}=v^2\mathbf1^{\mathsf T}(v\mathbf1\mathbf1^{\mathsf T}+D)^{-1}\mathbf1
 \le v^2\mathbf1^{\mathsf T}D^{-1}\mathbf1=v^2\sum_k\tau_k^{-2}\le\frac{Kv^2}{(1-\pi_{\max})\sigma_b^2}.
\]

\emph{Part (ii).} Let $\Phi_k=\ind\{Z\in R_k\}H_k$. Because the regions partition the range of $Z$,
\[
 \sum_k\Phi_k=m(X)+\sum_k\ind\{Z\in R_k\}\sigma_k(Z)U_k.
\]
Hence $\Cov(Y,\sum_k\Phi_k)=v$ and $\Var(\sum_k\Phi_k)=v+\sum_k\E[\ind\{Z\in R_k\}\sigma_k(Z)^2]\le v+\sigma_s^2$, because $\sigma_k\le\sigma_s$ on $R_k$. By the variational form, the gated specialists have value at least $v^2/(v+\sigma_s^2)$.

\emph{Part (iii).} Let $g$ be a selector candidate of the generalist, with values in $[0,1]$ and $\Phi=g(Z)H_0$. If $\E g(Z)^2=0$, the value is zero. Otherwise, independence gives $\Cov(Y,\Phi)=\E\{g(Z)\}\Cov(Y,m)=\E\{g(Z)\}v$ and $\Var(\Phi)=\Var\{g(Z)m(X)\}+\sigma_g^2\E\{g(Z)^2\}\ge\sigma_g^2\E\{g(Z)^2\}$. Since $\{\E g(Z)\}^2\le\E\{g(Z)^2\}$, the value is at most $v^2/\sigma_g^2$.

\emph{Two-step choice.} Under the budget $B=K$, a feasible design contains either one configuration of the generalist or configurations of specialists only, since the generalist and any specialist together cost more than $K$. The condition $\sigma_b^2>K(v+\sigma_g^2)/(1-\pi_{\max})$ is equivalent to $Kv^2/\{(1-\pi_{\max})\sigma_b^2\}<v^2/(v+\sigma_g^2)$. By part (i) and monotonicity of $V_{0,1}$, which is inherited from \Cref{prop:oracle} through the limit in \eqref{eq:supp_joint_limit}, every set of specialists with constant gates has a smaller value than the generalist with its constant gate, so selection by ungated value acquires the generalist. For selection by mean squared error, $\E(Y-H_k)^2=\E\Var(Y\mid X)+\tau_k^2\ge\E\Var(Y\mid X)+(1-\pi_{\max})\sigma_b^2$, and the condition implies $(1-\pi_{\max})\sigma_b^2>K(v+\sigma_g^2)>\sigma_g^2$, so the generalist has the smallest error, $\E\Var(Y\mid X)+\sigma_g^2$; it is chosen first and exhausts the budget. In both cases, part (iii) bounds the value after gating by $v^2/\sigma_g^2$. The design of gated specialists is feasible, so by part (ii) the best design has value at least $v^2/(v+\sigma_s^2)$. Since $V^\ast_1=\Var\{\E(Y\mid X)\}=v$, this is a fraction at least $v/(v+\sigma_s^2)$ of the efficiency bound, and dividing the two values gives the ratio bound.
\end{proof}

\par\addvspace{6pt}\noindent\textbf{A fixed ridge.}
\Cref{thm:joint} compares designs by $V_{0,1}$, whereas the method uses a fixed $\rho>0$ with standardized features (\Cref{supp:scaling}). The conclusion persists at a fixed $\rho$ when each action uses the centered score map $\Gamma_{a,\theta}=H_a-\theta$.

\begin{corollary}[Fixed ridge]\label{cor:supp_joint_ridge}
In the setting of \Cref{thm:joint}, let each action use $\Gamma_{a,\theta}=H_a-\theta$, let every region $R_k$ have positive probability, standardize the features, and fix $\rho>0$. Then the following hold.
\begin{enumerate}[label=(\roman*)]
\item With constant gates, the generalist has value $v^2/\{(1+\rho)(v+\sigma_g^2)\}$, and the $K$ specialists together have value at most $Kv^2/\{(1-\pi_{\max})\sigma_b^2\}$.
\item With the selectors $\ind\{Z\in R_k\}$, the $K$ specialists together have value at least $v^2/\{(1+\rho)(v+\sigma_s^2)\}$.
\item With any of its selector candidates, the generalist has value at most $v^2/\{(1+\rho)(v+\sigma_g^2)\}$, with equality for the constant gate.
\end{enumerate}
Consequently, if $\sigma_b^2>K(1+\rho)(v+\sigma_g^2)/(1-\pi_{\max})$, a two-step choice by either criterion of \Cref{thm:joint} acquires only the generalist, the oracle design attains a fraction at least $v/\{(1+\rho)(v+\sigma_s^2)\}$ of $V^\ast_1$, and the ratio of the two values is at most $(v+\sigma_s^2)/(v+\sigma_g^2)\le(v+\sigma_s^2)/\sigma_g^2$.
\end{corollary}

\begin{proof}
Let a feature vector have covariance $\Sigma$ and cross-covariance $C$ with $\psi_0$, and let $D$ be the diagonal of $\Sigma$. After standardization, the value at $\rho$ is
\[
 CD^{-1/2}(D^{-1/2}\Sigma D^{-1/2}+\rho I)^{-1}D^{-1/2}C^{\mathsf T}=C(\Sigma+\rho D)^{-1}C^{\mathsf T},
\]
which equals $C^2/\{(1+\rho)\Sigma\}$ for a single feature and $\sum_kC_k^2/\{(1+\rho)\Sigma_{kk}\}$ when $\Sigma$ is diagonal. Write $\mu=\E m(X)=\theta_0$; the features below are evaluated at $\theta_0$.

\emph{Part (i).} With a constant gate, the centered feature $H_a-\theta_0$ differs from $H_a$ by a constant, so $C$ and $\Sigma$ are those in the proof of \Cref{thm:joint}. For the generalist, $C=v$ and $\Sigma=v+\sigma_g^2$, which gives the stated value. For the specialists, \eqref{eq:supp_joint_limit} applied to the standardized features shows that the value at $\rho$ is at most $V_{0,1}$, which standardization does not change, and part (i) of \Cref{thm:joint} bounds $V_{0,1}$.

\emph{Part (ii).} Let $\Phi_k=\ind\{Z\in R_k\}(H_k-\theta_0)=\ind\{Z\in R_k\}\{m(X)-\mu+\sigma_k(Z)U_k\}$, and $\pi_k=\Pbb(Z\in R_k)$. Since $Z$ is independent of $(X_0,Y)$ and the $U_k$ have mean zero, $\E\Phi_k=0$, and $\Phi_j\Phi_k=0$ for $j\ne k$ because the regions are disjoint, so $\Sigma$ is diagonal. Moreover, $C_k=\Cov(Y,\Phi_k)=\pi_kv$ and $\Sigma_{kk}=\pi_kv+\E[\ind\{Z\in R_k\}\sigma_k(Z)^2]\le\pi_k(v+\sigma_s^2)$. Hence the value is
\[
 \sum_k\frac{\pi_k^2v^2}{(1+\rho)\Sigma_{kk}}\ge\sum_k\frac{\pi_kv^2}{(1+\rho)(v+\sigma_s^2)}=\frac{v^2}{(1+\rho)(v+\sigma_s^2)}.
\]

\emph{Part (iii).} If $\E g(Z)^2=0$, the value is zero. Otherwise, for a selector candidate $g$, the feature $g(Z)(H_0-\theta_0)$ has mean zero, $C=\E\{g(Z)\}v$, and variance $\E\{g(Z)^2\}(v+\sigma_g^2)$. Since $\{\E g(Z)\}^2\le\E\{g(Z)^2\}$, its value is $\{\E g(Z)\}^2v^2/[(1+\rho)(v+\sigma_g^2)\E\{g(Z)^2\}]\le v^2/\{(1+\rho)(v+\sigma_g^2)\}$, with equality for $g\equiv1$.

\emph{Two-step choice.} The condition is equivalent to $Kv^2/\{(1-\pi_{\max})\sigma_b^2\}<v^2/\{(1+\rho)(v+\sigma_g^2)\}$, so by part (i) and the monotonicity of the value in the design (\Cref{prop:oracle}), selection by ungated value acquires the generalist. The mean squared errors do not depend on the score map, and the condition implies $(1-\pi_{\max})\sigma_b^2>\sigma_g^2$, so selection by mean squared error also acquires the generalist, as in the proof of \Cref{thm:joint}. Parts (ii) and (iii) then give the fraction of $V^\ast_1=v$ and the ratio bound $(v+\sigma_s^2)/(v+\sigma_g^2)\le(v+\sigma_s^2)/\sigma_g^2$, in which the factor $1+\rho$ cancels.
\end{proof}

\par\addvspace{6pt}\noindent\textbf{Estimating functions affine in the response.}
Suppose $Y$ is scalar and $\psi_\theta(X,Y)=\alpha_\theta(X_0)+\beta_\theta(X_0)Y$ with $\beta_\theta(X_0)\in\R^p$, as for linear regression, $\psi_\theta=X_0(Y-X_0^{\mathsf T}\theta)$, and logistic regression, $\psi_\theta=R(X_0)[Y-\operatorname{expit}\{R(X_0)^{\mathsf T}\theta\}]$. Keep the setting of \Cref{thm:joint}, except that each action uses the pseudo-score $\Gamma_{a,\theta}=\psi_\theta(X,H_a)$ and $W\succeq0$ is general. Write $\mu(X)=\E(\psi_0\mid X)=\E(\psi_0\mid X_0)$, $\beta=\beta_{\theta_0}(X_0)$, $V_\mu=\Var\{\mu(X)\}$ and $B_\beta=\E(\beta\beta^{\mathsf T})$, and assume $B_\beta\succ0$. Then $V^\ast_W=\tr(W_0V_\mu)$, and with $\eta=\tr(W_0V_\mu B_\beta^{-1}V_\mu)$ the following hold.

\begin{proposition}\label{prop:supp_joint_affine}
In this setting, the following hold.
\begin{enumerate}[label=(\roman*)]
\item With constant gates, the generalist has value $\tr\{W_0V_\mu(V_\mu+\sigma_g^2B_\beta)^{-1}V_\mu\}$, and the $K$ specialists together have value at most $K\eta/\{(1-\pi_{\max})\sigma_b^2\}$.
\item With the selectors $\ind\{Z\in R_k\}$, the $K$ specialists together have value at least $\tr\{W_0V_\mu(V_\mu+\sigma_s^2B_\beta)^{-1}V_\mu\}$, which tends to $V^\ast_W$ as $\sigma_s\to0$.
\item With any of its selector candidates, the generalist has value at most $\eta/\sigma_g^2$.
\end{enumerate}
\end{proposition}

\begin{proof}
At $\theta_0$, $\Gamma_a=\mu(X)+\beta\,\sigma_a(Z)U_a$, where $\sigma_0\equiv\sigma_g$. Since $\E\mu(X)=\E\psi_0=0$ and $\psi_0-\mu(X)$ is uncorrelated with every function of $X$, we have $\Cov(\psi_0,\Gamma_a)=V_\mu$, $\Var(\Gamma_a)=V_\mu+\E\{\sigma_a(Z)^2\}B_\beta$, and $\Cov(\Gamma_j,\Gamma_k)=V_\mu$ for $j\ne k$. For a design $S$ and a fixed matrix $L$, the span of $L\Phi_{S,0}$ lies in the span of $\Phi_{S,0}$, so by the first fact above the value of $S$ is at least the value of the single feature $L\Phi_{S,0}$.

For part (i), the generalist's value is $\tr\{W_0V_\mu(V_\mu+\sigma_g^2B_\beta)^{-1}V_\mu\}$ by definition. For the specialists, the cross-covariance is $\mathbf1^{\mathsf T}\otimes V_\mu$ and the feature covariance is $\mathbf1\mathbf1^{\mathsf T}\otimes V_\mu+D\otimes B_\beta\succeq D\otimes B_\beta\succ0$, so the value is at most $\sum_k\tau_k^{-2}\tr(W_0V_\mu B_\beta^{-1}V_\mu)\le K\eta/\{(1-\pi_{\max})\sigma_b^2\}$.
For part (ii), the sum of the gated specialist features is $\mu(X)+\beta\sum_k\ind\{Z\in R_k\}\sigma_k(Z)U_k$, with cross-covariance $V_\mu$ and covariance at most $V_\mu+\sigma_s^2B_\beta$ in the positive semidefinite order, which gives the lower bound. As $\sigma_s\to0$, $V_\mu(V_\mu+\sigma_s^2B_\beta)^{-1}V_\mu\to V_\mu$, which follows from the eigendecomposition of $B_\beta^{-1/2}V_\mu B_\beta^{-1/2}$.
For part (iii), the gated generalist feature $g(Z)\Gamma_0$ has cross-covariance $\E\{g(Z)\}V_\mu$ and covariance at least $\sigma_g^2\E\{g(Z)^2\}B_\beta$, so its value is at most $\{\E g(Z)\}^2\eta/[\sigma_g^2\E\{g(Z)^2\}]\le\eta/\sigma_g^2$.
\end{proof}

As in \Cref{thm:joint}, assume $V^\ast_W>0$ (for regression targets, this holds when the working model is misspecified, as in \Cref{sec:sim_full}, or conditions on a subvector $R(X)$ of the full covariates $X$, as in \Cref{sec:real_lucas}, whereas a correctly specified regression on all of $X$ has $\mu(X)\equiv0$ and $V^\ast_W=0$). Then $\tr\{W_0V_\mu(V_\mu+\sigma_s^2B_\beta)^{-1}V_\mu\}>0$. If $K\eta/\{(1-\pi_{\max})\sigma_b^2\}$ is smaller than the ungated value of the generalist, selection by ungated value acquires the generalist, and the same holds for selection by mean squared error once $(1-\pi_{\max})\sigma_b^2>\sigma_g^2$. The ratio of the value of any such two-step choice to the best value is then at most $\eta/[\sigma_g^2\tr\{W_0V_\mu(V_\mu+\sigma_s^2B_\beta)^{-1}V_\mu\}]$, which tends to zero as $\sigma_g\to\infty$.

\section{Value estimation and exact design}
\label{supp:value}

For a fixed finite library, define empirical moments at a generic $\theta$ by $\wh A_m(\theta)$, $\wh C_{S,m}(\theta)$, and $\wh\Sigma_{SS,m}(\theta)$.
Their population counterparts at $\theta_0$ are $A_0$, $C_S$, and $\Sigma_{SS}$.
The following lemma compares the empirical moments evaluated at the pilot $\wt \theta_m$ with their population counterparts at $\theta_0$.
It shows that the total error has two sources: pilot substitution error and empirical sampling error.

\begin{lemma}[Uniform moment perturbation]
\label{lem:moment_perturb}
Under Conditions~\ref{cond:score}--\ref{cond:feature} of the main paper,
\begin{gather*}
 \norm{\wh A_m(\wt\theta_m)-A_0}_{\rm F}
 =O_p\{\norm{\wt\theta_m-\theta_0}_2+m^{-1/2}\},\\
 \max_{S\in\calS_B}\left[
 \norm{\wh C_{S,m}(\wt\theta_m)-C_S}_{\rm F}
 +\norm{\wh\Sigma_{SS,m}(\wt\theta_m)-\Sigma_{SS}}_{\rm F}
 \right]
  =O_p\{\norm{\wt\theta_m-\theta_0}_2+m^{-1/2}\}.
\end{gather*}
\end{lemma}

\begin{proof}
To simplify the notation, we write
\begin{align*}
 \wh\mu_\psi(\theta)&=\mathbb P_m\psi_\theta,
 &\wh\mu_S(\theta)&=\mathbb P_m\Phi_{S,\theta},\\
 \wh R_S(\theta)&=\mathbb P_m(\psi_\theta\Phi_{S,\theta}^{\mathsf T}),
 &\wh G_S(\theta)&=\mathbb P_m(\Phi_{S,\theta}\Phi_{S,\theta}^{\mathsf T}).
\end{align*}
Using empirical covariances with divisor $m$,
\begin{equation}
 \wh C_{S,m}(\theta)=\wh R_S(\theta)
 -\wh\mu_\psi(\theta)\wh\mu_S(\theta)^{\mathsf T},
 \qquad
 \wh\Sigma_{SS,m}(\theta)=\wh G_S(\theta)
 -\wh\mu_S(\theta)\wh\mu_S(\theta)^{\mathsf T}.
 \label{eq:supp_raw_moments}
\end{equation}
The conclusion is unchanged if divisor $m-1$ is used.

We first evaluate these quantities at $\theta_0$.
Each scalar coordinate of $\dot\psi_0$, $\psi_0$, $\Phi_{S,0}$, $\psi_0\Phi_{S,0}^{\mathsf T}$, and $\Phi_{S,0}\Phi_{S,0}^{\mathsf T}$ has finite variance, because, for example,
\begin{align*}
    \|\dot\psi_{0}\|_F\le F_{\psi},\quad \mathbb{E}(F_{\psi}^4)<\infty.
\end{align*}
Hence, coordinatewise
\begin{align*}
    \widehat A_m(\theta_0)-A_0=O_p(m^{-1/2}),
\end{align*}
where $\widehat A_m(\theta_0)=\mathbb{P}_m \dot\psi_{0}$.
The same reasoning applies to \(\widehat\mu_\psi(\theta_0)\) and \(\widehat\mu_S(\theta_0)\).

For the product moment, consider a scalar coordinate, for example, \(\psi_{0,j}\Phi_{S,0,\ell}\).
Its second moment is bounded by
\begin{align*}
    \mathbb E\left(\psi_{0,j}^2\Phi_{S,0,\ell}^2\right)\le\mathbb E\left(\|\psi_0\|_2^2\|\Phi_{S,0}\|_2^2\right)\le\{\mathbb E\|\psi_0\|_2^4\}^{1/2}\{\mathbb E\|\Phi_{S,0}\|_2^4\}^{1/2}<\infty,
\end{align*}
by Cauchy–Schwarz.
Therefore,
\begin{align*}
    \widehat R_S(\theta_0)-R_S(\theta_0)=O_p(m^{-1/2}).
\end{align*}
Likewise,
\begin{align*}
    \widehat G_S(\theta_0)-G_S(\theta_0)=O_p(m^{-1/2}).
\end{align*}
Condition~\ref{cond:feature} of the main paper bounds the library size by $M_0$, so there are at most $2^{M_0}$ feasible designs, and their feature dimensions are bounded.
Taking the maximum over \(S\in\mathcal S_B\) therefore preserves this order.
Indeed, the last two claims follow from Cauchy--Schwarz and the fourth-moment envelopes.
Equation \eqref{eq:supp_raw_moments} and stochastic boundedness of the empirical means then give
\begin{equation}
 \norm{\wh A_m(\theta_0)-A_0}_{\rm F}
 +\max_{S\in\calS_B}\{
 \norm{\wh C_{S,m}(\theta_0)-C_S}_{\rm F}
 +\norm{\wh\Sigma_{SS,m}(\theta_0)-\Sigma_{SS}}_{\rm F}\}=O_p(m^{-1/2}).
 \label{eq:supp_moments_at_truth}
\end{equation}

It remains to control substitution of the pilot $\wt \theta_m$.
Let $L_\psi$ and $L_\Phi$ denote common local Lipschitz envelopes, enlarged if necessary to dominate the corresponding functions at $\theta_0$.
Pilot consistency gives $\Pbb(\wt\theta_m\in\calN)\to1$, and the bounds below hold on this event.
The Lipschitz condition for the Jacobian gives
\begin{align*}
    \|\dot\psi_{\widetilde\theta_m}-\dot\psi_{\theta_0}\|_{\rm F}\le L_\psi\norm{\wt\theta_m-\theta_0}_2.
\end{align*}
Therefore, the derivative average satisfies
\[
 \norm{\wh A_m(\wt\theta_m)-\wh A_m(\theta_0)}_{\rm F}\le\mathbb{P}_m \|\dot\psi_{\widetilde\theta_m}-\dot\psi_{\theta_0}\|_{\rm F}
 \le \mathbb P_m L_\psi\,\norm{\wt\theta_m-\theta_0}_2.
\]
Since $\mathbb E L_\psi<\infty$, we have
\begin{align*}
    \mathbb P_mL_\psi=O_p(1),
\end{align*}
and hence
\begin{align*}
    \|\widehat A_m(\widetilde\theta_m)-\widehat A_m(\theta_0)\|_{\rm F}=O_p(\norm{\wt\theta_m-\theta_0}_2).
\end{align*}

For the product moment, use the inequality $\|uv^{\mathsf T}-u'v'^{\mathsf T}\| \le\|u-u'\|\|v\|+\|u'\|\|v-v'\|$ and set
\begin{align*}
    u=\psi_{\widetilde\theta_m},\quad
u'=\psi_{\theta_0},\quad
v=\Phi_{S,\widetilde\theta_m},\quad
v'=\Phi_{S,\theta_0}.
\end{align*}
Then
\begin{align*}
    \|u-u'\|_2\le L_\psi\norm{\wt\theta_m-\theta_0}_2,\quad\|v-v'\|_2\le L_\Phi\norm{\wt\theta_m-\theta_0}_2,
\end{align*}
while
\begin{align*}
    \|v\|_2\le F_\Phi,\quad\|u'\|_2\le F_\psi.
\end{align*}
Consequently
\begin{align*}
\left\|
\psi_{\widetilde\theta_m}
\Phi_{S,\widetilde\theta_m}^{\top}
-
\psi_{\theta_0}
\Phi_{S,\theta_0}^{\top}
\right\|_{\rm F}\le
\left(
L_\psi F_\Phi+F_\psi L_\Phi
\right)\norm{\wt\theta_m-\theta_0}_2.
\end{align*}
Averaging gives
\begin{align*}
 \norm{\wh R_S(\wt\theta_m)-\wh R_S(\theta_0)}_{\rm F}\le \norm{\wt\theta_m-\theta_0}_2\,
 \mathbb P_m\{L_\psi F_\Phi+F_\psi L_\Phi\}.
\end{align*}
The same argument, with both factors equal to $\Phi_{S,\theta}$, controls $\wh G_S$.
All displayed envelope products are integrable by Cauchy--Schwarz and the fourth-moment assumptions; hence their empirical averages are $O_p(1)$, uniformly over the finite family.
The empirical means are handled directly by the Lipschitz bounds.
Finally,
\begin{align*}
\widehat C_{S,m}(\widetilde\theta_m)-C_S
=
\{\widehat C_{S,m}(\widetilde\theta_m)
-\widehat C_{S,m}(\theta_0)\}+
\{\widehat C_{S,m}(\theta_0)-C_S\}.
\end{align*}
The first term is \(O_p(\|\widetilde\theta_m-\theta_0\|_2)\), while the second is \(O_p(m^{-1/2})\).
Therefore,
\begin{align*}
    \max_{S\in\mathcal{S}_B}\|\widehat C_{S,m}(\widetilde\theta_m)-C_S\|_{\rm F}
=
O_p\{\|\widetilde\theta_m-\theta_0\|_2+m^{-1/2}\}.
\end{align*}
The same argument applies to \(\widehat A_m\) and \(\widehat\Sigma_{SS,m}\).
We complete the proof.
\end{proof}

\begin{proof}[Proof of \Cref{thm:exact}]
Put $e_m=\|\wt\theta_m-\theta_0\|_2+m^{-1/2}$ and abbreviate $\mathcal R_S=(\Sigma_{SS}+\rho I)^{-1}$ and $\wh{\mathcal R}_S=(\wh\Sigma_{SS,m}+\rho I)^{-1}$.
By \Cref{lem:moment_perturb}, for every $\eta>0$ there is a finite constant $K_\eta$ such that, with probability at least $1-\eta$ for all sufficiently large $m$,
\begin{equation}
 \norm{\wh A_m-A_0}_{\rm F}
 +\max_{S\in\calS_B}\{
 \norm{\wh C_{S,m}-C_S}_{\rm F}
 +\norm{\wh\Sigma_{SS,m}-\Sigma_{SS}}_{\rm F}\}
 \le K_\eta e_m.
 \label{eq:supp_uniform_moment_event}
\end{equation}
Because the pilot is consistent, $e_m=o_p(1)$.
Recall
\begin{align*}
    W_0=A_0^{-\mathsf T}WA_0^{-1},\quad\widehat W_m=\widehat A_m^{-\mathsf T}W\widehat A_m^{-1}.
\end{align*}
Since
\begin{align*}
    \|\widehat A_m-A_0\|_{\mathrm{op}}\le\|\widehat A_m-A_0\|_{\rm F},
\end{align*}
the moment event and \(e_m=o_p(1)\) imply
\begin{align*}
    \|\wh A_m-A_0\|_{\rm op}\le\sigma_{\min}(A_0)/2
\end{align*}
with probability tending to one.
\Cref{lem:B_perturb} then gives
\begin{align*}
    \|\widehat W_m-W_0\|_{\mathrm{op}}\le C_A\|\widehat A_m-A_0\|_{\mathrm{op}}\le C_AK_\eta e_m.
\end{align*}
Therefore,
\begin{align*}
    \widehat W_m-W_0=O_p(e_m).
\end{align*}
It also follows that
\begin{align*}
    \|\widehat W_m\|_{\mathrm{op}}\le\|W_0\|_{\mathrm{op}}+\|\widehat W_m-W_0\|_{\mathrm{op}}=O_p(1).
\end{align*}

 Moreover, for every covariance matrix \(\Sigma_{SS}\), one has $\Sigma_{SS}\succeq0$.
 Similarly, the empirical covariance satisfies \(\widehat\Sigma_{SS,m}\succeq0.\) Since $\rho>0$,
\begin{align*}
    \Sigma_{SS}+\rho I\succeq\rho I,\quad\widehat\Sigma_{SS,m}+\rho I\succeq\rho I.
\end{align*}
Consequently,
\begin{align*}
    \|\mathcal R_S\|_{\mathrm{op}}\le\rho^{-1},
\quad
\|\wh{\mathcal R}_S\|_{\mathrm{op}}\le\rho^{-1}.
\end{align*}
The resolvent identity gives
\begin{align*}
    \wh{\mathcal R}_S-\mathcal R_S=\wh{\mathcal R}_S(\Sigma_{SS}-\widehat\Sigma_{SS,m})\mathcal R_S.
\end{align*}
Therefore,
\begin{equation}
 \norm{\wh{\mathcal R}_S-\mathcal R_S}_{\rm op}
 \le\rho^{-2}\norm{\wh\Sigma_{SS,m}-\Sigma_{SS}}_{\rm F}.
 \label{eq:supp_ridge_perturb}
\end{equation}
Uniformly over \(S\in\mathcal{S}_B\),
\begin{align*}
    \|\wh{\mathcal R}_S-\mathcal R_S\|_{\mathrm{op}}=O_p(e_m).
\end{align*}

Because the library is finite and the dimensions are fixed,
\begin{align*}
\overline C_0=\max_{S\in\mathcal S_B}\|C_S\|_{\mathrm{op}}<\infty.
\end{align*}
On the moment event,
\begin{align*}
    \|\widehat C_{S,m}\|_{\mathrm{op}}\le\|C_S\|_{\mathrm{op}}+\|\widehat C_{S,m}-C_S\|_{\mathrm{op}}\le\overline C_0+K_\eta e_m.
\end{align*}
Since \(e_m=o_p(1)\), there exists a stochastically bounded common upper bound \(\overline C\) such that
\begin{align*}
    \max_{S\in\mathcal{S}_B}\left\{\|C_S\|_{\mathrm{op}}\vee\|\widehat C_{S,m}\|_{\mathrm{op}}\right\}\le \overline C
\end{align*}
with arbitrarily high probability.
For any feasible $S$, add and subtract one factor at a time to obtain
\begin{equation}
 \begin{aligned}
 &\wh W_m\wh C_{S,m}\wh{\mathcal R}_S\wh C_{S,m}^{\mathsf T}
 -W_0C_S\mathcal R_SC_S^{\mathsf T}\\
 &\quad=(\wh W_m-W_0)\wh C_{S,m}\wh{\mathcal R}_S\wh C_{S,m}^{\mathsf T}
 +W_0(\wh C_{S,m}-C_S)\wh{\mathcal R}_S\wh C_{S,m}^{\mathsf T}\\
 &\qquad +W_0C_S(\wh{\mathcal R}_S-\mathcal R_S)\wh C_{S,m}^{\mathsf T}
 +W_0C_S\mathcal R_S(\wh C_{S,m}-C_S)^{\mathsf T}.
 \end{aligned}
 \label{eq:supp_four_term_value}
\end{equation}
For a $p\times p$ matrix $M$, we have the basic inequalities $|\tr(M)|\le p\|M\|_{\rm op}$ and $\|M_1\cdots M_j\|_{\rm op}\le\prod_l\|M_l\|_{\rm op}$.
Then, the first term in \eqref{eq:supp_four_term_value} reads
\begin{align*}
\left|
\operatorname{tr}\{
(\widehat W-W_0)
\widehat C\wh{\mathcal R}\widehat C^{\mathsf T}
\}
\right|\le
p\|\widehat W-W_0\|_{\mathrm{op}}
\|\widehat C\|_{\mathrm{op}}^2
\|\wh{\mathcal R}\|_{\mathrm{op}}\le
p(C_AK_\eta e_m)\frac{\overline C^2}{\rho}.
\end{align*}
The second term reads
\begin{align*}
\left|
\operatorname{tr}\{
W_0(\widehat C-C)
\wh{\mathcal R}\widehat C^{\mathsf T}
\}
\right|\le
p\|W_0\|_{\mathrm{op}}
\|\widehat C-C\|_{\mathrm{op}}
\|\wh{\mathcal R}\|_{\mathrm{op}}
\|\widehat C\|_{\mathrm{op}}\le
p\|W_0\|_{\mathrm{op}}
(K_\eta e_m)\frac{\overline C}{\rho}.
\end{align*}
The third term reads
\begin{align*}
\left|
\operatorname{tr}\{
W_0C(\wh{\mathcal R}-\mathcal R)\widehat C^{\mathsf T}
\}
\right|\le
p\|W_0\|_{\mathrm{op}}
\|C\|_{\mathrm{op}}
\|\wh{\mathcal R}-\mathcal R\|_{\mathrm{op}}
\|\widehat C\|_{\mathrm{op}}\le
p\|W_0\|_{\mathrm{op}}
\overline C^2
\frac{K_\eta e_m}{\rho^2}.
\end{align*}
And the fourth term reads
\begin{align*}
\left|
\operatorname{tr}\{
W_0C\mathcal R(\widehat C-C)^{\mathsf T}
\}
\right|\le
p\|W_0\|_{\mathrm{op}}
\|C\|_{\mathrm{op}}
\|\mathcal R\|_{\mathrm{op}}
\|\widehat C-C\|_{\mathrm{op}}\le
p\|W_0\|_{\mathrm{op}}
\overline C
\frac{K_\eta e_m}{\rho}.
\end{align*}
These four bounds yield, uniformly over \(S\in\mathcal S_B\),
\begin{align*}
    \left|
\widehat V_{\rho,W,m}(S)-V_{\rho,W}(S)\right|\le K_1e_m,
\end{align*}
on an event whose probability can be made arbitrarily close to one.
Here \(K_1\) depends on fixed quantities such as \(A_0,W,\rho,p\), and the finite library, but not on \(m\).
Therefore,
\begin{align*}
    \Delta_m=\sup_{S\in\mathcal S_B}\left|\widehat V_{\rho,W,m}(S)-V_{\rho,W}(S)\right|=O_p(e_m).
\end{align*}
Substituting the definition of \(e_m\) gives
\begin{align*}
    \Delta_m=O_p\left\{\|\widetilde\theta_m-\theta_0\|+m^{-1/2}\right\}=o_p(1).
\end{align*}
Let \(\widehat S_{B,m}^{\mathrm{ex}} \in \arg\max_{S\in\mathcal S_B} \widehat V_{\rho,W,m}(S).\) On the event \(\{\Delta_m\le\varepsilon\}\), every feasible set satisfies
\begin{align*}
    V_{\rho,W}(S)-\varepsilon\le\widehat V_{\rho,W,m}(S)\le V_{\rho,W}(S)+\varepsilon.
\end{align*}
For any benchmark \(S^{\mathrm b}\in\mathcal S_B\),
\begin{align*}
V_{\rho,W}(\widehat S_{B,m}^{\mathrm{ex}})
&\ge
\widehat V_{\rho,W,m}
(\widehat S_{B,m}^{\mathrm{ex}})
-\varepsilon\\
&\ge
\widehat V_{\rho,W,m}(S^{\mathrm b})
-\varepsilon\ge
V_{\rho,W}(S^{\mathrm b})-2\varepsilon.
\end{align*}
The middle inequality follows from empirical optimality.
If \(S^\star_B\) is a population maximizer, taking \(S^{\mathrm b}=S^\star_B\) gives
\begin{align*}
    V_{\rho,W}(S^\star_B)-V_{\rho,W}(\widehat S_{B,m}^{\mathrm{ex}})\le2\Delta_m.
\end{align*}
Hence,
\begin{align*}
    V_{\rho,W}(S^\star_B)-V_{\rho,W}(\widehat S_{B,m}^{\mathrm{ex}})=O_p\left\{\|\widetilde\theta_m-\theta_0\|_2+m^{-1/2}\right\}.
\end{align*}
This completes the proof.
\end{proof}

\subsection{Localized high-probability rate}\label{supp:localized_rate}
This subsection replaces the fixed-cardinality requirement of Condition~\ref{cond:feature} by a finite, possibly sample-size-dependent candidate library with deterministic bounds on $N_B$ and $d_B$, defined below.
Its differentiability and Lipschitz requirements are retained and strengthened to the bounded envelopes stated here.

Assume for this subsection that, almost surely on $\calN$,
\[
 \norm{\psi_\theta}_2\le B_\psi,\quad
 \norm{\dot\psi_\theta}_{\rm F}\le B_{\dot\psi},\quad
 \max_{S\in\calS_B}\norm{\Phi_{S,\theta}}_2\le B_\Phi,\quad
 \max_{S\in\calS_B}\norm{\dot\Phi_{S,\theta}}_{\rm F}\le B_{\dot\Phi},
\]
where
\begin{align*}
    B_\psi,\ B_{\dot\psi},\ B_\Phi,\ B_{\dot\Phi},
\ B_{L_\psi},\ B_{L_\Phi}<\infty
\end{align*}
are deterministic with \(L_\psi\le B_{L_\psi}, L_\Phi\le B_{L_\Phi} \) almost surely.
Let $N_B=\abs{\calS_B}$ and $d_B=\max_{S\in\calS_B}d_S$.
Let $a_m(\delta)$ bound the pilot error in the sense that
\[
  \Pbb\{\norm{\wt\theta_m-\theta_0}_2\le a_m(\delta)\}\ge1-\delta,
\]
and let
\begin{equation}
  b_m(\delta)=
  \sqrt{\frac{\log\{8N_B(1+p^2+pd_B+d_B^2)/\delta\}}{m}}.
  \label{eq:supp_bm}
\end{equation}
The following proposition gives a finite-sample, high-probability version of the rate in \Cref{thm:exact}.

\begin{proposition}[Explicit localized value bound]
\label{prop:supp_explicit}
There exist constants $L$ and $\mathfrak K_{\rho,W,B}$, depending only on the displayed envelope bounds, $p$, $d_B$, $W$, $A_0$, and $\rho$, and a constant $c_\calN>0$ depending on the radius of the local neighborhood, such that if
\begin{equation}
 L\{a_m(\delta)+b_m(\delta)\}
 \le \min\{\tfrac12\sigma_{\min}(A_0),c_\calN\},
 \label{eq:supp_localization}
\end{equation}
then
\begin{equation}
 \Pbb\!\left[\Delta_m\le\mathfrak K_{\rho,W,B}\{a_m(\delta)+b_m(\delta)\}\right]\ge1-2\delta.
 \label{eq:supp_explicit_rate}
\end{equation}
The constant may be chosen to depend polynomially on $\rho^{-1}$ and $\norm{A_0^{-1}}_{\rm op}$.
\end{proposition}

\begin{proof}
Define the pilot event $\mathcal E_{\rm pil}=\{\|\wt\theta_m-\theta_0\|_2 \le a_m(\delta)\}$, which has probability at least $1-\delta$ by assumption.
Because $\mathcal{N}$ is a neighborhood of \(\theta_0\), there exists a constant $c_\calN>0$ so that the closed $c_\calN$-ball about $\theta_0$ is contained in $\calN$, i.e.,
\begin{align*}
    \{\theta:\|\theta-\theta_0\|_2\le c_{\mathcal N}\}
\subseteq\mathcal N.
\end{align*}
\eqref{eq:supp_localization} indicates that $a_m(\delta)\le c_{\mathcal N}$ after choosing $L$ sufficiently large.
Hence, on $\mathcal E_{\rm pil}$, the entire segment between \(\theta_0\) and \(\widetilde\theta_m\) lies in $\mathcal N$.

Suppose the Lipschitz envelopes satisfy the deterministic bounds
\begin{align*}
    L_\psi\le B_{L_\psi},\quad L_\Phi\le B_{L_\Phi}.
\end{align*}
Then
\begin{align*}
\|\widehat A_m(\widetilde\theta_m)
-\widehat A_m(\theta_0)\|_{\rm F}&\le
\mathbb P_m
\|\dot\psi_{\widetilde\theta_m}
-\dot\psi_{\theta_0}\|_{\rm F}\\
&\le
B_{L_\psi}
\|\widetilde\theta_m-\theta_0\|_2\le
B_{L_\psi}a_m(\delta).
\end{align*}
Similarly, the empirical means satisfy
\[
\|\widehat\mu_\psi(\widetilde\theta_m)
-\widehat\mu_\psi(\theta_0)\|_2
\le B_{L_\psi}a_m(\delta),
\]
and
\begin{align*}
    \max_S\|\widehat\mu_S(\widetilde\theta_m)-\widehat\mu_S(\theta_0)\|_2\le B_{L_\Phi}a_m(\delta).
\end{align*}
Besides, for \(\widehat R_S(\theta)=\mathbb P_m\{\psi_\theta\Phi_{S,\theta}^{\mathsf T}\},\) the outer-product inequality gives
\begin{align*}
 \|\widehat R_S(\widetilde\theta_m)
-\widehat R_S(\theta_0)\|_{\rm F}\le
a_m(\delta)
\left(
B_{L_\psi}B_\Phi+B_\psi B_{L_\Phi}
\right).
\end{align*}
Likewise,
\begin{align*}
    \|\widehat G_S(\widetilde\theta_m)-\widehat G_S(\theta_0)\|_{\rm F}\le2B_\Phi B_{L_\Phi}a_m(\delta).
\end{align*}
Applying the outer-product inequality to the centering terms in
\[
\widehat C_{S,m}
=
\widehat R_S-
\widehat\mu_\psi\widehat\mu_S^{\mathsf T}
\]
and
\[
\widehat\Sigma_{SS,m}
=
\widehat G_S-
\widehat\mu_S\widehat\mu_S^{\top}
\]
therefore yields a deterministic constant \(L_1\) such that, on \(\mathcal E_{\mathrm{pil}}\),
\begin{align}
 &\norm{\wh A_m(\wt\theta_m)-\wh A_m(\theta_0)}_{\rm F}
 +\max_S\{\norm{\wh C_{S,m}(\wt\theta_m)-\wh C_{S,m}(\theta_0)}_{\rm F}
 \notag\\[-2mm]
 &\hspace{42mm}
 +\norm{\wh\Sigma_{SS,m}(\wt\theta_m)
              -\wh\Sigma_{SS,m}(\theta_0)}_{\rm F}\}
 \le L_1a_m(\delta).
 \label{eq:supp_pilot_hp}
\end{align}

At $\theta_0$, the empirical quantities are constructed from averages of the scalar coordinates of $\dot\psi_0$, $\psi_0$, $\Phi_{S,0}$, $\psi_0\Phi_{S,0}^{\mathsf T}$, and $\Phi_{S,0}\Phi_{S,0}^{\mathsf T}$.
We note that their coordinates are uniformly bounded,
\begin{align*}
|(\psi_0)_j|\le B_\psi,\quad |(\dot\psi_0)_{j\ell}|\le B_{\dot\psi},\quad |(\Phi_{S,0})_j|\le B_\Phi,\quad |(\psi_0\Phi_{S,0}^{\mathsf T})_{j\ell}|
\le B_\psi B_\Phi,
\end{align*}
and
\begin{align*}
    |(\Phi_{S,0}\Phi_{S,0}^{\mathsf T})_{j\ell}|\le B_\Phi^2.
\end{align*}
For a scalar variable \(Z\) satisfying \(|Z|\le B_Z\), Hoeffding’s inequality gives
\begin{align*}
    \mathbb P\left(|\mathbb P_mZ-\mathbb{E}Z|>t
\right)\le 2\exp\left(-\frac{m t^2}{2B_Z^2}\right).
\end{align*}
The Jacobian $\dot\psi_0$ has $p^2$ coordinates, the means of $\psi_0$ and $\Phi_{S,0}$ have $p$ and $d_B$ coordinates, and the cross and second moments have $pd_B$ and $d_B^2$ coordinates.
With
\begin{align*}
   D_B=1+p^2+pd_B+d_B^2,
\end{align*}
the number of scalar coordinates is $p^2+p+d_B+pd_B+d_B^2\le2D_B$.
There are \(N_B=|\mathcal S_B|\) feasible sets.
Applying Hoeffding’s inequality to every coordinate and every feasible set, and then applying a union bound, gives a simultaneous coordinatewise deviation of order
\begin{align*}
    \sqrt{\frac{\log(8N_BD_B/\delta)}{m}}=b_m(\delta)
\end{align*}
with probability at least $1-\delta$.
Converting coordinatewise bounds to vector and Frobenius norms introduces fixed factors depending on \(p\) and \(d_B\), which will be put in factor $L_2$.
Thus, the covariance identities then imply that, on an event \(\mathcal E_{\mathrm{mom}}\) with probability at least \(1-\delta\),
\begin{align}
 &\norm{\wh A_m(\theta_0)-A_0}_{\rm F}
 +\max_S\{\norm{\wh C_{S,m}(\theta_0)-C_S}_{\rm F}
 +\norm{\wh\Sigma_{SS,m}(\theta_0)-\Sigma_{SS}}_{\rm F}\}
 \le L_2b_m(\delta).
 \label{eq:supp_moment_hp}
\end{align}

Since $\Pbb(\mathcal E_{\rm pil}\cap\mathcal E_{\rm mom})\ge1-2\delta$, \eqref{eq:supp_pilot_hp}--\eqref{eq:supp_moment_hp} imply, on their intersection,
\begin{align*}
\|\widehat A_m-A_0\|_{\rm F}+\max_S\bigl\{\|\widehat C_{S,m}-C_S\|_{\rm F}+\|\widehat\Sigma_{SS,m}-\Sigma_{SS}\|_{\rm F}\bigr\}\le e,
\end{align*}
where the common moment error $e=L_3\{a_m(\delta)+b_m(\delta)\}$ with a deterministic constant \(L_3\).
Choose the constant \(L\) in the proposition large enough that the localization condition implies
\begin{align*}
    e\le\frac12\sigma_{\min}(A_0)
\end{align*}
and
\begin{align*}
    a_m(\delta)\le c_{\mathcal N}.
\end{align*}
The first inequality places \(\widehat A_m\) in the neighborhood required by \Cref{lem:B_perturb}.
Therefore,
\begin{align*}
    \|\widehat W_m-W_0\|_{\mathrm{op}}\le C_Ae.
\end{align*}
The ridge inverses $\mathcal R_S$ and $\wh{\mathcal R}_S$ of the proof of \Cref{thm:exact} satisfy
\begin{align*}
    \|\wh{\mathcal R}_S\|_{\mathrm{op}}\vee\|\mathcal R_S\|_{\mathrm{op}}\le\rho^{-1}
\end{align*}
and
\begin{align*}
    \|\wh{\mathcal R}_S-\mathcal R_S\|_{\mathrm{op}}\le\rho^{-2}\|\widehat\Sigma_{SS,m}-\Sigma_{SS}\|_{\mathrm{op}}\le \rho^{-2}e.
\end{align*}
Because the variables are uniformly bounded, there is also a deterministic constant \(\overline C\) such that, on this event,
\begin{align*}
    \max_S(\|C_S\|_{\rm op}\vee\|\wh C_{S,m}\|_{\rm op})\le \overline C.
\end{align*}

For each \(S\), use the exact decomposition
\begin{align*}
  \widehat W_m\widehat C_{S,m}
\wh{\mathcal R}_S\widehat C_{S,m}^{\top}
-
W_0C_S\mathcal R_SC_S^{\top}
&=
(\widehat W_m-W_0)
\widehat C_{S,m}\wh{\mathcal R}_S
\widehat C_{S,m}^{\top}+
W_0(\widehat C_{S,m}-C_S)
\wh{\mathcal R}_S\widehat C_{S,m}^{\top}\\
&+
W_0C_S(\wh{\mathcal R}_S-\mathcal R_S)
\widehat C_{S,m}^{\top}+
W_0C_S\mathcal R_S
(\widehat C_{S,m}-C_S)^{\top}.
\end{align*}
Taking traces and using
\begin{align*}
    |\operatorname{tr}(M)|\le p\|M\|_{\mathrm{op}}
\end{align*}
gives the following four bounds:
\begin{align*}
    |\operatorname{tr}\big((\widehat W_m-W_0)
\widehat C_{S,m}\wh{\mathcal R}_S
\widehat C_{S,m}^{\top}\big)|&\le pC_Ae\frac{\overline C^2}{\rho},\\
    |\operatorname{tr}\big(W_0(\widehat C_{S,m}-C_S)
\wh{\mathcal R}_S\widehat C_{S,m}^{\top}\big)|&\le p\|W_0\|_{\mathrm{op}}
e\frac{\overline C}{\rho},
\end{align*}
and
\begin{align*}
    |\operatorname{tr}\big(W_0C_S(\wh{\mathcal R}_S-\mathcal R_S)
\widehat C_{S,m}^{\top}\big)|&\le p\|W_0\|_{\mathrm{op}}
e\frac{\overline C^2}{\rho^2},\\
    |\operatorname{tr}\big(W_0C_S\mathcal R_S
(\widehat C_{S,m}-C_S)^{\top}\big)|&\le p\|W_0\|_{\mathrm{op}}
e\frac{\overline C}{\rho}.
\end{align*}
Summing them yields
\begin{align*}
    \Delta_m\le pe\left[C_A\frac{\overline C^2}{\rho}+\|W_0\|_{\mathrm{op}}\left\{\frac{2\overline C}{\rho}+\frac{\overline C^2}{\rho^2}\right\}\right].
\end{align*}
Substituting,
\begin{align*}
e=L_3\{a_m(\delta)+b_m(\delta)\}
\end{align*}
and absorbing fixed factors into \(\mathfrak K_{\rho,W,B}\) gives
\begin{align*}
    \Delta_m\le \mathfrak K_{\rho,W,B} \{a_m(\delta)+b_m(\delta)\}
\end{align*}
on \(\mathcal E_{\mathrm{pil}}\cap\mathcal E_{\mathrm{mom}}\).
Therefore,
\begin{align*}
    \mathbb P\left[\Delta_m\le \mathfrak K_{\rho,W,B}\{a_m(\delta)+b_m(\delta)\}\right]\ge1-2\delta.
\end{align*}
Finally,
\begin{align*}
    C_A=6\|W\|_{\mathrm{op}}\|A_0^{-1}\|_{\mathrm{op}}^3
\end{align*}
is admissible, and
\begin{align*}
    \|W_0\|_{\mathrm{op}}\le\|W\|_{\mathrm{op}}\|A_0^{-1}\|_{\mathrm{op}}^2.
\end{align*}
Thus \(\mathfrak K_{\rho,W,B}\) depends polynomially on \(\rho^{-1}\) and \(\|A_0^{-1}\|_{\mathrm{op}}\), as claimed.
\end{proof}

\begin{remark}
The localization condition is essential.
Although exact singularity can be assigned a finite fallback value, $\wh A_m^{-1}$ is unbounded on nonsingular matrices arbitrarily close to singularity.
A global finite-sample bound without either localization or regularization of $\wh A_m^{-1}$ would therefore be false.
\end{remark}

To interpret these quantities, consider the equal-cost, equal-dimension case.
Suppose every configuration has unit cost and contributes $q$ feature coordinates, and let $T\in\{1,\ldots,\abs{\calC}\}$ be the maximum number of configurations that can be selected (equivalently, $B=T$).
Then every feasible $S$ satisfies $\abs{S}\le T$ and $d_S=q\abs{S}$, so $d_B\le qT$ and $\log N_B\le T\log(e\abs{\calC}/T)$.
The resulting bound in \eqref{eq:supp_explicit_rate} has order
\begin{equation}
  \mathfrak K_{\rho,W,B}\left\{a_m(\delta)+
  \sqrt{\frac{T\log(e\abs{\calC}/T)+\log(1/\delta)}{m}}\right\}.
  \label{eq:equal_cost_rate}
\end{equation}
Thus the uniform value-estimation error, and hence the regret of exact selection, is governed by pilot accuracy, the number and dimension of feasible designs, the budget, ridge conditioning, and the valuation-sample size.
If the number of candidate configurations grows with the valuation-sample size, conclusions based on \eqref{eq:supp_explicit_rate} additionally require the bounded-envelope conditions of this subsection and deterministic bounds on the collection cardinality and maximal feasible dimension under which that rate tends to zero.

\section{Greedy selection}
\label{supp:greedy}

\begin{proof}[Proof of \Cref{thm:greedy}]
Write
\[ \delta(c\mid S)=V_{\rho,W}(S\cup\{c\})-V_{\rho,W}(S), \qquad \wh\delta_m(c\mid S)=\wh V_{\rho,W,m}(S\cup\{c\})-\wh V_{\rho,W,m}(S).\]

\emph{Step 1: a uniform bound on marginal gains.}
Let $S\in\calS_B$ and $c\in\calC_B(S)$.
Both $S$ and $S\cup\{c\}$ belong to $\calS_B$, so by the definition of $\Delta_m$,
\begin{align*}
 \abs{\wh\delta_m(c\mid S)-\delta(c\mid S)} &\le\abs{\wh V_{\rho,W,m}(S\cup\{c\})-V_{\rho,W}(S\cup\{c\})}\\
  &\quad +\abs{\wh V_{\rho,W,m}(S)-V_{\rho,W}(S)}\\
  &\le2\Delta_m.
\end{align*}
This bound holds simultaneously for all feasible pairs $(S,c)$ and does not involve the tolerance or the search rule.

\emph{Step 2: the stopping inequality.}
Let $\wh S$ be either end point.
Because $\wh\calC_{B,\wh\tau}(\wh S)=\varnothing$, every feasible addition $c\in\calC_B(\wh S)$ satisfies $\wh\delta_m(c\mid\wh S)\le\wh\tau\,\wh s_m$ when $\wh s_m>0$.
The inequality also holds when $\wh s_m=0$, because $0\le\wh V_{\rho,W,m}(S)\le\wh s_m$ for every $S\in\calS_B$.
The upper bound follows from $\wh W_m\succeq0$ and
\[
 \wh C_{S,m}(\wh\Sigma_{SS,m}+\rho I)^{-1}\wh C_{S,m}^{\mathsf T}
 \preceq\wh\Var_m(\psi_{\wt\theta_m}),
\]
which holds because $\rho\ge0$ and the joint sample covariance matrix of $\psi_{\wt\theta_m}$ and $\Phi_{S,\wt\theta_m}$ is positive semidefinite.

\emph{Step 3: conclusion.}
On $\{\Delta_m\le\varepsilon\}$, Steps~1 and~2 give
\[ \delta(c\mid\wh S)\le\wh\delta_m(c\mid\wh S)+2\varepsilon\le\wh\tau\,\wh s_m+2\varepsilon,\]
which is \eqref{eq:near_stationary}.
The returned end point $\wh S^{\rm gr}_{B,\wh\tau,m}$ is one of the two end points, so the bound holds for it as well.

\emph{Step 4: data-dependent tolerances.}
Steps~2 and~3 use only the stopping inequality realized at termination and the bound of Step~1.
The latter holds on $\{\Delta_m\le\varepsilon\}$ for every feasible pair at once.
Hence $\wh S$, $\wh\tau$, and $\wh s_m$ may be arbitrary functions of the data.
In particular, $\wh\tau$ may be chosen by cross-validation on the valuation sample, and no union bound over a tuning grid is required.
If no feasible addition exists at $\wh S$, the statement is vacuous.
\end{proof}

The next result records a conditional global comparison.
It is not automatic for the covariance value because the one-configuration-per-action constraint can prevent additions that would require replacing a previously chosen selector.
The benchmark-ratio condition \eqref{eq:supp_benchmark_ratio} below is therefore assumed directly rather than derived from a property of $V_{\rho,W}$.
It must hold at every feasible design with a possible addition, including designs that already contain a poor selector of some action.
Let \(S_0=\varnothing\), and let \(S_t=S_{t-1}\cup\{c_t\}\) denote the population greedy set after its \(t\)th accepted addition, whereas \(\widehat S_t\) denotes the analogous set for the empirical greedy procedure.

\begin{proposition}[Conditional budgeted benchmark]
\label{prop:supp_greedy_benchmark}
Let $S_B^\star$ maximize $V_{\rho,W}$ over $\calS_B$.
Suppose that, for every $S\in\calS_B$ for which a feasible addition exists,
\begin{equation}
 \max_{c\in\calC_B(S)}
 \frac{V_{\rho,W}(S\cup\{c\})-V_{\rho,W}(S)}{\kappa_c}
 \ge \frac{\gamma_B}{B}\{V_{\rho,W}(S_B^\star)-V_{\rho,W}(S)\}
 \label{eq:supp_benchmark_ratio}
\end{equation}
for some $\gamma_B\in(0,1]$.
After any $T$ additions accepted by the population greedy procedure, which ranks feasible additions by gain per unit cost without eligibility screening,
\[
 V_{\rho,W}(S_T)\ge
 \left[1-\exp\{-\gamma_B\kappa(S_T)/B\}\right]V_{\rho,W}(S_B^\star).
\]
On $\{\Delta_m\le\varepsilon\}$, let $\wh S^{\rm rat}$ be the end point of the cost-normalized path \eqref{eq:greedy} with tolerance $\tau$, and write $C_{\rm rat}=\kappa(\wh S^{\rm rat})$.
The design returned by the Greedy search then satisfies
\[
 V_{\rho,W}(\wh S^{\rm gr}_{B,\tau,m})\ge
 \left[1-\exp\{-\gamma_BC_{\rm rat}/B\}\right]V_{\rho,W}(S_B^\star)
 -\frac{C_{\rm rat}}{\kappa_{\min}}\left(4\varepsilon+\tau\wh s_m\right)
 -2\varepsilon.
\]
\end{proposition}

\begin{proof}
For notational simplification, write $V=V_{\rho,W}$.
We first consider the population greedy path.
Start with $S=\emptyset$.
At step \(t\), the population greedy procedure selects
\begin{align*}
    c_t\in\arg\max_{c\in\mathcal C_B(S_{t-1})}\frac{V(S_{t-1}\cup\{c\})-V(S_{t-1})}{\kappa_c},
\end{align*}
and, if the addition is accepted, sets \(S_t=S_{t-1}\cup\{c_t\}.\) Define the remaining global-value gap after step \(t\) by
\begin{align*}
    D_t=V(S_B^\star)-V(S_t).
\end{align*}
Since \(S_t\) is feasible and \(S_B^\star\) is globally optimal, we have \(D_t\ge0.\) By assumption, at \(S=S_{t-1}\), the population greedy choice \(c_t\) attains the maximum on the left.
Therefore,
\begin{align*}
    \frac{V(S_t)-V(S_{t-1})}{\kappa_{c_t}}\ge\frac{\gamma_B}{B}D_{t-1}.
\end{align*}
Now write the new gap as
\begin{align*}
D_t&=V(S_B^\star)-V(S_t)=V(S_B^\star)-V(S_{t-1})-\{V(S_t)-V(S_{t-1})\}\\
&=D_{t-1}-\{V(S_t)-V(S_{t-1})\}.
\end{align*}
Using the lower bound on the marginal gain gives
\begin{align*}
    D_t\le\left(1-\frac{\gamma_B\kappa_{c_t}}{B}\right)D_{t-1}.
\end{align*}
The contraction factor is nonnegative because \(0<\gamma_B\le1,\) and \(\kappa_{c_t}\le B.\)

Applying the recurrence repeatedly, we have
\begin{align*}
    D_T\le\prod_{t=1}^T\left(1-\frac{\gamma_B\kappa_{c_t}}{B}\right)D_0.
\end{align*}
The elementary inequality $1-x\le e^{-x}$ for $x\ge 0$ gives
\begin{align*}
    D_T\le\exp\left(-\frac{\gamma_B}{B}\sum_{t=1}^T\kappa_{c_t}\right)D_0.
\end{align*}
Because each configuration is added once, $\sum_{t=1}^T\kappa_{c_t}=\kappa(S_T).$ Also, \(D_0=V(S_B^\star)\).
It holds that
\begin{align*}
    D_T\le\exp\{-\gamma_B\kappa(S_T)/B\}V(S_B^\star).
\end{align*}
Since \(D_T=V(S_B^\star)-V(S_T)\),
\begin{align*}
    V(S_T)\ge\left[1-\exp\{-\gamma_B\kappa(S_T)/B\}\right]V(S_B^\star).
\end{align*}
This proves the population result.

Next, we consider the empirical cost-normalized path.
Write $\wh V(S)=\wh V_{\rho,W,m}(S)$, and suppose that $\Delta_m\le\varepsilon$.
By Step~1 of the proof of \Cref{thm:greedy}, $\abs{\wh\delta_m(c\mid S)-\delta(c\mid S)}\le2\varepsilon$ for every $S\in\calS_B$ and $c\in\calC_B(S)$.
Consider an empirical step $t$ at which the eligible set $\wh\calC_{B,\tau}(\wh S_{t-1})$ is nonempty, and let $\wh c_t$ be the configuration added.
Let
\[
 c_t^\star\in\argmax_{c\in\calC_B(\wh S_{t-1})}\frac{\delta(c\mid\wh S_{t-1})}{\kappa_c}
\]
be the best feasible addition according to the population value.
If $c_t^\star$ is eligible, then $\wh\delta_m(\wh c_t\mid\wh S_{t-1})/\kappa_{\wh c_t}\ge\wh\delta_m(c_t^\star\mid\wh S_{t-1})/\kappa_{c_t^\star}$, so
\[
 \frac{\delta(\wh c_t\mid\wh S_{t-1})}{\kappa_{\wh c_t}}
 \ge\frac{\delta(c_t^\star\mid\wh S_{t-1})}{\kappa_{c_t^\star}}-\frac{4\varepsilon}{\kappa_{\min}}.
\]
If $c_t^\star$ is not eligible, then $\wh\delta_m(c_t^\star\mid\wh S_{t-1})\le\tau\wh s_m$, so $\delta(c_t^\star\mid\wh S_{t-1})/\kappa_{c_t^\star}\le(\tau\wh s_m+2\varepsilon)/\kappa_{\min}$.
Since $\delta(\wh c_t\mid\wh S_{t-1})\ge0$ by monotonicity, in both cases
\[
 \frac{\delta(\wh c_t\mid\wh S_{t-1})}{\kappa_{\wh c_t}}
 \ge\frac{\delta(c_t^\star\mid\wh S_{t-1})}{\kappa_{c_t^\star}}-\frac{4\varepsilon+\tau\wh s_m}{\kappa_{\min}}.
\]
Define $\wh D_t=V(S_B^\star)-V(\wh S_t)$.
The benchmark-ratio condition applies to every feasible current set, including the random set $\wh S_{t-1}$.
Therefore
\[
 \frac{\delta(c_t^\star\mid\wh S_{t-1})}{\kappa_{c_t^\star}}\ge\frac{\gamma_B}{B}\wh D_{t-1}.
\]
Multiplying the previous inequality by $\kappa_{\wh c_t}$ and using $\wh D_t=\wh D_{t-1}-\delta(\wh c_t\mid\wh S_{t-1})$ gives
\[
 \wh D_t\le\left(1-\frac{\gamma_B\kappa_{\wh c_t}}{B}\right)\wh D_{t-1}
 +\kappa_{\wh c_t}\frac{4\varepsilon+\tau\wh s_m}{\kappa_{\min}}.
\]
Thus each step adds $\kappa_{\wh c_t}\tau\wh s_m/\kappa_{\min}$ to the error, which accounts for feasible additions excluded by the eligibility rule.
Let $a_t=1-\gamma_B\kappa_{\wh c_t}/B\in[0,1]$, and let $\wh T$ be the number of additions of the path, so that $\wh S_{\wh T}=\wh S^{\rm rat}$.
Iterating the recurrence and using $\prod_{t=s+1}^{\wh T}a_t\le1$ gives
\[
 \wh D_{\wh T}\le\left(\prod_{t=1}^{\wh T}a_t\right)\wh D_0
 +\frac{4\varepsilon+\tau\wh s_m}{\kappa_{\min}}\sum_{s=1}^{\wh T}\kappa_{\wh c_s}.
\]
The sum equals $C_{\rm rat}$.
The elementary inequality $1-x\le e^{-x}$ gives $\prod_{t=1}^{\wh T}a_t\le\exp(-\gamma_BC_{\rm rat}/B)$, and $\wh D_0=V(S_B^\star)$.
Hence
\[
 V(\wh S^{\rm rat})\ge
 \left[1-\exp\{-\gamma_BC_{\rm rat}/B\}\right]V(S_B^\star)
 -\frac{C_{\rm rat}}{\kappa_{\min}}\left(4\varepsilon+\tau\wh s_m\right).
\]
The absolute-gain path does not satisfy this recurrence.
The bound passes to the returned design through the comparison of end points.
Since $\wh V(\wh S^{\rm gr}_{B,\tau,m})\ge\wh V(\wh S^{\rm rat})$,
\[
 V(\wh S^{\rm gr}_{B,\tau,m})\ge\wh V(\wh S^{\rm gr}_{B,\tau,m})-\varepsilon
 \ge\wh V(\wh S^{\rm rat})-\varepsilon\ge V(\wh S^{\rm rat})-2\varepsilon,
\]
which gives the bound.
\end{proof}

\subsection{Tolerance choice and estimated gains}
\label{supp:greedy_details}

This subsection explains the tolerance $\tau=2\nu/m$ of \Cref{sec:emp_value} and records the size of the estimated gains.

\par\addvspace{6pt}\noindent\textbf{Choices of the tolerance.}
With $\tau=0$, each path continues while some feasible addition has a positive estimated gain.
A tolerance of order $\nu\log m/m$ is stricter than $2\nu/m$, in the way that BIC is stricter than AIC.
The tolerance may also be chosen from a grid by cross-validation on the valuation sample.
\Cref{thm:greedy} holds for each of these choices, because its bound is deterministic on $\{\Delta_m\le\varepsilon\}$.
For cross-fitting, a tolerance fixed in advance helps the selected design stabilize, as discussed after \Cref{prop:supp_greedy_recovery}.
The two applications use Greedy selection with $\tau=2\nu/m$, and the simulations use Exact selection.
Within each application, all candidate configurations have the same $\nu$, so the tolerance is common to all additions.

\par\addvspace{6pt}\noindent\textbf{Motivation for $\tau=2\nu/m$.}
Suppose that an addition has no population value, $\rho$ is small, and the residuals are homoscedastic.
Its normalized gain $\wh\delta_m/\wh s_m$ is then on average at most about $\nu/m$, where $\nu$ is the number of feature coordinates it adds.
The average is smaller when the current design already explains part of the variation.
For scalar mean estimation with $\rho=0$, for example, it is about $\nu(1-R^2_S)/m$, where $R^2_S$ is the coefficient of determination of the current design.
In this setting, the choice $\tau=2\nu/m$ is at least as strict as the AIC or Mallows' $C_p$ penalty \citep{mallows1973}, and $\tau=\nu\log m/m$ is at least as strict as BIC.
Under a scalar block weight, we set $\nu=1$, the number of added coefficients.
The average normalized gain is then at most about $1/m$, so the same comparison holds.
An exact $C_p$ interpretation requires an unpenalized linear model and suitable assumptions on the residual covariance.
Ridge regularization, restricted weights, heteroscedasticity, and estimation of the pilot can change the relevant constant.
We therefore use this tolerance as a heuristic choice and do not claim that it guarantees a reduction in finite-sample variance.

\par\addvspace{6pt}\noindent\textbf{Size of the estimated gains.}
Fix $S\in\calS_B$ and $c\in\calC_B(S)$, and let $\rho>0$.
Suppose that the estimators of the relevant moments and of $A_0$, including the effects of the pilot and the feature transformations, have error $O_p(m^{-1/2})$.
If the population gain of $c$ at $S$ is zero, then $\wh\delta_m(c\mid S)=O_p(m^{-1})$.
If it is positive, then $\wh\delta_m(c\mid S)$ estimates it with error $O_p(m^{-1/2})$.
These statements do not imply that a search over the candidate library consistently excludes configurations with zero gain.

\begin{proof}[Proof of the rates]
Consider unrestricted weights, and use the notation of \Cref{rem:marginal_value}.
Let $\wh{\wt C}_c$ and $\wh{\wt M}_c$ be the empirical versions of $\wt C_c$ and $\wt M_c$ at the pilot, and let $W^{1/2}$ be the symmetric square root of $W$.
By the block inverse in \Cref{rem:marginal_value},
\[
 \delta(c\mid S)=\norm{W^{1/2}A_0^{-1}\wt C_c\wt M_c^{-1/2}}_{\rm F}^2,
 \qquad
 \wh\delta_m(c\mid S)=\norm{W^{1/2}\wh A_m^{-1}\wh{\wt C}_c\wh{\wt M}_c^{-1/2}}_{\rm F}^2.
\]
The map from $(A_0,C_{S\cup\{c\}},\Sigma_{S\cup\{c\},S\cup\{c\}})$ to $(W^{1/2}A_0^{-1}\wt C_c,\wt M_c)$ is continuously dif\-ferentiable near the population values, because $\Sigma_{SS}+\rho I\succeq\rho I$ and $A_0$ is nonsingular.
Hence the empirical versions of these two matrices differ from their population values by $O_p(m^{-1/2})$, and so does $\wh\delta_m(c\mid S)$ from $\delta(c\mid S)$.
This gives the second statement.
For the first, $\wt M_c\succeq\rho I$, so $\delta(c\mid S)=0$ implies $W^{1/2}A_0^{-1}\wt C_c=0$.
Hence $W^{1/2}\wh A_m^{-1}\wh{\wt C}_c=O_p(m^{-1/2})$.
The matrix $\wh{\wt M}_c^{-1}$ is a diagonal block of the inverse of a matrix that dominates $\rho I$, so its operator norm is at most $\rho^{-1}$.
Therefore $\wh\delta_m(c\mid S)\le\rho^{-1}\norm{W^{1/2}\wh A_m^{-1}\wh{\wt C}_c}_{\rm F}^2=O_p(m^{-1})$.
For a restricted weight class with $H_{S\cup\{c\}}\succ0$, the same argument applies to $d_{\{c\}\mid S}$ and $J_{\{c\}\mid S}$ of \Cref{lem:supp_zero_gain}.
\end{proof}

\section{Design recovery and stabilization}
\label{supp:stabilization}

\begin{proposition}[Exact-design recovery]
\label{prop:supp_exact_recovery}
Suppose a unique population maximizer $S_B^\star$ satisfies
\[
 V_{\rho,W}(S_B^\star)
 -\max_{S\ne S_B^\star}V_{\rho,W}(S)=\delta_B>0.
\]
If $\Delta_m=o_p(1)$, then $\Pbb(\wh S^{\rm ex}_{B,m}=S_B^\star)\to1$.
\end{proposition}

\begin{proof}
Write \(V(S)=V_{\rho,W}(S), \widehat V_m(S)=\widehat V_{\rho,W,m}(S).\) For every $S\ne S_B^\star$, on $\{\Delta_m<\delta_B/2\}$,
\[
 \wh V_m(S_B^\star)-\wh V_m(S)
 \ge V(S_B^\star)-V(S)-2\Delta_m>0.
\]
Thus $S_B^\star$ is the unique empirical maximizer on this event.
On the other hand, its probability tends to one because $\Delta_m=o_p(1)$.
\end{proof}

For the Greedy results, $V$ and $\wh V_m$ denote the population and empirical profiled values of the weight class and penalty that are used both in the search and in the weight estimation, and $\Delta_m=\max_{S\in\calS_B}\abs{\wh V_m(S)-V(S)}$.
For unrestricted weights with $P_S=I$, $V=V_{\rho,W}$.
The gains $\delta(c\mid S)$ and $\wh\delta_m(c\mid S)$ are defined from $V$ and $\wh V_m$ as in \Cref{sec:emp_value}.
We use the notation of \Cref{supp:general_oracle}.
For a feasible design $S$, $g_S$ and $H_S$ are the vector and matrix of the quadratic criterion over the admissible weights, and $\lambda^\star_S=(1+r)^{-1}H_S^{+}g_S$ is the oracle coefficient.
Their empirical analogues $\wh g_S$, $\wh H_S$ and $\wh\lambda_S$ are computed on the valuation sample at the pilot, with $r_n$ in place of $r$.
We impose the block structure stated at the end of \Cref{prop:supp_general_oracle}(d).
For each configuration, fix its admissible weight class, a basis of that class, and its penalty block.
For every design, the weight class is the product of these classes, and the penalty is block diagonal with the fixed penalty blocks.
The coefficient of a design then splits into one block for each of its configurations.
Unrestricted weights and the scalar blocks of \Cref{sec:real_lucas} satisfy this condition.
In this section, $\kappa_{\min}$ is the minimum cost of a possible addition.
If no addition is possible, both paths stop at their initial design.
The search uses exact comparisons.

\begin{lemma}[Zero-gain extension]
\label{lem:supp_zero_gain}
Let $S$ and $T$ be disjoint sets of configurations with $S\cup T\in\calS_B$, and suppose that $H_{S\cup T}\succ0$.
Write $H_{S\cup T}$ and $g_{S\cup T}$ in blocks indexed by $S$ and $T$, and let
\[
 d_{T\mid S}=g_T-H_{TS}H_S^{-1}g_S,
 \qquad
 J_{T\mid S}=H_{TT}-H_{TS}H_S^{-1}H_{ST}.
\]
Then $J_{T\mid S}\succ0$ and
\[
 V(S\cup T)-V(S)=d_{T\mid S}^{\mathsf T}J_{T\mid S}^{-1}d_{T\mid S}.
\]
The blocks of the oracle coefficient of $S\cup T$ are
\[
 \lambda^\star_{S\cup T,T}=(1+r)^{-1}J_{T\mid S}^{-1}d_{T\mid S},
 \qquad
 \lambda^\star_{S\cup T,S}=\lambda^\star_S-H_S^{-1}H_{ST}\lambda^\star_{S\cup T,T}.
\]
Hence $V(S\cup T)=V(S)$ if and only if $\lambda^\star_{S\cup T}$ is $\lambda^\star_S$ extended by zeros.
If $V(S\cup\{c\})=V(S)$ for every $c\in T$, then $V(S\cup T)=V(S)$.
\end{lemma}

\begin{proof}
By the compatibility condition, the $S$ blocks of $g_{S\cup T}$ and $H_{S\cup T}$ are $g_S$ and $H_S$.
The matrix $H_S$ is a principal submatrix of $H_{S\cup T}$, so it is positive definite.
The matrix $J_{T\mid S}$ is positive definite as a Schur complement of $H_{S\cup T}$.
By \Cref{prop:supp_general_oracle}(b), $V(S)=g_S^{\mathsf T}H_S^{-1}g_S$ and $V(S\cup T)=g_{S\cup T}^{\mathsf T}H_{S\cup T}^{-1}g_{S\cup T}$.
The block inverse
\[
 H_{S\cup T}^{-1}=
 \begin{pmatrix}
 H_S^{-1}+H_S^{-1}H_{ST}J_{T\mid S}^{-1}H_{TS}H_S^{-1} & -H_S^{-1}H_{ST}J_{T\mid S}^{-1}\\
 -J_{T\mid S}^{-1}H_{TS}H_S^{-1} & J_{T\mid S}^{-1}
 \end{pmatrix}
\]
gives the value identity.
Multiplying it by $(1+r)^{-1}g_{S\cup T}$ gives the two blocks of $\lambda^\star_{S\cup T}$.
Since $J_{T\mid S}\succ0$, the gain is zero if and only if $d_{T\mid S}=0$, which holds if and only if $\lambda^\star_{S\cup T,T}=0$.
In that case $\lambda^\star_{S\cup T,S}=\lambda^\star_S$.
Finally, the block of $d_{T\mid S}$ for $c\in T$ is $d_{\{c\}\mid S}$, and $J_{\{c\}\mid S}\succ0$.
If each single addition has zero gain, each of these blocks is zero, so $d_{T\mid S}=0$.
\end{proof}

Two cases cover our studies.
For unrestricted weights,
\[
 v^{\mathsf T}H_Sv=\norm{W_0^{1/2}\Lambda(v)(M_S^P)^{1/2}}_{\rm F}^2,
\]
so $H_S\succ0$ for every $S$ if and only if $W\succ0$.
In this case, $d_{T\mid S}=0$ if and only if $R_{T\mid S}=C_T-C_S(M_S^P)^{-1}\Sigma_{ST}=0$.
The matrix $R_{T\mid S}$ is the covariance between $\psi_0$ and the residual of $\Phi_{T,0}$ after ridge regression on $\Phi_{S,0}$.
For the scalar blocks of \Cref{sec:real_lucas}, Step~2 of the proof of \Cref{cor:lucas_oracle} gives $H_S\succeq\rho\,\underline d_S^{\,2}\tr(W_0)I\succ0$ for every nonzero $W\succeq0$, including a rank-one $W$.

\par\addvspace{6pt}\noindent\textbf{Population paths.}
Index the cost-normalized path \eqref{eq:greedy} by $j=1$ and the absolute-gain path \eqref{eq:greedy_absolute} by $j=2$.
Their ranking criteria are $\delta_1(c\mid S)=\delta(c\mid S)/\kappa_c$ and $\delta_2(c\mid S)=\delta(c\mid S)$, and their empirical versions $\wh\delta_{m,1}$ and $\wh\delta_{m,2}$ use $\wh\delta_m$ in place of $\delta$.
For a level $t\ge0$, population path $j$ starts from the empty design $S_{j,0}=\varnothing$.
At $S_{j,i}$, its eligible set is $\{c\in\calC_B(S_{j,i}):\delta(c\mid S_{j,i})>t\}$.
If this set is nonempty, the path adds the maximizer of $\delta_j(\cdot\mid S_{j,i})$ over it.
Otherwise the path stops.
Write $T_j$ for the number of additions and $S_j^\circ=S_{j,T_j}$ for the end point.
When $\wh s_m>0$, the empirical eligibility condition $\wh\delta_m(c\mid S)/\wh s_m>\tau$ is $\wh\delta_m(c\mid S)>\tau\wh s_m$.
Its population counterpart is the level $t=\tau s_0$ for a fixed $\tau$, and the level $t=0$ for a vanishing tolerance.

\begin{proposition}[Greedy recovery and stabilization]
\label{prop:supp_greedy_recovery}
Consider a fixed finite candidate collection with fixed costs and $\kappa_{\min}>0$.
Suppose that $\Delta_m=o_p(1)$ and $\wh s_m\pto s_0>0$.
\begin{enumerate}[label=(\roman*)]
\item \emph{Fixed tolerance.}
Let $\tau>0$ be fixed, and consider the population paths at level $\tau s_0$.
Suppose that, at every design $S$ visited by either path, no $c\in\calC_B(S)$ has $\delta(c\mid S)=\tau s_0$, and every nonempty eligible set has a unique maximizer of the ranking criterion of that path.
Then, with probability tending to one, both empirical paths add the same configurations in the same order as the population paths and stop at the same step.
If the two population end points coincide, their common design is returned with probability tending to one.
If their values differ, the end point with the larger value is returned with probability tending to one.
\item \emph{Vanishing tolerance.}
Let $\tau_m\ge0$ be specified in advance with $\tau_m\to0$, and consider the population paths at level $0$.
Suppose that every nonempty eligible set of these paths has a unique maximizer of the ranking criterion of that path.
Then, with probability tending to one, empirical path $j$ first adds the $T_j$ configurations of population path $j$ in the same order, for $j=1,2$.
Every later addition $c$ satisfies $\delta(c\mid S_j^\circ)=0$.
The end points and stopping times of the empirical paths need not converge.
\item \emph{Weights.}
Suppose further that $H_S\succ0$ for every $S\in\calS_B$, that $\max_{S\in\calS_B}(\norm{\wh g_S-g_S}+\norm{\wh H_S-H_S})=o_p(1)$, and that $r_n\to r$.
Under (i), let $S^\circ$ be the design identified there.
Under (ii), suppose that $S_1^\circ=S_2^\circ$ or $V(S_1^\circ)\ne V(S_2^\circ)$, and let $S^\circ$ be the common end point or the end point with the larger value.
Let $\wh S$ be the returned design.
After both coefficients are extended by zeros to the coordinates of all configurations, $\wh\lambda_{\wh S}-\lambda^\star_{S^\circ}\pto0$.
\end{enumerate}
\end{proposition}

\begin{proof}
Empty coefficient blocks use the usual empty-matrix convention.
In Steps~2 and~3, a minimum over an empty collection is $+\infty$, and a choice with no competitor has ranking gap $+\infty$.

\emph{Step 1: uniform errors.}
For $S\in\calS_B$ and $c\in\calC_B(S)$, $\abs{\wh\delta_m(c\mid S)-\delta(c\mid S)}\le2\Delta_m$, as in the proof of \Cref{thm:greedy}.
Hence $\abs{\wh\delta_{m,1}(c\mid S)-\delta_1(c\mid S)}\le2\Delta_m/\kappa_{\min}$ and $\abs{\wh\delta_{m,2}(c\mid S)-\delta_2(c\mid S)}\le2\Delta_m$.
Let $e_m=2\Delta_m/\min(1,\kappa_{\min})$, which bounds both errors and tends to zero in probability.
Because $s_0>0$, also $\Pbb(\wh s_m>0)\to1$.

\emph{Step 2: part (i).}
The two population paths visit finitely many designs.
Let $\eta>0$ be the smallest value of $\abs{\delta(c\mid S)-\tau s_0}$ over these designs $S$ and over $c\in\calC_B(S)$.
Let $\gamma>0$ be the smallest gap, over the same designs, between the largest and the second largest ranking criterion on an eligible set with at least two elements.
The event
\[
 \{\wh s_m>0\}\cap\{2\Delta_m+\tau\abs{\wh s_m-s_0}<\eta\}\cap\{e_m<\gamma/2\}
\]
has probability tending to one.
On this event, at every design visited by a population path,
\[
 \abs{\{\wh\delta_m(c\mid S)-\tau\wh s_m\}-\{\delta(c\mid S)-\tau s_0\}}<\eta,
\]
so the empirical and population eligible sets coincide.
The empirical maximizer of the ranking criterion over this set is the population maximizer.
By induction over the steps, each empirical path follows its population path and stops when it does.
If $V(S_1^\circ)\ne V(S_2^\circ)$, then on the further event $\{2\Delta_m<\abs{V(S_1^\circ)-V(S_2^\circ)}\}$ the comparison of $\wh V_m$ at the two end points agrees with that of $V$.
If $S_1^\circ=S_2^\circ$, there is nothing to compare.

\emph{Step 3: part (ii).}
Let $\eta>0$ be the smallest population gain of a configuration added by either population path, evaluated at the design where it is added.
Let $\gamma>0$ be the smallest gap, over $S_{j,i}$ with $i<T_j$, between the ranking criterion of the added configuration and the largest ranking criterion of the other configurations in $\calC_B(S_{j,i})$.
This gap is positive.
Other configurations with positive gain have a strictly smaller criterion by uniqueness.
Configurations with zero gain have criterion zero, while the added configuration has a positive criterion.
The event
\[
 \{\wh s_m>0\}\cap\{2\Delta_m+\tau_m\wh s_m<\eta\}\cap\{e_m<\gamma/2\}
\]
has probability tending to one because $\tau_m\to0$ and $\wh s_m=O_p(1)$.
On this event, at $S_{j,i}$ with $i<T_j$, the configuration $c$ added by the population path satisfies $\wh\delta_m(c\mid S_{j,i})\ge\eta-2\Delta_m>\tau_m\wh s_m$, so it is eligible.
Every other eligible configuration has a smaller empirical ranking criterion.
By induction, empirical path $j$ reaches $S_j^\circ$ after $T_j$ additions.
Any later addition $c$ is made at a design $S_j^\circ\cup U$ with $S_j^\circ\cup U\cup\{c\}\in\calS_B$ and $c\notin S_j^\circ\cup U$.
Removing the configurations in $U$ preserves the budget constraint and the restriction of at most one configuration per action.
Hence $S_j^\circ\cup\{c\}\in\calS_B$, so $c\in\calC_B(S_j^\circ)$.
The population path stops at $S_j^\circ$ at level $0$, so $\delta(c\mid S_j^\circ)\le0$.
Monotonicity of $V$, given by \Cref{prop:supp_general_oracle}(d), yields $\delta(c\mid S_j^\circ)=0$.

\emph{Step 4: part (iii).}
If no feasible design has a weight coefficient, part (iii) is immediate.
Otherwise, the eigenvalue minima below are taken over designs with positive coefficient dimension.
Since $H_S\succ0$ for each of the finitely many feasible designs, $h_0=\min_S\lambda_{\min}(H_S)>0$, and $\min_S\lambda_{\min}(\wh H_S)\ge h_0/2$ with probability tending to one.
On this event, $\wh\lambda_S=(1+r_n)^{-1}\wh H_S^{-1}\wh g_S$.
The resolvent identity and $r_n\to r$ give $\max_S\norm{\wh\lambda_S-\lambda^\star_S}=o_p(1)$, with every coefficient extended by zeros.
Under (i), $\wh S=S^\circ$ with probability tending to one, which gives the claim.
Under (ii), on the event of Step~3, the end point of empirical path $j$ is $S_j^\circ\cup U_j$, where every $c\in U_j$ satisfies $\delta(c\mid S_j^\circ)=0$.
\Cref{lem:supp_zero_gain} gives $V(S_j^\circ\cup U_j)=V(S_j^\circ)$, and shows that $\lambda^\star_{S_j^\circ\cup U_j}$ is $\lambda^\star_{S_j^\circ}$ extended by zeros.
If $S_1^\circ=S_2^\circ=S^\circ$, both empirical end points are of this form, so whichever is returned, $\lambda^\star_{\wh S}$ is $\lambda^\star_{S^\circ}$ extended by zeros, and the claim follows as in the last display below.
Suppose that $V(S_1^\circ)>V(S_2^\circ)$.
On the further event $\{2\Delta_m<V(S_1^\circ)-V(S_2^\circ)\}$,
\[
 \wh V_m(S_1^\circ\cup U_1)-\wh V_m(S_2^\circ\cup U_2)
 \ge V(S_1^\circ)-V(S_2^\circ)-2\Delta_m>0,
\]
so the search returns $\wh S=S_1^\circ\cup U_1$.
Since $\lambda^\star_{\wh S}$ is $\lambda^\star_{S^\circ}$ extended by zeros, $\norm{\wh\lambda_{\wh S}-\lambda^\star_{S^\circ}}\le\max_S\norm{\wh\lambda_S-\lambda^\star_S}=o_p(1)$.
The case $V(S_2^\circ)>V(S_1^\circ)$ is the same.
\end{proof}

\par\addvspace{6pt}\noindent\textbf{Stabilization of the control variate.}
\Cref{prop:supp_exact_recovery} and part (i) of \Cref{prop:supp_greedy_recovery} give stabilization through recovery of a fixed design $S^\circ$.
Parts (ii) and (iii) allow random additions with zero population gain, which receive zero limiting coefficients.
Use the oracle weight specified by the fitting rule.
For unrestricted weights, $\Lambda^\circ=(1+r)^{-1}C_{S^\circ}(\Sigma_{S^\circ S^\circ}+\rho P_{S^\circ})^{-1}$, which also applies when $W$ is singular.
For restricted weights with $H_{S^\circ}\succ0$, $\Lambda^\circ=\Lambda(\lambda^\star_{S^\circ})$.
In either case, let $h^\circ_\theta=\Lambda^\circ\Phi_{S^\circ,\theta}$.
The moment conditions of \Cref{thm:exact}, with Lemmas~\ref{lem:B_perturb} and~\ref{lem:moment_perturb}, give the consistency of $\wh g_S$ and $\wh H_S$ required in part (iii).
They also give the consistency of the weight for the design recovered in \Cref{prop:supp_exact_recovery}.
Let $\calC_B^\cup=\bigcup_{S\in\calS_B}S$.
Stack the features indexed by $\calC_B^\cup$ as $\Phi_{\calC,\theta}$, and extend $\wh\Lambda_k$ and $\Lambda^\circ$ by zero columns within this common indexing.
Then
\begin{align*}
 \left\|\sup_{\theta\in\calN_0}
 \norm{\wh h_{k,\theta}-h^\circ_\theta}_2\right\|_{L_2}
 &\le\norm{\wh\Lambda_k-\Lambda^\circ}_{\rm op}
 \left\|\sup_{\theta\in\calN_0}
 \norm{\Phi_{\calC,\theta}}_2\right\|_{L_2},
\end{align*}
and the same inequality holds with $\dot\Phi$ in place of $\Phi$.
The envelope conditions of \Cref{cond:feature} and the consistency of the weight make both expressions $o_p(1)$.
The same envelopes bound the fourth moments in \Cref{cond:design}.
Thus \Cref{cond:design} holds for fixed $K$.
If $S_1^\circ\ne S_2^\circ$ and $V(S_1^\circ)=V(S_2^\circ)$ in part (ii), the same argument applies when the two oracle end points define the same control variate and derivative on $\calN_0$.
Likewise, Exact selection need not recover a unique set when all population maximizers define the same control variate and derivative.
If tied designs define different control variates, value convergence alone does not establish \Cref{cond:design}, and stabilization requires a separate argument.

Part (i) also allows a tolerance chosen from the training data.
Suppose that $\wh\tau\pto\tau^\circ>0$ and that the conditions of part (i) hold at level $\tau^\circ s_0$.
Each eligibility decision then has error at most $2\Delta_m+\abs{\wh\tau\,\wh s_m-\tau^\circ s_0}$ relative to the population decision, and this bound tends to zero in probability.
The conclusions of part (i) follow as before.
They can fail if $\wh\tau$ does not converge, or if it converges to a value at which one of the separations fails.

These results treat a fixed finite candidate collection.
For learned candidates, use a fixed finite indexing, and define the population values and paths from the common deterministic limits of their feature functions.
The assumptions of the relevant part of the proposition are then imposed on this limiting problem.
The empirical values and moments must converge uniformly to their limiting counterparts, and any estimated penalty blocks must converge to fixed compatible limits.
The feature functions and their derivatives must converge in the conditional norms of \Cref{cond:design}, with conditional fourth-moment envelopes bounded in probability.
The conclusions then concern the paths of the limiting candidate collection.

\section{Cross-fitted inference}
\label{supp:crossfit}

For clarity, we write the proof for exactly equal fold sizes.
The $O(1)$ rounding allowed in the main paper contributes only negligible terms.
For unequal limiting proportions, the fold scores and covariance contributions must instead be weighted by those proportions.
Let $\mathscr F_{-k}$ be the sigma-field defined after \Cref{alg:crossfit}; in particular, it includes cached action outputs and all candidate-generation and valuation randomness from the outer training complement, and it is independent of both held-out folds $I_k$ and $J_k$.

\begin{lemma}[Conditional centering]
\label{lem:supp_centering}
For every fold $k$, equation \eqref{eq:conditional_centering} holds.
\end{lemma}

\begin{proof}
Conditional on $\mathscr F_{-k}$, $\wh S_k$ and $\wh\Lambda_k$ are fixed.
The held-out labeled score has mean $\Psi(\theta_0)=0$.
By the common $(X,H)$ marginal for labeled and unlabeled records,
\[
 \E\{\Phi_{\wh S_k,\theta_0}(\wt O)\mid\mathscr F_{-k}\}
 =\E\{\Phi_{\wh S_k,\theta_0}(O)\mid\mathscr F_{-k}\}.
\]
The feature contrast therefore has conditional mean zero.
\end{proof}

\begin{proposition}[Finite-sample unbiasedness for the mean]
\label{supp:mean}
Let $\mu_0=\E Y$ and $\psi_\theta=Y-\theta$, with features that do not depend on $\theta$.
The root of $\wh\Psi_{\rm cf}$ is then
\begin{equation}
 \wh\mu_{\rm cf}=\frac1K\sum_k\{\overline Y_{I_k}
       +\wh\Lambda_k(\overline\Phi_{J_k}-\overline\Phi_{I_k})\},
 \label{eq:mean}
\end{equation}
where the bars denote averages over the indicated fold of the responses and of the features selected for fold $k$.
Assume the fold contributions are integrable.
Then $\E(\wh\mu_{\rm cf})=\mu_0$ for arbitrary measurable training-stage selection and weights satisfying the outer-fold separation.
\end{proposition}

\begin{proof}
For fold $k$, the estimating function is $\wh\Psi_k(\theta)=\wh\mu_k-\theta$, where $\wh\mu_k$ is the $k$th term of \eqref{eq:mean}.
By \Cref{lem:supp_centering}, $0=\E\{\wh\Psi_k(\mu_0)\mid\mathscr F_{-k}\} =\E(\wh\mu_k\mid\mathscr F_{-k})-\mu_0$.
Averaging over folds and applying iterated expectation proves the result.
\end{proof}

\begin{lemma}[Foldwise replacement]
\label{lem:supp_fold_replacement}
Let $d_{k,\theta}(O)=\wh h_{k,\theta}(O)-h^\circ_\theta(O)$.
Under \Cref{cond:design},
\begin{align}
 \sqrt n\,\frac1K\sum_{k=1}^K
 \{\mathbb P_{J_k}d_{k,\theta_0}
   -\mathbb P_{I_k}d_{k,\theta_0}\}&=o_p(1),
 \label{eq:supp_replacement_point}\\
 \sup_{\theta\in\calN_0}\left\|
 \frac1K\sum_{k=1}^K
 \{\mathbb P_{J_k}d_{k,\theta}
   -\mathbb P_{I_k}d_{k,\theta}\}\right\|&=o_p(1).
 \label{eq:supp_replacement_uniform}
\end{align}
The uniform conclusion also holds with $d_{k,\theta}$ replaced by its Jacobian $\dot d_{k,\theta}$.
\end{lemma}

\begin{proof}
For equal-sized folds, let $n_k=|I_k|=n/K$ and $N_k=|J_k|=N/K$.
The fold empirical averages are
\begin{align*}
    \mathbb P_{I_k}f=\frac{1}{n_k}\sum_{i\in I_k}f(O_i),\quad \mathbb P_{J_k}f=\frac{1}{N_k}\sum_{u\in J_k}f(\widetilde O_u).
\end{align*}
The sigma-field \(\mathscr F_{-k}\) contains all information used to construct \(\widehat S_k\), \(\widehat\Lambda_k\), and hence \(\widehat h_{k,\theta}\).
The held-out observations in \(I_k\) and \(J_k\) are independent of \(\mathscr F_{-k}\).
Therefore, conditional on \(\mathscr F_{-k}\), the function \(d_{k,\theta}\) is fixed.
Moreover, because \(d_{k,\theta}\) depends only on \(O=(X,H)\), the labeled and unlabeled held-out observations have the same relevant population law \(P_O\).
Thus,
\begin{align*}
    \mathbb E\{d_{k,\theta}(O_i)\mid\mathscr F_{-k}\}=\mathbb E\{d_{k,\theta}(\widetilde O_u)\mid\mathscr F_{-k}\}=P_Od_{k,\theta}.
\end{align*}

For a fold $k$, let \(\mu_k=\mathbb E\{d_{k,\theta_0}(O_i)\mid\mathscr F_{-k}\}.\) Then
\begin{align*}
    \mathbb P_{J_k}d_{k,\theta_0}-\mathbb P_{I_k}d_{k,\theta_0}=\mathbb P_{J_k}(d_{k,\theta_0}-\mu_k)-\mathbb P_{I_k}(d_{k,\theta_0}-\mu_k).
\end{align*}
The two centered sample means are conditionally independent.
Therefore, their conditional cross term is zero, and
\begin{align*}
    &\mathbb E\left[\left\|\mathbb P_{J_k}d_{k,\theta_0}-\mathbb P_{I_k}d_{k,\theta_0}\right\|_2^2\ \middle|\ \mathscr F_{-k}\right]\\
 &\quad =\mathbb E\left[\left\|\mathbb P_{J_k}(d_{k,\theta_0}-\mu_k)\right\|_2^2\ \middle|\ \mathscr F_{-k}\right]\\
 &\qquad +\mathbb E\left[\left\|\mathbb P_{I_k}(d_{k,\theta_0}-\mu_k)\right\|_2^2\ \middle|\ \mathscr F_{-k}\right].
\end{align*}
For an average of \(q\) independent centered vectors, we have the fact
\begin{align*}
    \mathbb E\left\|\frac{1}{q}\sum_{\ell=1}^q Z_\ell\right\|_2^2=\frac{1}{q}\mathbb E\|Z_1\|_2^2.
\end{align*}
Consequently
\begin{align*}
    \mathbb E\left[\left\|\mathbb P_{J_k}d_{k,\theta_0}-\mathbb P_{I_k}d_{k,\theta_0}\right\|_2^2\ \middle|\ \mathscr F_{-k}\right]=\left(\frac{1}{N_k}+\frac{1}{n_k}\right)\mathbb E\left[\|d_{k,\theta_0}-\mu_k\|_2^2\mid\mathscr F_{-k}\right].
\end{align*}
Since centering reduces the second moment,
\[
\mathbb E[\|d_{k,\theta_0}-\mu_k\|_2^2
\mid\mathscr F_{-k}]\le\mathbb E[
\|d_{k,\theta_0}\|_2^2\mid\mathscr F_{-k}]=\|d_{k,\theta_0}\|_{L_2}^2.
\]
It follows that
\begin{align*}
    \mathbb E\left[n\left\|
\mathbb P_{J_k}d_{k,\theta_0}-\mathbb P_{I_k}d_{k,\theta_0}
\right\|_2^2
\ \middle|\ \mathscr F_{-k}
\right]&\le
n\left(
\frac{1}{N_k}+\frac{1}{n_k}
\right)
\|d_{k,\theta_0}\|_{L_2}^2\\
&\le K(1+r_n)\|d_{k,\theta_0}\|_{L_2}^2=o_p(1),
\end{align*}
where we used \Cref{cond:design} and $r_n=n/N$ in the last estimate.
Conditional Markov's inequality then gives
\begin{align*}
    \sqrt n\left\{\mathbb P_{J_k}d_{k,\theta_0}-\mathbb P_{I_k}d_{k,\theta_0}\right\}=o_p(1)
\end{align*}
for each fixed fold.
The triangle inequality and fixed $K$ then prove \eqref{eq:supp_replacement_point}; no independence among the $K$ fitted nuisances is needed.

For the uniform result, define the random envelope
\begin{align*}
    D_k(O)=\sup_{\theta\in\calN_0}\|d_{k,\theta}(O)\|.
\end{align*}
For every $\theta$,
\begin{align*}
 &\left\|\mathbb P_{J_k}d_{k,\theta}-\mathbb P_{I_k}d_{k,\theta}\right\|_2\le\left\|\mathbb P_{J_k}d_{k,\theta}\right\|_2+\left\|\mathbb P_{I_k}d_{k,\theta}\right\|_2\\
 &\le\mathbb P_{J_k}\|d_{k,\theta}\|_2+\mathbb P_{I_k}\|d_{k,\theta}\|_2\le\mathbb P_{J_k}D_k+\mathbb P_{I_k}D_k.
\end{align*}
The right-hand side does not depend on \(\theta\).
Therefore,
\begin{align*}
    \sup_{\theta\in\mathcal N_0}\left\|\mathbb P_{J_k}d_{k,\theta}-\mathbb P_{I_k}d_{k,\theta}\right\|_2\le\mathbb P_{J_k}D_k+\mathbb P_{I_k}D_k.
\end{align*}
Conditional on \(\mathscr F_{-k}\),
\begin{align*}
\mathbb E(\mathbb P_{J_k}D_k\mid\mathscr F_{-k})=P_OD_k,\quad \mathbb E(\mathbb P_{I_k}D_k\mid\mathscr F_{-k})=P_OD_k.
\end{align*}
Thus,
\begin{align*}
    \mathbb E[\mathbb P_{J_k}D_k+\mathbb P_{I_k}D_k\mid\mathscr F_{-k}]=2P_OD_k.
\end{align*}
By conditional Cauchy–Schwarz,
\[
P_OD_k\le(P_OD_k^2)^{1/2}=\|D_k\|_{L_2}.
\]
\Cref{cond:design} implies
\begin{align*}
    \|D_k\|_{L_2}=o_p(1).
\end{align*}
Therefore,
\begin{align*}
    \mathbb E[\mathbb P_{J_k}D_k+\mathbb P_{I_k}D_k\mid\mathscr F_{-k}]=o_p(1).
\end{align*}
Conditional Markov’s inequality implies
\begin{align*}
    \mathbb P_{J_k}D_k+\mathbb P_{I_k}D_k=o_p(1).
\end{align*}
Hence,
\begin{align*}
    \sup_{\theta\in\mathcal N_0}\left\|\mathbb P_{J_k}d_{k,\theta}-\mathbb P_{I_k}d_{k,\theta}\right\|_2=o_p(1).
\end{align*}
A finite average over \(k=1,\ldots,K\) remains \(o_p(1)\), proving
\begin{align*}
    \sup_{\theta\in\mathcal N_0}\left\|\frac{1}{K}\sum_{k=1}^K\left\{\mathbb P_{J_k}d_{k,\theta}-\mathbb P_{I_k}d_{k,\theta}\right\}\right\|_2=o_p(1).
\end{align*}

The derivative assertion follows by the same argument from the second part of \Cref{cond:design}.
\end{proof}

\Needspace{4\baselineskip}
\begin{lemma}[Local convergence of the cross-fitted score]
\label{lem:supp_score_uniform}
Under the conditions of \Cref{thm:crossfit},
\begin{align}
 \sup_{\theta\in\mathcal K_0}
 \norm{\wh\Psi_{\rm cf}(\theta)-\Psi(\theta)}&=o_p(1),
 \label{eq:supp_cf_ulln}\\
 \sup_{\theta\in\mathcal K_0}
 \norm{\dot{\wh\Psi}_{\rm cf}(\theta)-\mathbb{E}\dot\psi_\theta}&=o_p(1).
 \label{eq:supp_cf_jacobian_ulln}
\end{align}
\end{lemma}

\begin{proof}
For equal folds, averaging their labeled and unlabeled empirical measures recovers the full empirical measures.
Add and subtract $h^\circ_\theta$ to write
\begin{align}
 \wh\Psi_{\rm cf}(\theta)-\Psi(\theta)
 ={}&(\mathbb P_n-\mathbb{E})\psi_\theta
 +(\wt{\mathbb P}_N-P_O)h^\circ_\theta
 -(\mathbb P_n-P_O)h^\circ_\theta\notag\\
 &+\frac1K\sum_{k=1}^K
 \{\mathbb P_{J_k}d_{k,\theta}
   -\mathbb P_{I_k}d_{k,\theta}\}.
 \label{eq:supp_cf_uniform_decomp}
\end{align}
The first term is uniformly $o_p(1)$ by \Cref{lem:supp_ulln}.
\Cref{cond:design} ensures integrable envelopes for $h^\circ_\theta$ and $\dot h^\circ_\theta$.
On the convex set $\mathcal K_0$, the derivative envelope makes $h^\circ_\theta$ Lipschitz and
\begin{align}\label{eq_prf_hbound}
    \|h^\circ_\theta(O)-h^\circ_{\theta'}(O)\|_2\le M_h(O)\|\theta-\theta'\|_2,
\end{align}
for any $\theta,\theta^{\prime}\in\mathcal{K}_0$.
Moreover, \Cref{cond:design} supplies an \(L_4(P_O)\) envelope for the derivative, so \(P_OM_h<\infty\).

For any \(\eta>0\), compactness of \(\mathcal K_0\) gives a finite \(\eta\)-net \(\{\theta_1,\ldots,\theta_J\}\) of \(\mathcal K_0\).
For every \(\theta\), choose \(\theta_j\) such that \(\|\theta-\theta_j\|_2\le\eta\).
By \eqref{eq_prf_hbound}
\begin{align*}
    \sup_{\theta\in\mathcal K_0}\|(\mathbb P_m-P_O)h^\circ_\theta\|_2\le\max_{1\le j\le J}\|(\mathbb P_m-P_O)h^\circ_{\theta_j}\|_2+\eta\{\mathbb P_mM_h+P_OM_h\}.
\end{align*}
For fixed \(\eta\), the first term tends to zero in probability because the net is finite and the ordinary law of large numbers applies at every \(\theta_j\).
Moreover,
\begin{align*}
    \mathbb P_mM_h\longrightarrow P_OM_h
\end{align*}
in probability.
Taking \(m\to\infty\) first and then \(\eta\downarrow0\) establishes the following two convergence statements:
\begin{align*}
    \sup_{\theta\in\mathcal K_0}\|(\widetilde{\mathbb P}_N-P_O)h^\circ_\theta\|_2=o_p(1),\quad \sup_{\theta\in\mathcal K_0}\|(\mathbb P_n-P_O)h^\circ_\theta\|_2=o_p(1).
\end{align*}

Next, we consider the uniform convergence of the Jacobian.
Note that
\begin{align*}
\dot{\widehat\Psi}_{\mathrm{cf}}(\theta)-\mathbb{E}\dot\psi_\theta=&(\mathbb P_n-\mathbb{E})\dot\psi_\theta+(\widetilde{\mathbb P}_N-P_O)\dot h^\circ_\theta
-(\mathbb P_n-P_O)\dot h^\circ_\theta\\
&+\frac1K\sum_{k=1}^K
\left\{\mathbb P_{J_k}\dot d_{k,\theta}
-\mathbb P_{I_k}\dot d_{k,\theta}\right\}.
\end{align*}
The first and last terms are handled by the derivative versions of Lemmas \ref{lem:supp_ulln} and \ref{lem:supp_fold_replacement}.
It remains to establish a uniform law for \(\dot h^\circ_\theta\).
Define
\[
 \omega_\delta(O)=
 \sup_{\substack{\theta,\theta'\in\mathcal K_0\\
                  \|\theta-\theta'\|\le\delta}}
 \norm{\dot h^\circ_\theta(O)-\dot h^\circ_{\theta'}(O)}.
\]
Continuous differentiability gives $\omega_\delta(O)\downarrow0$ as $\delta\downarrow0$.
With
\begin{align*}
    F_{\dot h}(O)=\sup_{\theta\in\mathcal K_0}\|\dot h^\circ_\theta(O)\|_{\mathrm F},
\end{align*}
we have
\begin{align*}
    \omega_\delta(O)\le 2F_{\dot h}(O).
\end{align*}
The derivative envelope is integrable, so dominated convergence yields
\begin{align*}
    P_O\omega_\delta\longrightarrow0.
\end{align*}
Using a finite \(\delta\)-net,
\begin{align*}
\sup_{\theta\in\mathcal K_0}
\|(\mathbb P_m-P_O)\dot h^\circ_\theta\|_{\mathrm F}
\le
\max_j
\|(\mathbb P_m-P_O)\dot h^\circ_{\theta_j}\|_{\mathrm F}+\mathbb P_m\omega_\delta+P_O\omega_\delta.
\end{align*}
For fixed \(\delta\), the first term is \(o_p(1)\), while \(\mathbb P_m\omega_\delta\to P_O\omega_\delta\).
Letting \(m\to\infty\) and then \(\delta\downarrow0\), the above discussion implies that the remaining terms are $o_p(1)$.
This proves \eqref{eq:supp_cf_jacobian_ulln}.
\end{proof}

\begin{proof}[Proof of \Cref{thm:crossfit}]
Write $h^{\circ}_0=h^{\circ}_{\theta_0}$ and $\wh h_{k,0}=\wh\Lambda_k\Phi_{\wh S_k,\theta_0}$.
By \eqref{eq:supp_replacement_point},
\begin{equation}
 \sqrt n\,\wh\Psi_{\rm cf}(\theta_0)
 =\sqrt n\,\wh\Psi^\circ(\theta_0)+o_p(1).
 \label{eq:supp_score_replacement}
\end{equation}
Let $\mu_h=P_Oh^\circ_0$.
The fixed-limit score has the representation
\begin{align*}
 \sqrt n\,\wh\Psi^\circ(\theta_0)
 ={}&\frac1{\sqrt n}\sum_{i=1}^n
 \{\psi_0(X_i,Y_i)-h^\circ_0(O_i)+\mu_h\}\\
 &+\sqrt{\frac nN}\frac1{\sqrt N}\sum_{u=1}^N
 \{h^\circ_0(\wt O_u)-\mu_h\}.
 \label{eq:supp_fixed_limit_score}
\end{align*}
Both summand sequences are centered, have finite second moments, and are independent of each other.
The multivariate central limit theorem and $n/N\to r$ give
\begin{equation}
 \sqrt n\,\wh\Psi^\circ(\theta_0)
 \dto N(0,\Omega^\circ).
 \label{eq:supp_fixed_limit_clt}
\end{equation}

We next establish consistency of the selected root.
Because $\Psi$ is continuous, $\theta_0$ is its only zero in $\calN$, and $\mathcal K_0$ is compact,
\begin{equation}
 \inf_{\theta\in\mathcal K_0:\,\|\theta-\theta_0\|\ge\epsilon}
 \norm{\Psi(\theta)}>0
 \qquad\text{for every }\epsilon>0.
 \label{eq:supp_local_separation}
\end{equation}
On the event that $\wh\theta_{\rm cf}\in\mathcal K_0$ and is an exact root, \eqref{eq:supp_cf_ulln} and \eqref{eq:supp_local_separation} force $\|\wh\theta_{\rm cf}-\theta_0\|<\epsilon$.
This event has probability tending to one, so $\wh\theta_{\rm cf}\pto\theta_0$.

Apply the exact integral expansion
\[
 0=\wh\Psi_{\rm cf}(\theta_0)
 +\left\{\int_0^1\dot{\wh\Psi}_{\rm cf}
 (\theta_0+t(\wh\theta_{\rm cf}-\theta_0))\,dt\right\}
 (\wh\theta_{\rm cf}-\theta_0).
\]
Let $\wh J_n$ denote the integral matrix.
By \eqref{eq:supp_cf_jacobian_ulln},
\begin{align*}
 \norm{\wh J_n-A_0}
 &\le \sup_{\theta\in\mathcal K_0}
       \norm{\dot{\wh\Psi}_{\rm cf}(\theta)-\mathbb{E}\dot\psi_\theta}
 +\sup_{0\le t\le1}
       \norm{\mathbb{E}\dot\psi_{\theta_0+t(\wh\theta_{\rm cf}-\theta_0)}-A_0},
\end{align*}
where recall that $A_0=\E\dot\psi_{\theta_0}(X,Y)$.
The first term is \(o_p(1)\) by Lemma \ref{lem:supp_score_uniform}.
For the second term, consistency implies
\begin{align*}
    \sup_{0\le t\le1}\|\theta_t-\theta_0\|\le\|\widehat\theta_{\mathrm{cf}}-\theta_0\|=o_p(1).
\end{align*}
Continuity of \(\dot\psi_\theta\), together with its integrable envelope, gives continuity of
\begin{align*}
    \theta\longmapsto P\dot\psi_\theta
\end{align*}
at $\theta_0$.
Thus the second term is also $o_p(1)$.
Nonsingularity of $A_0$ implies $\wh J_n^{-1}\pto A_0^{-1}$.
Solving the integral expansion and combining \eqref{eq:supp_score_replacement} with \eqref{eq:supp_fixed_limit_clt} proves \eqref{eq:crossfit_clt}.

It remains to verify the covariance estimator.
We use the elementary inequality, valid for any vectors $U_i,V_i$ on a finite sample,
\begin{equation}
 \norm{\wh\Var(U)-\wh\Var(V)}
 \le C\{\mathbb P_m\norm{U-V}^2\}^{1/2}
 \left[\{\mathbb P_m\norm U^2\}^{1/2}
      +\{\mathbb P_m\norm V^2\}^{1/2}\right],
 \label{eq:supp_variance_perturb}
\end{equation}
which follows by expanding the two raw second moments and their centering terms.
Define $\xi_i^\circ=\psi_0(X_i,Y_i)-h_0^\circ(O_i)$ and $\eta_u^\circ=h_0^\circ(\wt O_u)$.
For each fixed fold, the Lipschitz envelopes, root consistency, and \Cref{cond:design} imply
\begin{align}
 \mathbb P_{I_k}\norm{\xi_{i,k}-\xi_i^\circ}^2=o_p(1),\quad
 \mathbb P_{J_k}\norm{\eta_{u,k}-\eta_u^\circ}^2=o_p(1).
 \label{eq:supp_fold_l2_variance}
\end{align}
To see the first claim, split the difference into $\psi_{\wh\theta_{\rm cf}}-\psi_0$, $\wh h_{k,\wh\theta_{\rm cf}}-\wh h_{k,\theta_0}$, and $\wh h_{k,\theta_0}-h_0^\circ$.
The first two empirical squared means are $o_p(1)$ by the Lipschitz envelopes and root consistency.
Conditional on $\mathscr F_{-k}$, the expectation of the third is its conditional $L_2$ norm squared, which is $o_p(1)$; conditional Markov's inequality completes the argument.
The unlabeled claim is identical.

The empirical second moments in \eqref{eq:supp_variance_perturb} are stochastically bounded by the fourth-moment envelopes.
Thus \eqref{eq:supp_variance_perturb}--\eqref{eq:supp_fold_l2_variance}, followed by the ordinary law of large numbers for the fixed limit variables, give
\begin{align*}
 \wh\Var_{I_k}(\xi_{i,k})&\pto\Var(\psi_0-h_0^\circ),\\
 \wh\Var_{J_k}(\eta_{u,k})&\pto\Var(h_0^\circ).
\end{align*}
Because $K$ is fixed and $r_n\to r$, averaging yields $\wh\Omega_{\rm cf}\pto\Omega^\circ$.
Finally, decompose
\begin{align*}
   \|\widehat A_{\mathrm{cf}}-A_0\|\le\|(\mathbb P_n-P)\dot\psi_{\widehat\theta_{\mathrm{cf}}}\|+\|P\dot\psi_{\widehat\theta_{\mathrm{cf}}}-P\dot\psi_{\theta_0}\|.
\end{align*}
The first term is \(o_p(1)\) by \Cref{lem:supp_ulln}, the second is \(o_p(1)\) by root consistency and continuity.
Hence  $\wh A_{\rm cf}\pto A_0$.
The inverse map is continuous at nonsingular $A_0$, so \eqref{eq:sandwich} converges to $\Sigma^\circ$.
Since this is the covariance of the $\sqrt n$ limit, the covariance used for Wald inference on $\theta_0$ is $\wh\Sigma_{\rm cf}/n$.
Studentization is valid for any fixed linear combination with positive limiting variance; a joint inverse-covariance Wald statistic additionally requires $\Sigma^\circ$ to be positive definite.
\end{proof}

\clearpage
\part{Theoretical extensions}

\section{A generalized oracle identity and the scalar-weight corollary}\label{supp:general_oracle}

The logistic study of \Cref{sec:real_lucas} modifies the criterion of \Cref{sec:oracle_design}: the weight is restricted to a linear class with one scalar per action.
The feature standardization of \Cref{supp:scaling} modifies it in another way, by replacing the ridge $\rho I$ with a diagonal penalty.
This section proves a single oracle identity that covers a general penalty matrix and a linear weight class, and then derives \Cref{cor:lucas_oracle} from it.

\par\addvspace{6pt}\noindent\textbf{Setup.}
Fix a feasible design $S$ and $W\succeq0$ with $W\neq0$.
Let $P_S\succeq0$ be a symmetric penalty matrix such that $M_S^P=\Sigma_{SS}+\rho P_S$ is nonsingular (the main paper uses $P_S=I$).
Let $\mathcal L_S\subseteq\R^{p\times d_S}$ be a linear subspace of admissible weights.
The penalized criterion is
\[ Q^P(S,\Lambda)=\tr\{W_0\Omega_S(\Lambda)\}+(1+r)\rho\tr(W_0\Lambda P_S\Lambda^{\mathsf T}).\]To describe a restricted class, choose a basis $E_1,\ldots,E_q$ of $\mathcal L_S$, write each admissible weight as $\Lambda(\lambda)=\sum_{j=1}^q\lambda_jE_j$ with $\lambda\in\R^q$, and set\[ g_j=\tr(W_0E_jC_S^{\mathsf T}),\qquad H_{jl}=\tr(W_0E_jM_S^PE_l^{\mathsf T}),\qquad j,l=1,\ldots,q.\]The vector $g$ plays the role of $C_S$, and the matrix $H$ plays the role of $M^P_S$, after projection onto the admissible class.

\begin{proposition}[Generalized oracle identity]\label{prop:supp_general_oracle}

The following hold.

\begin{enumerate}[label=(\alph*)]
\item \emph{Unrestricted weights.}
If $\mathcal L_S=\R^{p\times d_S}$, then $\Lambda^P_S=(1+r)^{-1}C_S(M_S^P)^{-1}$ minimizes $Q^P(S,\cdot)$, and \eqref{eq:completed_quadratic} holds with $\Sigma_{SS}+\rho I$ replaced by $M^P_S$ and $V_{\rho,W}(S)$ replaced by $V^P(S)=\tr\{W_0C_S(M^P_S)^{-1}C_S^{\mathsf T}\}$.
Moreover,\[ \Omega_S(\Lambda^P_S)=\Var(\psi_0)-\frac1{1+r}C_S(M_S^P)^{-1}(\Sigma_{SS}+2\rho P_S)(M_S^P)^{-1}C_S^{\mathsf T}\preceq\Var(\psi_0).\]
\item \emph{Restricted weights.}
In general, $H\succeq0$, $g$ lies in the range of $H$, and $\lambda^\star=(1+r)^{-1}H^{+}g$ minimizes $\lambda\mapsto Q^P\{S,\Lambda(\lambda)\}$, where $H^+$ is the Moore--Penrose inverse.
Moreover,
\begin{align*}
 Q^P\{S,\Lambda(\lambda)\}&=\tr\{W_0\Var(\psi_0)\}+(1+r)(\lambda-\lambda^\star)^{\mathsf T}H(\lambda-\lambda^\star)-\frac{V^{\mathcal L}(S)}{1+r},\\
  V^{\mathcal L}(S)&=g^{\mathsf T}H^{+}g.
\end{align*}
The minimizer is unique if $H$ is positive definite.
\item \emph{Safety and comparison.}
$\tr[W_0\Omega_S\{\Lambda(\lambda^\star)\}]\le\tr\{W_0\Var(\psi_0)\}-V^{\mathcal L}(S)/(1+r)$, and $V^{\mathcal L}(S)\le V^P(S)$.
\item \emph{Monotonicity.}
Suppose that, whenever $S\subseteq T$, the principal submatrix of $P_T$ on the coordinates of $S$ equals $P_S$, and padding with zero columns maps $\mathcal L_S$ into $\mathcal L_T$.
Then $V^{\mathcal L}(S)\le V^{\mathcal L}(T)$.
Both requirements hold when $P_S$ is block diagonal with a fixed block for each configuration and $\mathcal L_S$ is a product of fixed per-configuration classes.
\end{enumerate}
\end{proposition}

\begin{proof}
Firstly, expanding \eqref{eq:omega} as in the proof of \Cref{prop:oracle} gives $\Omega_S(\Lambda)=\Var(\psi_0)-C_S\Lambda^{\mathsf T}-\Lambda C_S^{\mathsf T}+(1+r)\Lambda\Sigma_{SS}\Lambda^{\mathsf T}$.
Taking the $W_0$-weighted trace, using $\tr(W_0C_S\Lambda^{\mathsf T})=\tr(W_0\Lambda C_S^{\mathsf T})$ for symmetric $W_0$, and adding the penalty gives
\begin{equation} 
Q^P(S,\Lambda)=\tr\{W_0\Var(\psi_0)\}-2\tr(W_0\Lambda C_S^{\mathsf T})+(1+r)\tr(W_0\Lambda M_S^P\Lambda^{\mathsf T}). \label{eq:supp_general_Q}
\end{equation}
Every part of the proposition is a statement about this quadratic function of $\Lambda$.
(a) With $M_S$ replaced by $M^P_S$, \eqref{eq:supp_general_Q} is the expression completed into a square in the proof of \Cref{prop:oracle}.
That argument uses only that $M^P_S$ is symmetric and nonsingular, and the nonnegativity of the resulting quadratic term uses only $M^P_S\succeq0$, which holds because $\Sigma_{SS}\succeq0$ and $P_S\succeq0$.
This gives the identity and the minimizer.
For the covariance formula, substitute $\Lambda^P_S=(1+r)^{-1}C_S(M^P_S)^{-1}$ into the expansion of $\Omega_S(\Lambda)$ in the proof of \Cref{prop:oracle}:
\[ \Omega_S(\Lambda^P_S)=\Var(\psi_0)-\frac1{1+r}C_S(M_S^P)^{-1}\bigl(2M^P_S-\Sigma_{SS}\bigr)(M_S^P)^{-1}C_S^{\mathsf T}.\]
Since $2M^P_S-\Sigma_{SS}=\Sigma_{SS}+2\rho P_S\succeq0$, the subtracted matrix is positive semidefinite, which gives the inequality.
(b) Substituting $\Lambda(\lambda)=\sum_j\lambda_jE_j$ into \eqref{eq:supp_general_Q} and using the definitions of $g$ and $H$ gives
\[ Q^P\{S,\Lambda(\lambda)\}=\tr\{W_0\Var(\psi_0)\}-2\lambda^{\mathsf T}g+(1+r)\lambda^{\mathsf T}H\lambda.\]
We first check that this quadratic has a minimizer.
For every $v\in\R^q$, $v^{\mathsf T}Hv=\tr\{W_0\Lambda(v)M^P_S\Lambda(v)^{\mathsf T}\}=\|W_0^{1/2}\Lambda(v)(M^P_S)^{1/2}\|_{\rm F}^2\ge0$, so $H\succeq0$.
If $Hv=0$, then $v^{\mathsf T}Hv=0$, so $W_0^{1/2}\Lambda(v)=0$ because $M^P_S$ is invertible.
Consequently $v^{\mathsf T}g=\tr\{W_0^{1/2}\Lambda(v)C_S^{\mathsf T}W_0^{1/2}\}=0$.
Thus $g$ is orthogonal to the kernel of $H$.
Since $H$ is symmetric, $g$ lies in its range, and $HH^+g=g$.
With $\lambda^\star=(1+r)^{-1}H^+g$, this gives $(1+r)H\lambda^\star=g$, and completing the square yields
\[ -2\lambda^{\mathsf T}g+(1+r)\lambda^{\mathsf T}H\lambda =(1+r)(\lambda-\lambda^\star)^{\mathsf T}H(\lambda-\lambda^\star)-(1+r)\lambda^{\star\mathsf T}H\lambda^\star,\]
where $(1+r)\lambda^{\star\mathsf T}H\lambda^\star=g^{\mathsf T}H^+HH^+g/(1+r)=g^{\mathsf T}H^+g/(1+r)$.
The quadratic term is nonnegative and vanishes exactly on $\lambda^\star$ plus the kernel of $H$, so the minimizer is unique when $H\succ0$.
(c) For every $\Lambda$, the penalty satisfies $\tr(W_0\Lambda P_S\Lambda^{\mathsf T})=\tr(W_0^{1/2}\Lambda P_S\Lambda^{\mathsf T}W_0^{1/2})\ge0$, so $\tr\{W_0\Omega_S(\Lambda)\}\le Q^P(S,\Lambda)$.
Evaluating at $\Lambda(\lambda^\star)$ and using (b) gives the first claim.
For the second, \eqref{eq:supp_general_Q} shows that $V^{\mathcal L}(S)/(1+r)$ and $V^P(S)/(1+r)$ equal $\tr\{W_0\Var(\psi_0)\}$ minus the minimum of $Q^P(S,\cdot)$ over $\mathcal L_S$ and over all weights, respectively.
A minimum over a smaller set is larger, so $V^{\mathcal L}(S)\le V^P(S)$.
(d) Let $S\subseteq T$ and $\Lambda\in\mathcal L_S$, and let $\Lambda_0$ be $\Lambda$ padded with zero columns for the coordinates in $T\setminus S$.
By assumption $\Lambda_0\in\mathcal L_T$.
The zero columns do not contribute to $\Omega_T(\Lambda_0)$, and, because the principal submatrix of $P_T$ on $S$ equals $P_S$, they do not contribute to the penalty either.
Hence $Q^P(T,\Lambda_0)=Q^P(S,\Lambda)$, the minimum over $\mathcal L_T$ is at most the minimum over $\mathcal L_S$, and $V^{\mathcal L}(S)\le V^{\mathcal L}(T)$ by the representation in (c).\end{proof}

\par\addvspace{6pt}\noindent\textbf{Scalar-block weights of the logistic study.}
The logistic study of \Cref{sec:real_lucas} restricts each weight block on the raw score scale to a scalar multiple of the identity.
For a design $S$ with $s=|S|$ configurations, the admissible weights are
\begin{equation}
 \Lambda(\lambda)=[\lambda_1I_8\ \cdots\ \lambda_sI_8]
 \in\R^{8\times8s},\qquad \lambda\in\R^s,
 \label{eq:lucas_lambda}
\end{equation}
where $\lambda_j$ weights the $j$th selected configuration.
This replaces the matrix optimum of \Cref{prop:oracle} by an optimum over a linear class of weights, so the oracle identity and its guarantee are restated for this class.
In raw coordinates, the standardized ridge minimizes $Q^D(S,\Lambda)=\tr\{W_0\Omega_S(\Lambda)\}+(1+r)\rho\,\tr(W_0\Lambda D_S^2\Lambda^{\mathsf T})$, where $D_S=\diag(D_{S,1},\ldots,D_{S,s})$ collects the fixed, positive coordinate scales of the selected blocks.
For $S=\{c_1,\ldots,c_s\}$, write $C_{S,j}=\Cov(\psi_0,\Phi_{c_j,0})$ and $\Sigma_{S,jl}=\Cov(\Phi_{c_j,0},\Phi_{c_l,0})$ for the $8\times8$ blocks, and define $g_S\in\R^s$ and $H_S\in\R^{s\times s}$ by
\[
 g_{S,j}=\tr(W_0C_{S,j}),\qquad
 H_{S,jl}=\tr\{W_0(\Sigma_{S,jl}+\rho\,\ind\{j=l\}D_{S,j}^2)\}.
\]

\begin{corollary}[Oracle identity for scalar-block weights]
\label{cor:lucas_oracle}
Let $W\succeq0$ with $W\neq0$, and let $\Lambda(\lambda)=[\lambda_1I_8\ \cdots\ \lambda_sI_8]$.
For every feasible $S$, the following hold.
\begin{enumerate}[label=(\roman*)]
\item $H_S\succeq\rho\,\underline d_S^{\,2}\tr(W_0)I_s\succ0$, where $\underline d_S$ is the smallest diagonal entry of $D_S$.
The vector $\lambda^\star_S=(1+r)^{-1}H_S^{-1}g_S$ is the unique minimizer of $Q^D\{S,\Lambda(\lambda)\}$ over $\lambda\in\R^s$, and
\begin{gather*}
 Q^D\{S,\Lambda(\lambda)\}=\tr\{W_0\Var(\psi_0)\}
 +(1+r)(\lambda-\lambda^\star_S)^{\mathsf T}H_S(\lambda-\lambda^\star_S)
 -\frac{V^{\mathcal L}(S)}{1+r},
 \\
 V^{\mathcal L}(S)=g_S^{\mathsf T}H_S^{-1}g_S.
\end{gather*}
\item $V^{\mathcal L}(\varnothing)=0$, $V^{\mathcal L}$ is nondecreasing under set inclusion, and $V^{\mathcal L}(S)$ is at most the value attained by an unrestricted matrix weight under the same penalty.
\item $\tr\{WA_0^{-1}\Omega_S(\Lambda(\lambda^\star_S))A_0^{-\mathsf T}\}\le\tr\{WA_0^{-1}\Var(\psi_0)A_0^{-\mathsf T}\}-V^{\mathcal L}(S)/(1+r)$.
\item With estimated scales $\wh D_S$, the uniform value error for $V^{\mathcal L}$ is $O_p(\norm{\wt\theta_m-\theta_0}_2+m^{-1/2}+\norm{\wh D-D})$, and the regret bound of \Cref{thm:exact} holds at this rate.
\end{enumerate}
\end{corollary}

Part (iii) protects the $W$-weighted sum of coefficient variances, not each coefficient separately.
This is weaker than \Cref{cor:oracle_safety} for the unrestricted matrix weight.
With $W=I_8$, part (iii) states that, for the oracle scalar weights, the sum of the asymptotic variances of the eight coefficients on the standardized scale is at most its labeled-only value minus $V^{\mathcal L}(S)/(1+r)$.
The variance of $\theta_{\mathrm N}$ alone is not protected.

\begin{proof}[Proof of \Cref{cor:lucas_oracle}]

\emph{Step 1: identification with \Cref{prop:supp_general_oracle}.}
Take $\mathcal L_S=\{\Lambda(\lambda):\lambda\in\R^s\}$ with basis $E_j=\Pi_j$, the $8\times8s$ matrix whose $j$th $8\times8$ block is $I_8$ and other blocks are zero, and take $P_S=D_S^2$.
Then $\Pi_jC_S^{\mathsf T}=C_{S,j}^{\mathsf T}$ and $\Pi_jM^P_S\Pi_l^{\mathsf T}=\Sigma_{S,jl}+\rho\ind\{j=l\}D_{S,j}^2$.
Hence $g$ and $H$ of \Cref{prop:supp_general_oracle} coincide with $g_S$ and $H_S$ defined above, by $\tr(W_0C_{S,j}^{\mathsf T})=\tr(W_0C_{S,j})$.

\emph{Step 2: the lower bound on $H_S$.}
Split $H_S$ into a covariance part and a penalty part.
For $v\in\R^s$,
\[ \sum_{j,l}v_jv_l\tr(W_0\Sigma_{S,jl})=\tr\Bigl\{W_0\Var\Bigl(\sum_jv_j\Phi_{c_j,0}\Bigr)\Bigr\}\ge0,\]
so the covariance part is positive semidefinite.
The penalty part is diagonal with entries $\rho\tr(W_0D_{S,j}^2)=\rho\tr(D_{S,j}W_0D_{S,j})\ge\rho\,\underline d_S^{\,2}\tr(W_0)$.
Since $W_0\succeq0$ is nonzero, $\tr(W_0)>0$, which proves $H_S\succeq\rho\,\underline d_S^{\,2}\tr(W_0)I_s\succ0$.

\emph{Step 3: parts (i)--(iii).}
Because $H_S\succ0$, \Cref{prop:supp_general_oracle}(b) gives the unique minimizer $\lambda^\star_S=(1+r)^{-1}H_S^{-1}g_S$ and the identity in part (i).
The block structure satisfies the requirements of \Cref{prop:supp_general_oracle}(d), which gives the monotonicity in part (ii), and \Cref{prop:supp_general_oracle}(c) gives the comparison with the unrestricted value.
Part (iii) is the first claim of \Cref{prop:supp_general_oracle}(c), rewritten with $\tr(W_0\Omega)=\tr(WA_0^{-1}\Omega A_0^{-\mathsf T})$.

\emph{Step 4: part (iv).}
Let $\wh g_S$ and $\wh H_S$ be the empirical analogues at the pilot, computed with the estimated scales $\wh D_S$.
Under the conditions of \Cref{thm:exact}, Lemmas~\ref{lem:B_perturb} and~\ref{lem:moment_perturb} give $\max_S(\|\wh g_S-g_S\|+\|\wh H_S-H_S\|)=O_p(e_m+\|\wh D-D\|)$.
By Step~2, $\lambda_{\min}(H_S)\ge h_0>0$ uniformly over the finite family, so $\lambda_{\min}(\wh H_S)\ge h_0/2$ with probability tending to one.
On this event, adding and subtracting $g_S^{\mathsf T}\wh H_S^{-1}g_S$ and using $\wh H_S^{-1}-H_S^{-1}=\wh H_S^{-1}(H_S-\wh H_S)H_S^{-1}$ gives
\begin{align*}
  &\abs{\wh g_S^{\mathsf T}\wh H_S^{-1}\wh g_S-g_S^{\mathsf T}H_S^{-1}g_S}\\
  &\quad\le\|\wh g_S-g_S\|\|\wh H_S^{-1}\|(\|\wh g_S\|+\|g_S\|) +\|g_S\|^2\|\wh H_S^{-1}\|\|H_S^{-1}\|\|\wh H_S-H_S\|.
\end{align*}
All norms on the right are bounded in probability, so the uniform value error is $O_p(e_m+\|\wh D-D\|)$, and the regret argument of \Cref{thm:exact} applies unchanged.
\end{proof}

\section{Estimated feature scales and output thresholds}
\label{supp:plugin}

This section extends the value-estimation results to feature maps whose scales or gate thresholds are estimated from training records.

\subsection{Feature scaling and the ridge level}\label{supp:scaling} This subsection supports the standardization convention of \Cref{sec:criterion} and its implementation in Sections~\ref{sec:emp_value} and~\ref{sec:honest}.
The formulas for the scales $D_{c,k}$, including the treatment of near-zero standard deviations, are given in \Cref{supp:sim_splitting}.
Fix a fold $k$ and a design $S$; throughout this subsection, $\Phi_{c,\theta}$ denotes a feature in its original units.
For configuration $c=(a,g_a)$ and coordinate $j\in\{1,\ldots,d_a\}$, let
\[
 \sigma_{c,j}^2=\Var\{\Phi_{c,\theta_0,j}(O)\},\qquad
 d_{c,j}=\begin{cases}\sigma_{c,j},&\sigma_{c,j}>0,\\1,&\sigma_{c,j}=0,\end{cases}
 \qquad D_c=\diag(d_{c,1},\ldots,d_{c,d_a}).
\]
For an ordering $S=(c_1,\ldots,c_s)$, set $D_S=\diag(D_{c_1},\ldots,D_{c_s})$.
Thus $D_S^{-1}\Phi_{S,\theta}$ is the standardized feature of \Cref{sec:criterion}; a degenerate coordinate is assigned the positive reference scale one.
The identities below also hold for any other fixed positive coordinate scales.
If the numerical convention replaces a small but nonzero standard deviation by a reference value, its population counterpart uses that same replacement, so $D_S$ is the probability limit of the scales actually used.
We first take $D_S$ fixed and then allow it to be estimated.

\par\addvspace{6pt}\noindent\textbf{Scaling as a diagonal penalty.}
The standardized feature is $D_S^{-1}\Phi_{S,\theta}$, so its cross-covariance with $\psi_0$ and its covariance are\[ C_SD_S^{-1} \qquad\text{and}\qquad D_S^{-1}\Sigma_{SS}D_S^{-1}.\]Substituting these into the oracle weight \eqref{eq:oracle_value} gives the standardized weight\[ (1+r)^{-1}C_SD_S^{-1}\bigl(D_S^{-1}\Sigma_{SS}D_S^{-1}+\rho I\bigr)^{-1} =(1+r)^{-1}C_S\bigl(\Sigma_{SS}+\rho D_S^2\bigr)^{-1}D_S.\]Applying this weight to $D_S^{-1}\Phi_{S,\theta}$ gives the control variate\[ (1+r)^{-1}C_S\bigl(\Sigma_{SS}+\rho D_S^2\bigr)^{-1}\Phi_{S,\theta},\]and the same substitution in \eqref{eq:oracle_value} gives the value\[ \tr\bigl\{W_0C_S(\Sigma_{SS}+\rho D_S^2)^{-1}C_S^{\mathsf T}\bigr\}.\]These are exactly the oracle weight and the value of the original features under the penalty matrix $P_S=D_S^2$ in \Cref{prop:supp_general_oracle}.
Standardizing the features and then using the ridge $\rho I$ is therefore the same as keeping the original features and using the diagonal penalty $\rho D_S^2$.

\par\addvspace{6pt}\noindent\textbf{Results with fixed scales.}
Since $D_S^2$ is positive definite, $\Sigma_{SS}+\rho D_S^2$ is positive definite.
Part~(a) of \Cref{prop:supp_general_oracle} then gives the oracle identity \eqref{eq:completed_quadratic} with $\Sigma_{SS}+\rho I$ replaced by $\Sigma_{SS}+\rho D_S^2$, and the safety bound $\Omega_S(\Lambda^P_S)\preceq\Var(\psi_0)$.
The penalty is block diagonal with one fixed block for each configuration, so part~(d) gives monotonicity of the value under set inclusion.
The arguments of \Cref{sec:theory} use the ridge only through bounds on $(\Sigma_{SS}+\rho I)^{-1}$ and its empirical analogue, and the same bounds hold with $\rho D_S^2$ in place of $\rho I$, with $\rho$ replaced by $\rho\,\lambda_{\min}(D_S^2)$.

\par\addvspace{6pt}\noindent\textbf{Estimated scales.}
In practice $D_S$ is replaced by its estimate $\wh D_S$.
When the scales are computed on the construction sample $\mathcal F_k$, they are fixed given $\mathcal F_k$, so the preceding results apply conditionally on $\mathcal F_k$, in the same way as for the selector candidates.
When the candidates are prespecified and the scales are computed on $\mathcal V_k$, the empirical penalty differs from its limit by $\rho\norm{\wh D_S^2-D_S^2}_{\rm op}$.
The proof of \Cref{thm:exact} uses the ridge only to bound $\|(\wh\Sigma_{SS,m}+\rho I)^{-1}\|_{\rm op}$ and $\|(\Sigma_{SS}+\rho I)^{-1}\|_{\rm op}$ and the difference of the two inverses.
Here the corresponding matrices are $\wh M_S=\wh\Sigma_{SS,m}+\rho\wh D_S^2$ and $M_S=\Sigma_{SS}+\rho D_S^2$, and\[ \|\wh M_S-M_S\|_{\rm op}\le\|\wh\Sigma_{SS,m}-\Sigma_{SS}\|_{\rm op}+\rho\|\wh D_S^2-D_S^2\|_{\rm op}=O_p(e_m+\|\wh D-D\|)\]uniformly over the finite family, with $e_m$ as in the proof of \Cref{thm:exact}.
Since $M_S$ is positive definite, Weyl's inequality gives $\|\wh M_S^{-1}\|_{\rm op}\le2\|M_S^{-1}\|_{\rm op}$ with probability tending to one, and the resolvent identity \eqref{eq:supp_resolvent} then gives $\|\wh M_S^{-1}-M_S^{-1}\|_{\rm op}=O_p(e_m+\|\wh D-D\|)$.
Inserting these bounds into the four-term decomposition in the proof of \Cref{thm:exact} adds a term of order $\norm{\wh D-D}$ to the uniform value error, so that\[ \Delta_m=O_p\bigl(\norm{\wt\theta_m-\theta_0}_2+m^{-1/2}+\norm{\wh D-D}\bigr),\]and the regret bound of \Cref{thm:exact} holds at this rate.
For a fixed finite library with nondegenerate population scales, the fourth-moment and local Lipschitz conditions give
\[
 \|\wh D-D\|=O_p\{\|\wt\theta_m-\theta_0\|_2+m^{-1/2}\},
\]
so estimating the scales does not change this combined pilot-and-valuation rate.
The scale estimates are root-$m$ consistent when the features do not depend on $\theta$, or when the pilot itself has a root-$m$ rate.
For the numerical replacement convention, the limiting nonzero standard deviations must stay away from the discontinuity at $10^{-8}$; a zero-variance coordinate is assigned the reference scale one with probability tending to one.
The scales are computed from training records only, so they are $\mathscr F_{-k}$-measurable and the centering property \eqref{eq:conditional_centering} holds.

\par\addvspace{6pt}\noindent\textbf{How much value the ridge removes.}
After standardization, $\Sigma_{SS}$ is approximately the correlation matrix of the selected features.
Suppose $\Sigma_{SS}$ is nonsingular, with smallest eigenvalue $\lambda_{\min}>0$.
Then $I\preceq\lambda_{\min}^{-1}\Sigma_{SS}$, so\[ \Sigma_{SS}+\rho I\preceq\Bigl(1+\frac{\rho}{\lambda_{\min}}\Bigr)\Sigma_{SS}, \qquad\text{hence}\qquad (\Sigma_{SS}+\rho I)^{-1}\succeq\frac{\lambda_{\min}}{\lambda_{\min}+\rho}\,\Sigma_{SS}^{-1}.\]Multiplying by $C_S$ on the left and $C_S^{\mathsf T}$ on the right and taking the $W_0$-weighted trace gives\[ V_{\rho,W}(S)\ge\frac{\lambda_{\min}}{\lambda_{\min}+\rho}\,V_{0,W}(S),\]where $V_{0,W}$ is the unpenalized value.
For uncorrelated standardized features, $\lambda_{\min}\approx1$, and the ridge removes about $\rho/(1+\rho)$ of the unpenalized value, which is under 5\% for $\rho=0.05$.
It removes more only when the selected features are nearly collinear, that is, when $\lambda_{\min}$ is small.
These are the directions in which an unpenalized weight would be unstable, and stabilizing them is the purpose of the ridge.

\subsection{Selector thresholds estimated from action outputs}
\label{supp:quantile_gates}

In the COCO study, the thresholds $\wh t_{a,k,q}$ are empirical quantiles of the predicted count $H_a\ge0$ over the labeled training complement, which also supplies the valuation moments.
They use no responses.
They are, however, computed from the valuation records, so the results for a fixed candidate library do not apply directly.
The capped features allow a direct plug-in argument.
For $t>0$, write $\Phi_t=\min\{H_a,t\}$.
Hence, for all $t,t'>0$,
\[
 \abs{\Phi_t-\Phi_{t'}}\le\abs{t-t'},
 \qquad
 \abs{\Phi_t^2-\Phi_{t'}^2}\le\abs{t-t'}(t+t').
\]
Let $t^\circ_{a,q}$ be the population $q$-quantile of $H_a$.
Assume that each $t^\circ_{a,q}$ exceeds $10^{-8}$ and that the limiting feature scales are separated from the numerical scale floor.
The empirical cross-covariances and covariances at $\wh t_{a,k,q}$ then differ from those at $t^\circ_{a,q}$ by at most $\abs{\wh t_{a,k,q}-t^\circ_{a,q}}$ times sample averages whose expectations are finite under the moment conditions of \Cref{cond:feature}.
The moments at the fixed thresholds satisfy the results for a fixed library, so quantile substitution adds an error of order $\max_{a,q}\abs{\wh t_{a,k,q}-t^\circ_{a,q}}$ to the uniform value error.
Because $H_a$ is a count, its distribution function $F_a$ is a step function.
If $F_a(t^\circ_{a,q}-)<q<F_a(t^\circ_{a,q})$, the two order statistics that define the empirical quantile both equal $t^\circ_{a,q}$ with probability tending to one, so $\wh t_{a,k,q}=t^\circ_{a,q}$ with probability tending to one and the substitution error vanishes.
In the COCO pool this condition holds for all four detectors at both levels.
Because each $t^\circ_{a,q}$ exceeds $10^{-8}$, the rule that replaces a threshold below $10^{-8}$ by the constant gate is inactive with probability tending to one.
These are sufficient conditions for the plug-in argument.
The thresholds and feature scales are frozen before evaluation on the held-out folds, so the centering property \eqref{eq:conditional_centering} holds.

\section{Selector-class reduction}\label{supp:selector}
This section imposes the smoothness and moment parts of Condition~\ref{cond:feature} uniformly over the original selector classes, without its cardinality restriction.
Each fixed approximation radius gives a finite library; if the radius shrinks with sample size, the high-probability complexity bounds must be applied to the resulting growing library.

This section treats selector classes that are not finite.
For an action $a$, define the feature metric
\begin{equation}
 \mathfrak{d}_a(g,g')=
 \left[\E\left\{
 \sup_{\theta\in\calN}
 \left(\norm{\Phi_{(a,g),\theta}-\Phi_{(a,g'),\theta}}_2
 +\norm{\dot\Phi_{(a,g),\theta}-\dot\Phi_{(a,g'),\theta}}_{\rm F}\right)^4
 \right\}\right]^{1/4}.
 \label{eq:selector_metric}
\end{equation}

\begin{proposition}[Selector-class reduction]
\label{prop:selector_reduction}
Suppose each prespecified selector class $\mathcal G_a$ is totally bounded by $\mathfrak d_a$ and the fourth-moment envelopes in \Cref{cond:feature} hold uniformly over the class.
For any $\epsilon>0$, choose a finite $\epsilon$-net $\mathcal G_{a,\epsilon}^{\rm fin}\subset\mathcal G_a$ for each action, and let $V^{\star,\rm class}_{\rho,W}(B)$ and $V^{\star,\epsilon}_{\rho,W}(B)$ be the supremal values over the original classes and their finite nets, respectively.
Then
\begin{equation}
  0\le V^{\star,\rm class}_{\rho,W}(B)-V^{\star,\epsilon}_{\rho,W}(B)
  \le \mathfrak C_{\rho,W,B}\epsilon.
  \label{eq:class_approx}
\end{equation}
Consequently, exact empirical optimization over the net has class-level regret at most
\[
  \mathfrak C_{\rho,W,B}\epsilon+2\Delta_m.
\]
\end{proposition}

\begin{remark}
The metric $\mathfrak d_a$ enters this guarantee through both the approximation radius $\epsilon$ and the size of the corresponding nets.
Let $N_B(\epsilon)$ be the number of feasible designs formed from the chosen $\epsilon$-nets.
Under the conditions of \eqref{eq:supp_explicit_rate}, the class-level regret is, with probability at least $1-2\delta$, bounded by
\[
 \mathfrak C_{\rho,W,B}\epsilon+2\mathfrak K_{\rho,W,B}\left[a_m(\delta)+\sqrt{\frac{\log\{8N_B(\epsilon)(1+p^2+pd_B+d_B^2)/\delta\}}{m}}\right].
\]
Thus a finer net reduces approximation error but may increase estimation error by enlarging the collection of feasible designs.
For threshold selectors $g_t(z)=\ind\{z\ge t\}$, the indicator is not pointwise Lipschitz in $t$.
Nevertheless, \Cref{ex:supp_threshold_net} below shows that a compact threshold range admits a finite $\epsilon$-net when the selector covariate places little probability near any threshold.
The class-level guarantee applies when such a net is prespecified.
If the candidates are instead learned from labeled data independent of the valuation sample, \Cref{thm:exact} applies conditionally on the construction sample, with population moments taken for the realized features on a fresh observation.
Conditional Chebyshev and Markov bounds give the same rate when the pilot is consistent, because the realized library has at most $M_0$ configurations and the conditional fourth moments of the envelopes are bounded in probability.
The benchmark is then the best design in the realized finite candidate collection.
Comparison with the best selector in the original class $\mathcal G_a$ additionally requires an approximation guarantee for the candidate-generation procedure.
\end{remark}

\begin{proof}[Proof of \Cref{prop:selector_reduction}]
Since $\mathcal{G}_a$ is totally bounded, for every $\epsilon>0$, there is a finite subset \(\mathcal G_a^\epsilon\subseteq\mathcal G_a\) such that, for every \(g_a\in\mathcal G_a\), some \(g_a^\epsilon\in\mathcal G_a^\epsilon\) satisfies
\begin{align*}
    \mathfrak d_a(g_a,g_a^\epsilon)\le\epsilon.
\end{align*}
By the definition of \(\mathfrak d_a\),
\begin{align*}
    \left\|\sup_{\theta\in\mathcal N}\left\{\|\Phi_{(a,g_a),\theta}-\Phi_{(a,g_a^\epsilon),\theta}\|_2+\|\dot\Phi_{(a,g_a),\theta}-\dot\Phi_{(a,g_a^\epsilon),\theta}\|_{\rm F}\right\}\right\|_{L_4}\le\epsilon.
\end{align*}
Let \(S\) be any feasible design from the original selector classes.
Replace each configuration \((a,g_a)\in S\) by \((a,g_a^\epsilon),\) where \(g_a^\epsilon\) is a corresponding net point.
Denote the resulting design by \(S^\epsilon\).
The replacement preserves the underlying actions, and hence feasibility.
Let $q_B=\lfloor B/\kappa_{\min}\rfloor$.
Every selected configuration costs at least \(\kappa_{\min}\), so
\begin{align*}
    |S|\kappa_{\min}\le\sum_{c\in S}\kappa_c\le B.
\end{align*}
Therefore,
\begin{align*}
    |S|\le q_B:= \left\lfloor\frac{B}{\kappa_{\min}}\right\rfloor.
\end{align*}
Minkowski's inequality gives
\begin{equation}
 \left\|\sup_{\theta\in\calN}
 \{\norm{\Phi_{S,\theta}-\Phi_{S^\epsilon,\theta}}_2
 +\norm{\dot\Phi_{S,\theta}-\dot\Phi_{S^\epsilon,\theta}}_{\rm F}\}\right\|_{L_4}
 \le q_B\epsilon.
 \label{eq:supp_stack_approx}
\end{equation}
At $\theta_0$, set
\begin{align*}
    \Phi=\Phi_{S,0},\quad\Phi'=\Phi_{S^\epsilon,0},\quad D=\Phi-\Phi'.
\end{align*}
Since an \(L_4\) norm dominates an \(L_2\) norm, we have
\begin{align*}
    \|D\|_{L_2}\le\|D\|_{L_4}\le q_B\epsilon.
\end{align*}

Recall the two cross-covariances are
\begin{align*}
    C_S=\operatorname{Cov}(\psi_0,\Phi),\quad C_{S^\epsilon}=\operatorname{Cov}(\psi_0,\Phi').
\end{align*}
 By linearity of covariance, $C_S-C_{S^\epsilon}=\Cov(\psi_0,D)$.
 Applying the Cauchy--Schwarz inequality gives
\begin{equation}
 \norm{C_S-C_{S^\epsilon}}_{\rm F}
 \le \norm{\psi_0-\mathbb{E}\psi_0}_{L_2}
      \norm{D-\mathbb{E}D}_{L_2}
 \le 2\norm{\psi_0}_{L_2}q_B\epsilon.
 \label{eq:supp_selector_crosscov}
\end{equation}
Here and below the matrix Cauchy--Schwarz inequality follows coordinatewise, with fixed-dimensional norm factors absorbed into the constants.
Likewise, using $\Cov(\Phi)-\Cov(\Phi')=\Cov(D,\Phi)+\Cov(\Phi',D)$,
\begin{align}
 \norm{\Sigma_{SS}-\Sigma_{S^\epsilon S^\epsilon}}_{\rm F}
 &\le \norm{D-\mathbb{E}D}_{L_2}
 \{\norm{\Phi-\mathbb{E}\Phi}_{L_2}
   +\norm{\Phi'-\mathbb{E}\Phi'}_{L_2}\}\notag\\
 &\le \mathfrak C_B\epsilon.
 \label{eq:supp_selector_cov}
\end{align}
The constant is uniform because $q_B$ is fixed and the class has a common fourth-moment envelope.

Next, consider the perturbation of the ridge inverse.
Write $\mathcal R=(\Sigma_{SS}+\rho I)^{-1}$ and $\mathcal R'=(\Sigma_{S^\epsilon S^\epsilon}+\rho I)^{-1}$.
Because \(\Sigma_{SS},\Sigma_{S^{\epsilon}S^{\epsilon}}\succeq0\),
\begin{align*}
    \|\mathcal R\|_{\mathrm{op}}\vee\|\mathcal R'\|_{\mathrm{op}}\le\rho^{-1}.
\end{align*}
The resolvent identity gives
\begin{align*}
    \mathcal R-\mathcal R'=\mathcal R(\Sigma_{S^{\epsilon}S^{\epsilon}}-\Sigma_{SS})\mathcal R'.
\end{align*}
Therefore, we have
\begin{align*}
\|\mathcal R-\mathcal R'\|_{\mathrm{op}}\le
\|\mathcal R\|_{\mathrm{op}}
\|\Sigma_{SS}-\Sigma_{S^{\epsilon}S^{\epsilon}}\|_{\mathrm{op}}
\|\mathcal R'\|_{\mathrm{op}}\le
\rho^{-2}
\|\Sigma_{SS}-\Sigma_{S^{\epsilon}S^{\epsilon}}\|_{\mathrm{op}}\le \mathfrak C_B\rho^{-2}\epsilon.
\end{align*}
In addition, using the decomposition
\begin{align*}
 C_{S}\mathcal R C_{S}^{\top}-C_{S^{\epsilon}}\mathcal R'C_{S^{\epsilon}}^{\top}
 ={}&(C_S-C_{S^{\epsilon}})\mathcal RC_S^{\top}
   +C_{S^{\epsilon}}(\mathcal R-\mathcal R')C_S^{\top}
   +C_{S^{\epsilon}}\mathcal R'(C_S-C_{S^{\epsilon}})^{\top}.
\end{align*}
Using the fact that both cross-covariances are uniformly bounded, both inverse norms are at most $\rho^{-1}$, and \eqref{eq:supp_resolvent_bound} together with the bounds of $\|\mathcal R-\mathcal R'\|_{\rm op}$, we obtain
\begin{align*}
    \|C_{S}\mathcal RC_{S}^{\top}-C_{S^{\epsilon}}\mathcal R'C_{S^{\epsilon}}^{\top}\|
\le \mathfrak C_{\rho,B}\epsilon.
\end{align*}
Finally, recall that
\begin{align*}
    V_{\rho,W}(S)=\operatorname{tr}\{W_0C_S\mathcal RC_S^{\top}\}.
\end{align*}
The above discussion implies that
\begin{equation}
 \sup_S\abs{V_{\rho,W}(S)-V_{\rho,W}(S^\epsilon)}
 \le\mathfrak C_{\rho,W,B}\epsilon.
 \label{eq:supp_selector_value}
\end{equation}

Let \(V_{\rho,W}^{\star,\mathrm{class}}(B)\) be the supremum over the original selector classes and let \(V_{\rho,W}^{\star,\epsilon}(B)\) be the maximum over the finite nets.
Because every net is a subset of its original class,
\begin{align*}
    V_{\rho,W}^{\star,\epsilon}(B)\le V_{\rho,W}^{\star,\mathrm{class}}(B).
\end{align*}
This proves the lower bound
\begin{align*}
    0\le V_{\rho,W}^{\star,\mathrm{class}}(B)-V_{\rho,W}^{\star,\epsilon}(B).
\end{align*}
For the reverse direction, choose a feasible class design \(S_\eta\) with $\eta>0$ such that
\begin{align*}
    V_{\rho,W}(S_\eta)\ge V_{\rho,W}^{\star,\mathrm{class}}(B)-\eta.
\end{align*}
Its net approximation \(S_\eta^\epsilon\) satisfies
\begin{align*}
    V_{\rho,W}(S_\eta^\epsilon)\ge V_{\rho,W}(S_\eta)-\mathfrak C_{\rho,W,B}\epsilon.
\end{align*}
Since \(S_\eta^\epsilon\) is feasible for the net problem,
\begin{align*}
V_{\rho,W}^{\star,\epsilon}(B)\ge V_{\rho,W}(S_\eta^\epsilon)\ge
V_{\rho,W}^{\star,\mathrm{class}}(B)
-\eta-\mathfrak C_{\rho,W,B}\epsilon.
\end{align*}
Letting \(\eta\downarrow0\) gives
\begin{align*}
    V_{\rho,W}^{\star,\mathrm{class}}(B)-V_{\rho,W}^{\star,\epsilon}(B)\le \mathfrak C_{\rho,W,B}\epsilon.
\end{align*}
This proves \eqref{eq:class_approx}.

Finally, let \(S^{\star,\epsilon}\) maximize the population value over the finite net, and let \(\widehat S_{B,m}^{\mathrm{ex}}\) maximize the empirical value over that net.
On $\{\Delta_m\le\varepsilon_m\}$, \Cref{thm:exact} gives
\begin{align*}
    V_{\rho,W}(\widehat S_{B,m}^{\mathrm{ex}})\ge V_{\rho,W}(S^{\star,\epsilon})-2\varepsilon_m.
\end{align*}
The net approximation result gives
\begin{align*}
V_{\rho,W}(S^{\star,\epsilon})\ge V_{\rho,W}^{\star,\mathrm{class}}(B)-\mathfrak C_{\rho,W,B}\epsilon.
\end{align*}
Combining them together gives
\begin{align*}
     V_{\rho,W}(\wh S^{\rm ex}_{B,m})
 \ge V_{\rho,W}(S^{\star,\epsilon})-2\varepsilon_m
 \ge V^{\star,\rm class}_{\rho,W}(B)
      -\mathfrak C_{\rho,W,B}\epsilon-2\varepsilon_m.
\end{align*}
Thus, the class-level regret is at most $\mathfrak C_{\rho,W,B}\epsilon+2\Delta_m.$ The first term measures how finely the infinite selector classes are discretized, while the second measures how accurately the values of the resulting finite candidates are estimated.
\end{proof}

\begin{example}[Threshold selectors]
\label{ex:supp_threshold_net}
Suppose $g_t(z)=\ind\{z\ge t\}$ for $t$ in a compact interval and the scalar $Z$ has a density bounded by $M_Z$.
If the relevant feature block and its $\theta$-derivative have bounded $L_8$ envelopes, with the former denoted by $M_\Phi$, then H\"older's inequality gives
\[
 \norm{(g_t-g_{t'})\Phi}_{L_4}
 \le \norm{\Phi}_{L_8}\Pbb\{Z\in[t\wedge t',t\vee t']\}^{1/8}
 \le M_\Phi(M_Z|t-t'|)^{1/8}.
\]
A finite grid in $t$ is therefore a finite net under \eqref{eq:selector_metric}.
This verifies total boundedness without requiring a pointwise Lipschitz bound for the indicator.
\end{example}

If a sequence of finer nets with $\epsilon=\epsilon_m\downarrow0$ is used, the value-estimation term must be evaluated with the corresponding library size $N_B(\epsilon_m)$.
Thus a class-level consistency statement requires both $\mathfrak C_{\rho,W,B}\epsilon_m\to0$ and the right-hand side of \eqref{eq:supp_explicit_rate}, with $N_B=N_B(\epsilon_m)$, to tend to zero.
This is the usual approximation--estimation tradeoff; total boundedness alone does not select its optimal resolution.

\section{Fixed-pool inference}\label{supp:finite_pool_theory}
This section proves \Cref{cor:finite_pool}.
Three aspects distinguish the fixed-pool design from the setting of \Cref{sec:theory}.
First, the target is the pool parameter $\theta_M$, not the population parameter.
Second, the samples are drawn without replacement, so they are not independent.
Third, the labeled fraction $n/M$ need not vanish, which introduces the extra finite-population term $-fV_\psi$ in the limiting covariance.
The proof follows the steps of \Cref{thm:crossfit}, replacing each independence argument by its simple-random-sampling counterpart.

\par\addvspace{6pt}\noindent\textbf{Setting.} Let $\mathcal P_M=\{o_i=(x_i,y_i,H_i)\}_{i=1}^M$ be a fixed pool whose action outputs $H_i$ have been computed once and cached.
For a function $g$ of a record, write $P_Mg=M^{-1}\sum_{i=1}^Mg(o_i)$ for its pool average and $V_M(g)=P_M\{(g-P_Mg)(g-P_Mg)^{\mathsf T}\}$ for its pool covariance.
The labeled set $\mathcal L$ is a simple random sample of size $n$ from $\mathcal P_M$, and the unlabeled set $\mathcal U$ is a simple random sample of size $N$ from $\mathcal P_M\setminus\mathcal L$; both are partitioned uniformly at random into $K$ balanced folds, where $K$ is fixed as $M\to\infty$.
As $M\to\infty$, $n/N\to r<\infty$ and $n/M\to f\in[0,1)$.

\par\addvspace{6pt}\noindent\textbf{Conditions.} We assume the following pool versions of Conditions~\ref{cond:score}, \ref{cond:feature}, and~\ref{cond:design}.
\begin{enumerate}[label=(FP\arabic*),ref=(FP\arabic*)]
\item\label{cond:fp_moments} \emph{Moments.}
The envelopes of Conditions~\ref{cond:score} and~\ref{cond:feature}, and those of $h^\circ_\theta$ and $\dot h^\circ_\theta$, satisfy $\sup_MP_M(F^4)<\infty$ and $\max_{i\le M}F(o_i)^2/n\to0$.
\item\label{cond:fp_identification} \emph{Identification and limits.}
There are fixed neighborhoods $\calN\supseteq\calN_0$ and a compact convex $\mathcal K_0\subset\calN_0$, on which \ref{cond:fp_moments} and \ref{cond:fp_stabilization} are imposed, that contain a common ball around $\theta_M$ for all large $M$, and $\wh\theta_{\rm cf}$ is a root of $\wh\Psi_{\rm cf}$ in $\mathcal K_0$ with probability tending to one.
The pool parameter $\theta_M$ is the unique zero of $\Psi_M(\theta)=P_M\psi_\theta$ in $\calN$, and for every $\epsilon>0$, $\liminf_M\inf\{\norm{\Psi_M(\theta)}:\theta\in\mathcal K_0,\ \norm{\theta-\theta_M}\ge\epsilon\}>0$.
Moreover, $A_M=P_M\dot\psi_{\theta_M}\to A$ with $A$ nonsingular, and $V_M(\psi_{\theta_M}-h^\circ_{\theta_M})$, $V_M(h^\circ_{\theta_M})$, and $V_M(\psi_{\theta_M})$ converge to $V_{\psi-h^\circ}$, $V_{h^\circ}$, and $V_\psi$.
\item\label{cond:fp_stabilization} \emph{Stabilization.}
With $d_{k,\theta}=\wh h_{k,\theta}-h^\circ_\theta$,
\[
\max_kP_M\sup_{\theta\in\calN_0}\{\norm{d_{k,\theta}}^2+\norm{\dot d_{k,\theta}}_{\rm F}^2\}\pto0,
\]
and
\[
\max_kP_M\sup_{\theta\in\calN_0}\{\norm{\wh h_{k,\theta}}^4+\norm{\dot{\wh h}_{k,\theta}}_{\rm F}^4\}=O_p(1).
\]
\end{enumerate}
\ref{cond:fp_moments} supplies the moments for laws of large numbers and the Lindeberg-type condition $\max_iF(o_i)^2/n\to0$ for the finite-population central limit theorem.
\ref{cond:fp_identification} is the pool analogue of local identification and of the existence of limiting covariances.
\ref{cond:fp_stabilization} is \Cref{cond:design} with expectations replaced by pool averages.

The conditions are stated for a fixed pool because the target is $\theta_M$.
When the pool is itself an independent sample of size $M$ from a law satisfying the conditions of \Cref{sec:theory} and $f>0$, \ref{cond:fp_moments} and \ref{cond:fp_identification} hold with probability tending to one.
For a prespecified finite candidate collection under the separation conditions of \Cref{sec:inference}, \ref{cond:fp_stabilization} also holds, because on the event that every fold recovers the population design, $\sup_\theta\|d_{k,\theta}\|\le\|\wh\Lambda_k-\Lambda^\circ\|_{\rm op}F_\Phi$.
With label-trained candidates, \ref{cond:fp_stabilization} must be assumed, since the pool average includes the records on which the candidates were fitted.

\begin{corollary}[Inference for a fixed pool]
\label{cor:finite_pool}
Consider a fixed pool of $M$ samples $(x_i,y_i)$, $i=1,\ldots,M$, together with their action outputs $H_i=(H_{a,i}:a\in\mathcal A)$, which have been computed once and cached.
The target is the pool parameter $\theta_M$, the root in $\mathcal N$ of the pool estimating equation $M^{-1}\sum_{i=1}^M\psi_\theta(x_i,y_i)=0$.
Let the labeled and unlabeled samples be disjoint simple random samples without replacement of sizes $n$ and $N$, with $n/N\to r$ and $n/M\to f\in[0,1)$.
Suppose the number of folds $K$ is fixed.
Under Conditions~\ref{cond:fp_moments}--\ref{cond:fp_stabilization} above, with limiting control variate $h^\circ$, the root $\wh\theta_{\rm cf}$ of \Cref{alg:crossfit} satisfies
\[
 \sqrt n(\wh\theta_{\rm cf}-\theta_M)\dto N\{0,A^{-1}\Omega_fA^{-\mathsf T}\},
 \qquad
 \Omega_f=V_{\psi-h^\circ}+rV_{h^\circ}-fV_\psi,
\]
where $A$ is the limiting pool Jacobian and $V_g$ is the limiting pool covariance of $g$ at $\theta_M$.
Moreover,
\[
 \wh A_{\rm cf}^{-1}\{\wh\Omega_{\rm cf}-(n/M)\wh S_\psi\}\wh A_{\rm cf}^{-\mathsf T}\pto A^{-1}\Omega_fA^{-\mathsf T},
\]
where $\wh\Omega_{\rm cf}$ and $\wh A_{\rm cf}$ are as in \eqref{eq:sandwich} and $\wh S_\psi$ is the labeled sample covariance of $\psi_{\wh\theta_{\rm cf}}$.
\end{corollary}

For the pool mean, $\wh S_\psi=s_Y^2$ and $\wh A_{\rm cf}=-1$, so the correction to the variance of the estimator is the subtraction of $s_Y^2/M$.
The case $f=0$ recovers \Cref{thm:crossfit}.
Because $fV_\psi\succeq0$, the uncorrected sandwich \eqref{eq:sandwich} is asymptotically conservative for $\theta_M$.

\begin{lemma}[Finite-population Lipschitz equicontinuity]
\label{lem:supp_fp_lipschitz}
Let $M\ge2$, let $\mathcal K\subset\mathbb R^p$ be compact, and let $g_\theta(i)\in\mathbb R^p$, $i=1,\ldots,M$, satisfy
\[
 \|g_\theta(i)-g_{\theta'}(i)\|_2
 \le L_i\|\theta-\theta'\|_2,\qquad \theta,\theta'\in\mathcal K.
\]
Write $P_Mv=M^{-1}\sum_{i=1}^Mv(i)$.
If $S$ is a simple random sample of size $1\le q\le M$, $\theta_*\in\mathcal K$, and $\delta>0$, then
\begin{equation}
 \mathbb E\sup_{\substack{\theta\in\mathcal K\\
                         \|\theta-\theta_*\|_2\le\delta}}
 \sqrt q\,\|(P_S-P_M)(g_\theta-g_{\theta_*})\|_2
 \le C_p\delta(P_ML^2)^{1/2}.
 \label{eq:supp_fp_lipschitz}
\end{equation}
Here $C_p$ depends only on $p$, not on $M,q,\theta_*,\delta$, or the array.
For any fixed vector array $v$, with $V_M(v)$ defined using divisor $M$,
\begin{equation}
 \operatorname{Cov}(P_Sv)
 =\frac{M-q}{q(M-1)}V_M(v)
 =\frac{M}{M-1}\frac{1-q/M}{q}V_M(v)
 \preceq\frac2q V_M(v).
 \label{eq:supp_fp_mean_cov}
\end{equation}
\end{lemma}
\begin{proof}
The covariance identity follows by expanding the covariance using inclusion indicators: $\mathbb E1\{i\in S\}=q/M$ and $\mathbb E1\{i,j\in S\}=q(q-1)/\{M(M-1)\}$ for $i\ne j$.
We prove the maximal inequality without an independence approximation.
Put $f_\theta=g_\theta-g_{\theta_*}$ and $\mathcal T=\mathcal K\cap\overline B(\theta_*,\delta)$.

First suppose $q\le M/2$.
Given $S$, draw a simple random sample $T$ of size $q$ from its complement.
Since $\mathbb E(P_Tf_\theta\mid S)=P_{S^c}f_\theta$ and $P_S-P_M=(M-q)(P_S-P_{S^c})/M$, conditional Jensen's inequality gives
\[
 \mathbb E\sup_{\theta\in\mathcal T}
       \sqrt q\,\|(P_S-P_M)f_\theta\|_2
 \le\frac{M-q}{M}\,
       \mathbb E\sup_{\theta\in\mathcal T}
       \sqrt q\,\|(P_S-P_T)f_\theta\|_2.
\]
A uniform ordered list of $2q$ distinct pool indices, paired as $(i_j,i'_j)$, $j=1,\ldots,q$, produces the law of this disjoint pair $(S,T)$.
Swapping the two indices of each pair independently does not change this law.
Thus the last expectation is the expectation, also over independent signs $\varepsilon_j\in\{-1,1\}$, of $\sup_\theta\|Z_\theta\|_2$, where
\[
 Z_\theta=q^{-1/2}\sum_{j=1}^q\varepsilon_j
                 \{f_\theta(i_j)-f_\theta(i'_j)\},\qquad Z_{\theta_*}=0.
\]
Condition on the paired indices and set $D^2=q^{-1}\sum_{j=1}^q(L_{i_j}+L_{i'_j})^2$.
For every coordinate $\ell$,
\[
 \mathbb E_\varepsilon
 e^{t(Z_{\theta,\ell}-Z_{\theta',\ell})}
 \le \exp\{t^2D^2\|\theta-\theta'\|_2^2/2\}.
\]
Indeed this follows by multiplying $\cosh(ta_j)\le e^{t^2a_j^2/2}$ and using the Lipschitz bound.
For completeness, if $m$ variables satisfy this bound with variance proxy at most $\sigma^2$, then Jensen's inequality and a sum of their positive and negative exponential moments give
\[
 \mathbb E\max_{a\le m}|X_a|
 \le\inf_{t>0}\left\{\frac{\log(2m)}t+\frac{t\sigma^2}2\right\}
 =\sigma\sqrt{2\log(2m)}.
\]

For each $j\ge1$, partition the cube $\theta_*+[-\delta,\delta]^p$ into dyadic cubes of side $2\delta\,2^{-j}$.
Choose one point of $\mathcal T$ in every nonempty cube and call the resulting set $T_j$.
Then $|T_j|\le C_p2^{jp}$, and there is a map $\pi_j:\mathcal T\to T_j$ with $\|\pi_j\theta-\theta\|_2\le C_p\delta2^{-j}$.
Put $\pi_0\theta=\theta_*$.
The pairs $(\pi_j\theta,\pi_{j-1}\theta)$ number at most $C_p2^{2jp}$, and their distances are at most $C_p\delta2^{-j}$ (with a larger fixed constant also covering $j=1$).
The preceding maximal bound therefore gives, for each coordinate,
\[
 \mathbb E_\varepsilon\sup_{\theta\in\mathcal T}|Z_{\theta,\ell}|
 \le C_p D\delta\sum_{j=1}^\infty2^{-j}\sqrt{j+1}
 \le C_pD\delta.
\]
To justify the telescoping limit, for each fixed set of paired indices and signs the process is Lipschitz with finite constant $q^{-1/2}\sum_j(L_{i_j}+L_{i'_j})$; hence its residual at $\pi_j\theta$ converges uniformly to zero.
Summing over the $p$ coordinates bounds $\mathbb E_\varepsilon\sup_\theta\|Z_\theta\|_2$ by $C_pD\delta$.
Finally, each paired index is marginally uniform, so
\[
 \mathbb ED\le(\mathbb ED^2)^{1/2}
 \le\left\{\frac2q\mathbb E\sum_{j=1}^q
                       (L_{i_j}^2+L_{i'_j}^2)\right\}^{1/2}
 =2(P_ML^2)^{1/2}.
\]
This proves the claim for $q\le M/2$.

If $M/2<q<M$, the complement has size $m=M-q<M/2$ and
\[
 \sqrt q(P_S-P_M)=-\sqrt{m/q}\,\sqrt m(P_{S^c}-P_M).
\]
Apply the proved bound with sample size $m$ and use $\sqrt{m/q}\le1$.
For $q=M$ the process vanishes identically.
This proves \eqref{eq:supp_fp_lipschitz} for every sample size.
\end{proof}

\begin{proof}[Proof of \Cref{cor:finite_pool}]
\emph{Step 1: sampling structure.}
Let $\mathcal L_{-k}=\mathcal L\setminus I_k$, and let $\mathscr F_{-k}$ be generated by $\mathcal L_{-k}$, its cached outputs, and the auxiliary randomization.
Simple random sampling and the random fold partition are exchangeable, therefore conditional on $\mathscr F_{-k}$, the pair $(I_k,J_k)$ consists of disjoint simple random samples of sizes $n_k=n/K$ and $N_k=N/K$ from the remaining samples $\mathcal R_k=\mathcal P_M\setminus\mathcal L_{-k}$ with size at least $M-n$.
Both blocks are drawn from the same set, so $\E\{(\mathbb P_{J_k}-\mathbb P_{I_k})d\mid\mathscr F_{-k}\}=0$ for every $\mathscr F_{-k}$-measurable function $d$.
This is the fixed-pool form of the conditional centering \eqref{eq:conditional_centering}.
Unlike the superpopulation case, however, $\mathbb P_{I_k}\psi_{\theta_M}$ is not conditionally centered, because $\mathcal R_k$ excludes the samples in $\mathcal L_{-k}$.
The main term is therefore handled unconditionally in Step~3.

\emph{Step 2: replacing fitted control variates by their limits.}
For an $\mathscr F_{-k}$-measurable $d$, the variance of a simple-random-sample mean is at most the population variance divided by the sample size, and the population variance over $\mathcal R_k$ is at most $2\abs{\mathcal R_k}^{-1}\sum_{i\in\mathcal R_k}\norm{d(o_i)}^2$.
Together with $\abs{\mathcal R_k}\ge M(1-f_M)$, where $f_M=n/M$, this gives
\[ \E\{\norm{(\mathbb P_{J_k}-\mathbb P_{I_k})d}^2\mid\mathscr F_{-k}\} \le2\Bigl(\frac1{n_k}+\frac1{N_k}\Bigr)\frac{2}{\abs{\mathcal R_k}}\sum_{i\in\mathcal R_k}\norm{d(o_i)}^2 \le\frac{4K(1+r_n)}{n(1-f_M)}P_M\norm{d}^2.\]
With $d=d_{k,\theta_M}$, \ref{cond:fp_stabilization} and the conditional Markov inequality give $\sqrt n(\mathbb P_{J_k}-\mathbb P_{I_k})d_{k,\theta_M}\pto0$.
Writing $R_n(\theta)=\wh\Psi_{\rm cf}(\theta)-\wh\Psi^\circ(\theta)$, where $\wh\Psi^\circ$ uses the fixed limit $h^\circ$, the same conditional envelope bound gives
\[
 \sup_{\theta\in\mathcal K_0}\|R_n(\theta)\|_2=o_p(1),\qquad
 \sup_{\theta\in\mathcal K_0}\|\dot R_n(\theta)\|_{\rm F}=o_p(1),
 \qquad \sqrt nR_n(\theta_M)=o_p(1).
\]
The uniform law and local increment bound for the fixed-limit score are established in Step~4.

\emph{Step 3: finite-population central limit theorem.}
Let $a=\psi_{\theta_M}-h^\circ_{\theta_M}$ and $b=h^\circ_{\theta_M}$.
Since $P_M\psi_{\theta_M}=0$,
\[ \wh\Psi^\circ(\theta_M)=\bar a_{\mathcal L}+\bar b_{\mathcal U}-P_M(a+b),\]
where bars denote sample means.
For fixed $t\in\R^p$, $t^{\mathsf T}(\bar a_{\mathcal L}+\bar b_{\mathcal U})$ is a linear statistic of the random partition of $\mathcal P_M$ into $\mathcal L$, $\mathcal U$, and the remaining records.
As computed in \Cref{supp:finite_pool}, its variance is
\[ \frac{t^{\mathsf T}S_at}{n}+\frac{t^{\mathsf T}S_bt}{N}-\frac{t^{\mathsf T}S_{a+b}t}{M},\]
where $S$ denotes a pool covariance with divisor $M-1$.
The last term is the finite-population correction.
By \ref{cond:fp_identification}, $n$ times this variance tends to $t^{\mathsf T}\{V_{\psi-h^\circ}+rV_{h^\circ}-fV_\psi\}t=t^{\mathsf T}\Omega_ft$, using $a+b=\psi_{\theta_M}$.
By \ref{cond:fp_moments}, the maximal squared deviations of $t^{\mathsf T}a$ and $t^{\mathsf T}b$ over the pool are $o(n)$.
The finite-population central limit theorem for completely randomized partitions \citep{li2017finite} and the Cram\'er--Wold device then give $\sqrt n\,\wh\Psi^\circ(\theta_M)\dto N(0,\Omega_f)$.
If $t^{\mathsf T}\Omega_ft=0$, Chebyshev's inequality gives the degenerate limit directly.

\emph{Step 4: consistency and linearization of the root.}
Throughout, $K$ is fixed.
Write
\[
 a_\theta=\psi_\theta-h^\circ_\theta,\qquad
 b_\theta=h^\circ_\theta,\qquad
 \widehat\Psi^\circ(\theta)=\mathbb P_{\mathcal L}a_\theta
                         +\mathbb P_{\mathcal U}b_\theta,
\]
\[
 R_n(\theta)=\widehat\Psi_{\rm cf}(\theta)-\widehat\Psi^\circ(\theta)
 =K^{-1}\sum_{k=1}^K(\mathbb P_{J_k}-\mathbb P_{I_k})d_{k,\theta}.
\]
The derivative envelopes on the convex set $\mathcal K_0$ imply Lipschitz bounds for $\psi_\theta$ and $h^\circ_\theta$ themselves; write their bounds as $L_\psi$ and $L_h=\sup_{\theta\in\mathcal K_0}\|\dot h^\circ_\theta\|_{\rm F}$.
Their squared pool averages are uniformly bounded by \ref{cond:fp_moments}.
No Lipschitz or uniform continuity bound for $\dot h^\circ_\theta$ is needed.

Set
\[
 D_k=\sup_{\theta\in\mathcal K_0}\|d_{k,\theta}\|_2,
 \qquad
 \dot D_k=\sup_{\theta\in\mathcal K_0}\|\dot d_{k,\theta}\|_{\rm F}.
\]
For either $E_k=D_k$ or $E_k=\dot D_k$, the conditional sampling structure in Step~1 gives
\[
 \mathbb E\{(\mathbb P_{I_k}+\mathbb P_{J_k})E_k
                    \mid\mathscr F_{-k}\}
 =2P_{\mathcal R_k}E_k
 \le\frac2{1-f_M}(P_ME_k^2)^{1/2}.
\]
Conditional Markov's inequality, \ref{cond:fp_stabilization}, and fixed $K$ imply
\begin{equation}
 \sup_{\theta\in\mathcal K_0}\|R_n(\theta)\|_2=o_p(1),\qquad
 \|R_n(\theta)-R_n(\theta')\|_2
 \le B_n\|\theta-\theta'\|_2,\quad B_n=o_p(1),
 \label{eq:supp_fp_replacement_local}
\end{equation}
where one may take $B_n=K^{-1}\sum_k(\mathbb P_{I_k}+\mathbb P_{J_k})\dot D_k$.
The second assertion follows by integrating $\dot d_{k,\theta}$ along the segment in $\mathcal K_0$.
Step~2 also gives $\sqrt n R_n(\theta_M)=o_p(1)$.

Unconditionally, $\mathcal L$ and $\mathcal U$ are each simple random samples from the full pool.
By \eqref{eq:supp_fp_mean_cov}, their fixed function sample means have variance bounded by $2/n$ and $2/N$ times the corresponding pool covariance; the factor $M/(M-1)$ is thus included.
Apply \Cref{lem:supp_fp_lipschitz} to $a_\theta$ and $b_\theta$ on $\mathcal K_0$, centered at $\theta_M$, and use its fixed diameter and the bounded second moments at $\theta_M$.
Since $n/N$ is bounded, this gives
\[
 \sup_{\theta\in\mathcal K_0}
 \|\widehat\Psi^\circ(\theta)-\Psi_M(\theta)\|_2
 =O_p(n^{-1/2})=o_p(1).
\]
Together with \eqref{eq:supp_fp_replacement_local}, the existence of a root in $\mathcal K_0$ with probability tending to one, and the uniform identification in \ref{cond:fp_identification}, this proves $u_n=\widehat\theta_{\rm cf}-\theta_M=o_p(1)$.

More locally, put
\[
 Z_n(\theta)=\{\widehat\Psi^\circ(\theta)-\Psi_M(\theta)\}
             -\{\widehat\Psi^\circ(\theta_M)-\Psi_M(\theta_M)\}.
\]
The same lemma gives, for every sufficiently small fixed $\delta>0$,
\begin{equation}
 \mathbb E\sup_{\substack{\theta\in\mathcal K_0\\
                         \|\theta-\theta_M\|_2\le\delta}}
                 \sqrt n\|Z_n(\theta)\|_2\le C\delta,
 \label{eq:supp_fp_local_increment}
\end{equation}
with $C$ independent of $M$.
In fact the two contributions are bounded by $C_p\delta\{P_M(L_\psi+L_h)^2\}^{1/2}$ and $C_p\sqrt{n/N}\delta(P_ML_h^2)^{1/2}$.
For any $\varepsilon>0$,
\[
 \mathbb P\{\sqrt n\|Z_n(\widehat\theta_{\rm cf})\|_2>\varepsilon\}
 \le\mathbb P(\|u_n\|_2>\delta)+C\delta/\varepsilon+o(1).
\]
First let $n\to\infty$ and then $\delta\downarrow0$; thus this random-root increment is $o_p(n^{-1/2})$.

The Lipschitz bound on $\dot\psi_\theta$ in \ref{cond:score}, with its pool envelope in \ref{cond:fp_moments}, yields the deterministic expansion
\[
 \Psi_M(\theta_M+u)=A_Mu+e_M(u),\qquad
 \|e_M(u)\|_2\le\tfrac12 P_ML_\psi\,\|u\|_2^2
 \le C\|u\|_2^2
\]
for segments in $\mathcal K_0$.
The root equation consequently reads
\[
 0=\widehat\Psi_{\rm cf}(\theta_M)+A_Mu_n+e_M(u_n)
    +Z_n(\widehat\theta_{\rm cf})
    +R_n(\widehat\theta_{\rm cf})-R_n(\theta_M).
\]
By Steps~2--3, $\widehat\Psi_{\rm cf}(\theta_M)=O_p(n^{-1/2})$.
Since $A_M\to A$ is nonsingular, its least singular value is bounded away from zero.
Consistency and $B_n=o_p(1)$ allow the terms $C\|u_n\|_2^2+B_n\|u_n\|_2$ to be absorbed into a fixed fraction of $\|A_Mu_n\|_2$, proving $u_n=O_p(n^{-1/2})$.
Therefore $e_M(u_n)=o_p(n^{-1/2})$ and $R_n(\widehat\theta_{\rm cf})-R_n(\theta_M)=o_p(n^{-1/2})$.
Using again $\sqrt nR_n(\theta_M)=o_p(1)$ gives
\[
 \sqrt n(\widehat\theta_{\rm cf}-\theta_M)
 =-A^{-1}\sqrt n\,\widehat\Psi^\circ(\theta_M)+o_p(1)
 \ \dto\ N(0,A^{-1}\Omega_fA^{-\mathsf T})
\]
by Step~3, proving the first claim.

\emph{Step 5: the variance estimator.}
Unconditionally, each block $I_k$ or $J_k$ is a simple random sample from $\mathcal P_M$, so by Chebyshev's inequality and \ref{cond:fp_moments} the block covariances of the fixed-limit variables $a$ and $b$ converge to the corresponding pool covariances.
Replacing the fixed limits by their fitted versions and $\theta_M$ by $\wh\theta_{\rm cf}$ is handled exactly as in the proof of \Cref{thm:crossfit}, using \ref{cond:fp_stabilization} and Step~4.
Hence $\wh\Omega_{\rm cf}\pto V_{\psi-h^\circ}+rV_{h^\circ}$, $\wh S_\psi\pto V_\psi$, and $\wh A_{\rm cf}\pto A$.
Since $n/M\to f$, the corrected matrix $\wh\Omega_{\rm cf}-(n/M)\wh S_\psi$ converges to $\Omega_f$, which proves the second claim.
Finally, because $fV_\psi\succeq0$, the uncorrected sandwich converges to $A^{-1}(\Omega_f+fV_\psi)A^{-\mathsf T}$, which dominates $A^{-1}\Omega_fA^{-\mathsf T}$ in the positive-semidefinite order.
For linear combinations with positive limiting variance, this explains why the uncorrected intervals are conservative.
\end{proof}

\subsection{Variance of a corrected mean under sampling without replacement}
\label{supp:finite_pool}

Let the pool contain $M$ records with values $(a_i,b_i)$, $i=1,\ldots,M$.
Write $S_a^2$, $S_b^2$, and $S_{ab}$ for the pool variances and covariance with divisor $M-1$.
Draw a simple random sample $L$ of size $n$ without replacement, and then a simple random sample $U$ of size $N$ from the remaining $M-n$ records.
Simple random sampling gives
\[
 \Var(\bar a_L)=\Bigl(\frac1n-\frac1M\Bigr)S_a^2,\qquad
 \Var(\bar b_U)=\Bigl(\frac1N-\frac1M\Bigr)S_b^2.
\]
For two distinct records $i\ne j$, the probability that $i\in L$ and $j\in U$ is $nN/\{M(M-1)\}$.
A record cannot belong to both samples.
Summing these joint inclusion probabilities gives
\[
 \Cov(\bar a_L,\bar b_U)=-\frac{S_{ab}}{M}.
\]
Adding the three terms,
\[
 \Var(\bar a_L+\bar b_U)
 =\frac{S_a^2}{n}+\frac{S_b^2}{N}-\frac{S_a^2+2S_{ab}+S_b^2}{M}
 =\frac{S_a^2}{n}+\frac{S_b^2}{N}-\frac{S_{a+b}^2}{M}.
\]
With $a=Y-h$ and $b=h$ for a correction $h$, the last term is $S_Y^2/M$.
It does not depend on $h$.
The cross-fitted estimator averages fold estimates with fold-specific frozen corrections.
Under the stabilization in \Cref{cond:design} they share a common limit, so the same expression holds to first order.
The plug-in $\widehat V$ of \Cref{supp:app_intervals} estimates $S_a^2/n+S_b^2/N$, and we subtract $s_Y^2/M$, where $s_Y^2$ is the labeled sample variance.
A comparison method fits its correction on the labeled sample to which the correction is applied, and its source variance formula treats the correction as fixed, so we use the same expression for it.

\clearpage
\part{Implementation and comparison protocol}

\section{Common simulation protocol and implementation}
\label{supp:sim_protocol}

\subsection{Sample splitting, cross-fitting, and feature standardization}
\label{supp:sim_splitting}

In the simulations, GOAL and Oracle follow \Cref{alg:crossfit} with five outer folds, which are drawn with fixed seeds.
All methods within a repetition share the observations and the cached action outputs.
The split $I_k^c=\mathcal F_k\mathbin{\dot\cup}\mathcal V_k$ is random, and the two parts have equal size, so $m=0.4n$.
The construction sample $\mathcal F_k$ gives the pilot estimate when one is needed, the gates of \Cref{supp:sim_selectors}, and the feature scales.
The valuation sample $\mathcal V_k$ gives the empirical inferential values, the selected design, and the weights.
The comparison methods use no sample splitting.
Each of them estimates its coefficients and its action choice from all $n$ labeled observations, and computes its estimate from these observations and the $N$ unlabeled observations (\Cref{supp:sim_baselines}).
For GOAL, the unlabeled training complement enters only through its size, and unlabeled action outputs are used only on the held-out fold.

Candidates are tied when they attain the same criterion value in Exact selection, in a step of a Greedy path, or in the action choice of a comparison method.
Among tied candidates, all simulations and applications take the one with the lowest cost, then the one with the fewest actions or configurations, and then the one that comes first in the order of the action and gate indices.

Features are standardized as in \Cref{sec:criterion}, with scales computed on $\mathcal F_k$.
For configuration $c=(a,g_a)$ and coordinate $j\in\{1,\ldots,d_a\}$, let $s_{cjk}$ be the standard deviation of $\Phi_{c,\wt\theta_k,j}(O_i)$ over $i\in\mathcal F_k$, with divisor $|\mathcal F_k|$, where $\wt\theta_k$ is the pilot estimate of the fold.
When $\Gamma_{a,\theta}$ does not depend on $\theta$, no pilot is needed.
Set $\widetilde s_{cjk}=s_{cjk}$ when $s_{cjk}\ge10^{-8}$ and $\widetilde s_{cjk}=1$ otherwise, and define
\[
D_{c,k}
=
\operatorname{diag}
(\widetilde s_{c1k},\ldots,\widetilde s_{cd_ak}),
\qquad
\Phi^{\rm std}_{c,\theta}(O)
=
D_{c,k}^{-1}\Phi_{c,\theta}(O).
\]
Only the scale is transformed, because the covariances are centered and a constant shift cancels in the difference between the labeled and unlabeled feature means.
The matrix $D_{c,k}$ is fixed after $\mathcal F_k$ and is applied to the features on $\mathcal V_k$, $I_k$, and $J_k$.
Hence $\wh C$, $\wh\Sigma$, $\wh V_{\rho,W}$, $\wh\Lambda$, the final estimating equation, and the sandwich covariance all use $\Phi^{\rm std}$.
The empirical covariances are centered at the valuation-sample means.
For a vector-valued score, one scalar gate multiplies all coordinates of the score block of an action, and the coordinates are standardized separately.

\subsection{Selector construction and tuning}
\label{supp:sim_selectors}

Let $L_a=(Y-H_a)^2$ be the squared error of action $a$, which is the loss in all three simulations, and let $b_a(Z_a)$ be the regressor vector given with each simulation.
We estimate the risk $q_a(z)=\E(L_a\mid Z_a=z)$ by
\[
\wh q_{a,k}(z)
=
\wh c_{a,k}+b_a(z)^{\mathsf T}\wh\beta_{a,k},
\]
where
\[
(\wh c_{a,k},\wh\beta_{a,k})
\in
\arg\min_{c,\beta}
\left[
\sum_{i\in\mathcal F_k}
\{L_{ai}-c-b_a(Z_{ai})^{\mathsf T}\beta\}^2
+
\alpha\|\beta\|_2^2
\right].
\]
The components of $b_a(Z_a)$ are standardized within each inner-training fold, whereas $L_a$ is not standardized and the intercept is unpenalized.
The penalty $\alpha$ is chosen from $\{0.01,0.1,1\}$ by five-fold cross-validation on $\mathcal F_k$, with fixed random folds and the mean squared prediction error as the criterion.
If several values of $\alpha$ give the same cross-validation error, the largest is chosen.
With the chosen $\wh\alpha_{a,k}$, the risk model is fitted again on all of $\mathcal F_k$, and its predictions are truncated at zero,
\[
\wh q^+_{a,k}(z)
=
\max\{\wh q_{a,k}(z),0\}.
\]

With the same inner folds and the chosen $\wh\alpha_{a,k}$, we obtain out-of-fold risks $\{\wh q_{ai,k}^{\rm oof,+}:i\in\mathcal F_k\}$.
All thresholds are computed from these out-of-fold risks.
Let
\[
\wh t_{a,k,q}
=
Q_q
\left(
\{\wh q_{ai,k}^{\rm oof,+}:i\in\mathcal F_k\}
\right),
\]
where $Q_q$ is the empirical $q$-quantile with linear interpolation.
The forms of the gates are prespecified, and the six learned gates are constructed from the fitted risks and these quantiles.
Omitting the indices $a$ and $k$, the library of action $a$ in fold $k$ is
\[
\mathcal G_a^{\rm fin}
=
\{
g^{\rm const},
g^{\rm thr}_{0.25},
g^{\rm thr}_{0.50},
g^{\rm thr}_{0.75},
g^{\rm soft}_{0.5},
g^{\rm soft}_{1},
g^{\rm soft}_{2}
\},
\]
with the constant gate $g^{\rm const}(z)\equiv1$ and the threshold gates
\[
g^{\rm thr}_{q}(z)
=
\ind\{\wh q^+_{a,k}(z)\le\wh t_{a,k,q}\},
\qquad
q\in\{0.25,0.50,0.75\}.
\]
The weak inequality keeps all observations tied at the threshold, so the share of observations whose gate equals one can slightly exceed $q$.
In the tie rule of \Cref{supp:sim_splitting}, the gates are indexed in the order of the display of $\mathcal G_a^{\rm fin}$.

For the soft gates, define
\[
\wt q_{a,k}(z)
=
\min\left[1,
\max\left\{0,
\frac{
\wh q^+_{a,k}(z)-\wh t_{a,k,0.10}
}{
\wh t_{a,k,0.90}-\wh t_{a,k,0.10}+10^{-8}
}
\right\}\right],
\]
and
\[
g^{\rm soft}_{\eta}(z)
=
\exp\{-\eta\wt q_{a,k}(z)\},
\qquad
\eta\in\{0.5,1,2\}.
\]
A larger $\eta$ gives less weight to the observations with a larger estimated risk.
The three values of $\eta$ are fixed candidates and are not tuned.
If
\[
\wh t_{a,k,0.90}
-
\wh t_{a,k,0.10}
\le
10^{-8}
\max\left\{
1,
\left|\wh t_{a,k,0.50}\right|
\right\},
\]
the estimated risks are treated as constant, and all six learned gates of that action are set to one.

\subsection{Oracle construction}
\label{supp:sim_oracle}

Oracle fits the risk models and the thresholds of \Cref{supp:sim_selectors} on an independent sample $O_{\rm learn}$ of $200{,}000$ observations, with the same regressors, penalty rule, and five-fold out-of-fold construction as GOAL.
The regions in which an action is accurate are not supplied to Oracle.
A second independent sample $O_{\rm mom}$ of $10^6$ observations gives the feature scales, the population moments, the inferential values, the selected design, and the weights.
When the score map depends on the target parameter, the labeled-only pilot is estimated on $O_{\rm learn}$ and fixed before $O_{\rm mom}$ is used.
The two samples are generated once for each simulation and are shared across the labeled sample sizes.

\subsection{Comparison methods and tuning}
\label{supp:sim_baselines}

When a source method is written for a deterministic predictor $f_a(X)$, we use the cached action output $H_a$ of the observation and do not redraw the action.
Every comparison method is run as in its source, without sample splitting.
Its choices and fitted quantities are computed from the $n$ labeled observations, and the unlabeled sample enters them only through its size $N$.
They are then treated as fixed in the estimating equation and the variance of the method, which use the same $n$ labeled observations and the $N$ unlabeled observations.
PPI++, FPPI, SADA, and PPI-MOE do not perform budgeted selection natively; like GOAL, we adapt them to apply one action or subset of cost at most $B$ to every unlabeled observation, and given that choice their estimation and tuning follow the source methods.
Specifically, the single-prediction methods PPI++ and FPPI choose the affordable action with the smallest estimated variance, while the multi-prediction methods SADA and PPI-MOE receive the action outputs without gates, without the ridge $\rho$, and without feature standardization, and choose an affordable subset of actions, possibly empty, by their own estimated variance criterion.
For a mean, each of these four methods subtracts a correction $f$ from the response, and its criterion is the labeled sample variance of $Y-f$ divided by $n$ plus that of $f$ divided by $N$.
The two variances share one divisor, so its choice does not affect the selection.
For a mean, the PPI-MOE weight is the labeled least-squares coefficient $\wh\beta$ of $Y$ on the outputs of the subset, and the SADA weight is $N\wh\beta/(n+N)$, as described below. Both criteria then equal the labeled variance of $Y$ divided by $n$ minus a positive multiple of the labeled variance of $\wh\beta^{\mathsf T}H$, which is the variance of $Y$ explained by the subset. The two methods therefore choose the same subset in every repetition, as \Cref{tab:action_sets} of the main paper shows.
In contrast, MultiPPI is used for mean targets and pools the budget of $B$ per unlabeled observation, allocating those observations across action subsets to minimize its variance criterion, as described below.
The intervals of every comparison method use the variance formula of its source method, except those of PPI-MOE for logistic regression, which are described below.

\par\addvspace{6pt}\noindent\textbf{Inference conventions.}
Sample variances and covariances in the inference step use the sample size minus one as the divisor.
They are centered within each held-out fold for GOAL and Oracle, and within the labeled sample and the unlabeled sample for the comparison methods.
For a comparison method that reports an M-estimate, the final estimate solves the estimating equation of its source method on the $n$ labeled and the $N$ unlabeled observations, and its covariance uses the Jacobian of that method.
For logistic regression, the estimating equation of every method, GOAL and Oracle included, is solved numerically, and a root is accepted when the Euclidean norm of the estimating function is at most $10^{-10}$.
For logistic regression, PPI++ and FPPI follow \texttt{ppi\_py}\footnote{Public source: \url{https://github.com/aangelopoulos/ppi_py/blob/main/ppi_py/ppi.py}, accessed September 14, 2026.} and use the Hessian pooled over the labeled and unlabeled observations when their coefficient is nonzero, and the labeled Hessian otherwise.
The finite-pool correction of \Cref{cor:finite_pool} is applied in the applications only.

\par\addvspace{6pt}\noindent\textbf{Labeled-only.}
For mean estimation, the labeled-only estimator is the labeled sample mean.
For linear regression, it is the least-squares estimator of the stated working model, with no additional intercept or interaction.
For logistic regression, it is the maximum likelihood estimator of the stated working model.
The two regression estimators use the sandwich covariance of their estimating equation.

\par\addvspace{6pt}\noindent\textbf{PPI++.}
For an action $a$ with $\kappa_a\le B$, PPI++ \citep{angelopoulos2023ppiplus} uses the scalar power parameter $\lambda_a$ in the estimating equation
\[
0
=
\frac{1}{n_L}\sum_{i\in L}\psi_\theta(X_i,Y_i)
+
\lambda_a
\left\{
\frac{1}{n_U}\sum_{j\in U}\Gamma_{a,\theta}(X_j,H_{aj})
-
\frac{1}{n_L}\sum_{i\in L}\Gamma_{a,\theta}(X_i,H_{ai})
\right\},
\]
where $L$ is the labeled sample, of size $n_L=n$, and $U$ is the unlabeled sample, of size $n_U=N$.
The power is estimated from the labeled sample, and the unlabeled sample enters it only through its size.
For mean estimation we use the closed-form PPI++ plug-in rule
\[
\wh\lambda_a
=
\frac{
\widehat{\operatorname{Cov}}_{L}(Y,H_a)
}{
(1+n_L/n_U)
\widehat{\operatorname{Var}}_{L}(H_a)
}.
\]
For linear and logistic regression, we use the general plug-in rule of PPI++ evaluated at the labeled-only preliminary estimator,
\[
\wh\lambda_a
=
\frac{
\operatorname{tr}
\left[
\wh A_L^{-1}
\left\{
\widehat{\operatorname{Cov}}_{L}(\psi,\Gamma_a)
+
\widehat{\operatorname{Cov}}_{L}(\Gamma_a,\psi)
\right\}
\wh A_L^{-1}
\right]
}{
2(1+n_L/n_U)
\operatorname{tr}
\left[
\wh A_L^{-1}
\widehat{\operatorname{Cov}}_{L}(\Gamma_a)
\wh A_L^{-1}
\right]
},
\]
where $\wh A_L$ is the labeled Hessian.
In both cases the power is clipped to $[0,1]$, and no grid search is used.
The divisors follow the source convention, with divisor $n_L$ for the covariance in the numerator and $n_L-1$ for the variance in the denominator.
The public implementation pools the labeled and unlabeled predictions in the variance of the denominator.
We use the labeled observations only, because an action that is not chosen is never queried on unlabeled observations, and the two choices are asymptotically equivalent.
A zero denominator gives $\wh\lambda_a=0$.
For linear regression, the estimate of \texttt{ppi\_py} is the sum of two least-squares fits, that of $\wh\lambda_aH_a$ on the unlabeled observations and that of $Y-\wh\lambda_aH_a$ on the labeled observations.
Its covariance follows the formula of \texttt{ppi\_py}, whose Hessian is pooled over the labeled and unlabeled observations when $\wh\lambda_a\ne0$ and is the labeled Hessian otherwise.

To choose its action, PPI++ fits this procedure to every action with $\kappa_a\le B$ and computes its plug-in covariance $\wh\Sigma_a^{\rm PPI++}$.
It chooses
\[
\wh a_{\rm PPI++}
\in
\arg\min_{\kappa_a\le B}
\operatorname{tr}
\left(
W\wh\Sigma_a^{\rm PPI++}
\right).
\]
Only the chosen action is queried on the unlabeled observations.

\par\addvspace{6pt}\noindent\textbf{FPPI.}
FPPI first estimates $m(x)=\E(Y\mid X=x)$ and constructs a region in which the prediction is locally aligned with the outcome signal.
Mean and linear regression use $k$-nearest-neighbor regression and logistic regression uses $k$-nearest-neighbor class probabilities, with $k=15$ fixed, Euclidean distance, and uniform weights.
The nearest-neighbor fit uses all observable covariates of the simulation, which are $(X_1,X_2)$ in \Cref{sec:sim_full}, $(X_0,Z)$ in \Cref{sec:sim_action_selection}, and $(T,Z)$ in \Cref{supp:sim_full_logistic}.
All inputs are standardized with their labeled sample means and standard deviations.
As in Algorithm 1 of \citet{xu2026fppi}, the fit uses all $n$ labeled observations.
Its value at a labeled observation is therefore an in-sample fit, in which the observation is one of its own 15 neighbors, whereas its value at an unlabeled observation is an out-of-sample prediction.
The region, the coefficient, and the final estimate use these values.

For mean estimation and action $a$, the stochastic-action version of the FPPI region is
\[
\wh{\mathcal S}_a
=
\left\{
(X,H_a):
\{\wh m(X)-\bar Y_L\}(H_a-\bar H_{L,a})>0
\right\},
\]
where $\bar Y_L$ and $\bar H_{L,a}$ are labeled sample means.
The region of Theorem 2 of \citet{xu2026fppi} assumes a centered prediction, so $H_a$ is centered at its labeled sample mean in the region and in the filtered prediction.
Writing $H_{a,\mathcal S}=(H_a-\bar H_{L,a})\ind\{(X,H_a)\in\wh{\mathcal S}_a\}$, we use the coefficient of Algorithm 1 of the source with labeled moments in place of unlabeled ones,
\[
\wh\lambda_{a,\mathcal S}
=
\frac{
\widehat{\operatorname{Cov}}_{L}(Y,H_{a,\mathcal S})
}{
(1+n_L/n_U)
\widehat{\operatorname{Var}}_{L}(H_{a,\mathcal S})
},
\]
with divisor $n_L$ in the covariance and in the variance, and without a grid search or clipping.
If $\widehat{\operatorname{Var}}_{L}(H_{a,\mathcal S})\le10^{-14}$, we set $\wh\lambda_{a,\mathcal S}=0$.
For linear and logistic regression, let $\wh\mu(X)$ denote the fitted value of the working model at the labeled-only estimate.
The filtered region is
\[
\wh{\mathcal S}_a
=
\left\{
(X,H_a):
\{\wh m(X)-\wh\mu(X)\}
\{H_a-\wh\mu(X)\}>0
\right\}.
\]
The indicator multiplies the whole prediction term, so the filtered score is $\ind_{\wh{\mathcal S}_a}x\{H_a-\mu_\theta(x)\}$ for regressors $x$ and the mean function $\mu_\theta(x)$ of the working model, and the observations outside the region contribute zero.
The coefficient is the PPI++ power formula applied to the filtered scores, with labeled moments and without clipping.
The remaining steps follow the FPPI procedure for generalized linear models, and FPPI uses its source plug-in covariance for standard errors and confidence intervals \citep{xu2026fppi}.

FPPI fits its procedure to every action with $\kappa_a\le B$ and chooses
\[
\wh a_{\rm FPPI}
\in
\arg\min_{\kappa_a\le B}
\operatorname{tr}
\left(
W\wh\Sigma_a^{\rm FPPI}
\right).
\]

\par\addvspace{6pt}\noindent\textbf{SADA.}
The weights of SADA \citep{shan2026sada} follow the estimating-equation algebra of \texttt{sada\_ee} in the authors' public \texttt{sada} R package, version 0.1.0, with labeled moments and the working estimating function of each target.
They are computed by our Python implementation of this algebra.
For a mean, the estimating function is $Y-\theta$, and the weights equal those of \texttt{sada\_mean} with the labeled covariance in place of the covariance that the package pools over the labeled and unlabeled predictions.
We follow \texttt{sada\_ee} and not \texttt{sada\_ols} for the linear regression, because that routine adds an intercept, whereas our working model has none.
The labeled-only root is the preliminary estimator.
The final estimate solves the SADA estimating equation on the labeled and the unlabeled observations, and its covariance uses the Jacobian of the labeled-only estimating function and the variance convention above.
A numerically singular covariance matrix of the predictions gives zero weights, by the rule stated for PPI-MOE below.

\par\addvspace{6pt}\noindent\textbf{PPI-MOE.}
For a subset of $K_A$ actions, PPI-MOE forms the unconstrained linear mixture
\[
F_\beta
=
\sum_{a=1}^{K_A}\beta_aH_a,
\qquad
\beta\in\R^{K_A},
\]
where the weights are neither constrained to be nonnegative nor required to sum to one \citep{gu2026moe}.
No PPI++ power parameter is added.

For mean estimation, let $F\in\R^{n\times K_A}$ contain the labeled action outputs and
\[
P_n
=
I_n-\frac{1}{n}\mathbf 1_n\mathbf 1_n^{\mathsf T}.
\]
We use the source closed form
\[
\wh\beta
=
(F^{\mathsf T} P_nF)^{-1}F^{\mathsf T} P_nY,
\]
followed by
\[
\wh\theta_{\rm MOE}
=
\bar Y_L+
(\bar H_U-\bar H_L)^{\mathsf T}\wh\beta.
\]
For confidence intervals, we use the finite-$N$ refinement of the mean procedure,
\[
\widehat{\operatorname{Var}}
(\wh\theta_{\rm MOE})
=
\frac{\wh\sigma^2_{Y-F_{\wh\beta}}}{n}
+
\frac{\wh\sigma^2_{F_{\wh\beta}}}{N},
\]
so that the uncertainty from the finite unlabeled sample is kept.
Here $\wh\sigma^2_{Y-F_{\wh\beta}}$ and $\wh\sigma^2_{F_{\wh\beta}}$ are the sample variances of $Y-F_{\wh\beta}$ over the labeled observations and of $F_{\wh\beta}$ over the unlabeled observations.
The theory of \citet{gu2026moe} develops these weights for $N\gg n$.
The SADA weight for a mean equals $\wh\beta$ multiplied by $N/(n+N)$, which is the refined weight of their Remark 1.

For linear regression, we implement Algorithm 4 of \citet{gu2026moe}.
In particular,
\[
\wh\Sigma
=
\frac{1}{n}X^{\mathsf T} X,
\qquad
\wh A
=
(X^{\mathsf T} X)^{-1}X^{\mathsf T} F,
\qquad
\wh b
=
(X^{\mathsf T} X)^{-1}X^{\mathsf T} Y,
\]
and the source matrices $\wh H$ and $\wh r$ are then constructed as specified in that algorithm.
The mixture weight is
\[
\wh\beta
=
\wh H^{-1}\wh r
\]
whenever the matrix is numerically nonsingular, and the resulting point estimate and covariance are computed by the remaining steps of Algorithm 4.
The linear estimator is the sum of the imputed least-squares fit on the unlabeled observations and the rectifier least-squares fit on the labeled observations, and its covariance uses the Hessians of these two fits.

Algorithms 4 and 5 state the theoretical safeguard $\lambda_{\min}(\wh H)\le0.01c_0$, where $c_0$ is the population eigenvalue lower bound in the corresponding regularity assumption.
The source gives no numerical value of $c_0$, so we use the zero-weight rule only when $\wh H$ is numerically singular.
Define
\[
\wh H_{\rm sym}
=
\frac{\wh H+\wh H^{\mathsf T}}{2},
\qquad
t_{\rm sing}
=
\sqrt{\epsilon_{\rm mach}}\,
\max
\left\{
1,
\|\wh H_{\rm sym}\|_{\rm op}
\right\},
\]
where $\epsilon_{\rm mach}$ is double-precision machine epsilon.
We set
\[
\wh\beta=0
\qquad
\text{if}
\qquad
\lambda_{\min}(\wh H_{\rm sym})
\le
t_{\rm sing},
\]
and otherwise solve the linear system for $\wh\beta$.
For a mean, we apply the same rule to the covariance matrix of the predictions of a subset in SADA and to their centered Gram matrix in PPI-MOE.

For logistic regression, the mixture weights are those of Algorithm 5 of \citet{gu2026moe}, computed from the labeled sample with the same numerical singularity rule.
The mixture $F_{\wh\beta}$ enters the MOE-powered estimating function of that algorithm, which is
\[
\frac{1}{n}\sum_{i\in L}x_i\{Y_i-F_{\wh\beta,i}\}
+
\frac{1}{N}\sum_{j\in U}x_j\{F_{\wh\beta,j}-\mu_\theta(x_j)\},
\]
for regressors $x$ and the mean function $\mu_\theta(x)$ of the working logistic model.
Algorithm 5 gives a confidence set for $\theta$ and no point estimate.
We report instead the root of this estimating function, and its Wald intervals use the sandwich covariance with the labeled Hessian as the Jacobian.

\par\addvspace{6pt}\noindent\textbf{MultiPPI.}
For mean targets, we also compare with MultiPPI \citep{cowenbreen2026multiprediction}.
The source procedure estimates the joint covariance of the response and the predictions on a sample in which all of them are observed.
It uses this covariance to divide a total budget among subsets of predictions and to set the linear weights.
Here the $n$ labeled observations supply the covariance.
They have the response and the outputs of all actions, and the $N$ unlabeled observations share the budget $NB$.

On the labeled sample we estimate the covariance matrix of the response and the outputs of all actions by the Ledoit--Wolf shrinkage estimator,
\[
\wh\Sigma^{\rm MP}
=
\wh{\operatorname{Cov}}_{\rm LW}
(Y,H_1,\ldots,H_{|\mathcal A|}).
\]
This estimate uses the action outputs without gates and without standardization, and MultiPPI does not use the ridge $\rho$.
Each unlabeled observation receives either no output or the outputs of one nonempty action subset $S$, at cost $\kappa(S)=\sum_{a\in S}\kappa_a$.
Let $\Pi_S$ be the matrix that selects the coordinates of $H_S$ from $(Y,H_1,\ldots,H_{|\mathcal A|})^{\mathsf T}$, and let $\mathbf e_1$ be the first unit vector.
Suppose that $q_S$ unlabeled observations receive $S$, and treat $\wh\Sigma^{\rm MP}$ as the covariance.
Among unbiased linear combinations of the group means, the smallest variance for $\E(Y)$ is $\mathbf e_1^{\mathsf T}\mathcal Q(q)^{-1}\mathbf e_1$, where
\[
\mathcal Q(q)
=
n\bigl(\wh\Sigma^{\rm MP}\bigr)^{-1}
+
\sum_S
q_S\,\Pi_S^{\mathsf T}\bigl(\Pi_S\wh\Sigma^{\rm MP}\Pi_S^{\mathsf T}\bigr)^{-1}\Pi_S .
\]
MultiPPI chooses the counts $q=(q_S)_S$ that minimize this variance subject to
\[
\sum_S q_S\le N,
\qquad
\sum_S q_S\,\kappa(S)\le NB .
\]
The budget thus bounds the average cost per unlabeled observation, so some observations may receive a subset that costs more than $B$ and others a cheaper subset or none.
The first constraint is needed because the number of unlabeled observations is fixed, whereas the source assumes that unlabeled observations can be drawn as needed.
We solve the continuous problem by sequential quadratic programming, restarted once at its solution, and round the counts down.
A subset with a single observation is emptied, because its group variance cannot be estimated.
The remaining observations and budget are then given, one observation at a time, to the used subset that most reduces the variance, until no such addition fits the constraints.
The unlabeled observations are assigned at random to the subsets with these counts.

Let $v=\mathcal Q(q)^{-1}\mathbf e_1$ at the integer counts.
A labeled observation $i$ contributes
\[
\ell_i
=
v^{\mathsf T}\bigl(\wh\Sigma^{\rm MP}\bigr)^{-1}(Y_i,H_{i1},\ldots,H_{i|\mathcal A|})^{\mathsf T},
\]
and an unlabeled observation $j$ assigned to $S$ contributes
\[
\ell_j
=
v^{\mathsf T}\Pi_S^{\mathsf T}\bigl(\Pi_S\wh\Sigma^{\rm MP}\Pi_S^{\mathsf T}\bigr)^{-1}H_{jS}.
\]
The MultiPPI estimate is
\[
\wh\mu_{\rm MP}
=
\sum_{i\in L}\ell_i
+
\sum_{j\in U}\ell_j ,
\]
where an unlabeled observation without output contributes zero.
The coefficients of the group means sum to $\mathcal Q(q)v=\mathbf e_1$, so the coefficients of the response sum to one and those of each action output sum to zero.
When every unlabeled observation receives all actions, the estimate reduces to
\[
\wh\mu_{\rm MP}
=
\bar Y_L
+
\frac{N}{n+N}
\bigl(\wh\Sigma_{HY}^{\rm MP}\bigr)^{\mathsf T}
\bigl(\wh\Sigma_{HH}^{\rm MP}\bigr)^{-1}
\left(
\bar H_U
-
\bar H_L
\right).
\]
Here $\wh\Sigma_{HH}^{\rm MP}$ and $\wh\Sigma_{HY}^{\rm MP}$ are blocks of $\wh\Sigma^{\rm MP}$, and $\bar H_L$ and $\bar H_U$ are the labeled and unlabeled sample means of the action outputs.

For interval estimation, the counts, the assignment, and the coefficients are held fixed.
The labeled observations form one group, and the unlabeled observations assigned to each subset form one group each.
We estimate the variance of $\wh\mu_{\rm MP}$ by
\[
\wh V^{\rm MP}
=
\sum_g |g|\,\widehat\Var_g(\ell),
\]
where the sum runs over the nonempty groups $g$, $|g|$ is the size of group $g$, and $\widehat\Var_g(\ell)$ is the sample variance of the contributions in the group with divisor $|g|-1$.
We report the nominal $95\%$ Wald interval.

\subsection{Performance measures and paired comparisons}
\label{supp:sim_measures}

The RMSE is defined in \Cref{sec:sim_general}, and no coordinate is rescaled.
For a vector-valued target, the reported interval length is the average length of the nominal $95\%$ coordinatewise Wald intervals, and the coverage is that of the nominal $95\%$ joint Wald region
\[
\left\{
\theta:
(\wh\theta-\theta)^{\mathsf T}
\widehat{\operatorname{Var}}(\wh\theta)^{-1}
(\wh\theta-\theta)
\le
\chi^2_{p,0.95}
\right\}.
\]
All methods are evaluated on the same repetitions, so two methods are compared through their paired losses.
The loss is the squared error for a scalar target and the squared Euclidean error for a vector-valued target.
In LUCAS, the RMSE, the intervals, and the paired comparisons are for the Natura 2000 coefficient alone, and the loss is its squared error.
The MSE ratio of two methods divides their mean losses, and its 95\% Monte Carlo interval applies the delta method to this ratio, using the covariance of the paired losses across repetitions.
When a method has no accepted root in some repetitions, the comparison uses the repetitions in which both methods have one.
With $R$ repetitions, the selection frequencies of GOAL and Oracle are shares of their $5R$ outer-fold fits, which is 40,000 fits at each $n$.
The five fits of a repetition are dependent, so these shares are descriptive and carry no Monte Carlo standard errors.
A comparison method makes one choice in each repetition, so its frequencies are shares of the $R=8{,}000$ repetitions.
For MultiPPI, we report the share of the unlabeled observations that it assigns to an action subset, averaged over the repetitions.

\section{Common protocol for the applications}
\label{supp:app_protocol}

\subsection{Greedy search in the applications}
\label{supp:app_greedy}

Both applications use the two-path Greedy search of \Cref{sec:emp_value} with tolerance $\tau=2\nu/m$ and $\nu=1$.
Their gates use no responses, so $\mathcal V_k=I_k^c$ and $m=0.8n$, and the feature scales are computed on $I_k^c$ with divisor $m$.
With $n=500$ and $1000$, this gives $m=400$ and $800$ and the tolerances $0.005$ and $0.0025$ in both applications.
The gains are divided by $\wh s_m=\tr\{\wh W_m\wh\Var_m(\psi_{\wt\theta_m})\}$, which is the sample variance of $Y$ in COCO.

\subsection{Comparison-method implementation}
\label{supp:app_comparators}

The comparison methods are computed as in \Cref{supp:sim_baselines}, with the predicted count of a detector or the prediction of a product as the action output $H_a$.
COCO uses the formulas for a mean, and LUCAS uses those for logistic regression with the details of \Cref{supp:lucas_details}.
The covariates of the nearest-neighbor fit of FPPI are named in each application.

\subsection{Fixed-pool intervals for a mean}
\label{supp:app_intervals}

We report nominal 95\% Wald intervals for every method.
For GOAL, let $h_k$ be the frozen correction of fold $k$, so that the fold estimate is the mean of $Y-h_k$ over $I_k$ plus the mean of $h_k$ over $J_k$.
The cross-fitted plug-in variance is
\[
 \widehat V=\frac1{K^2}\sum_{k=1}^K\left\{
 \frac{\widehat\Var_{I_k}(Y-h_k)}{|I_k|}+\frac{\widehat\Var_{J_k}(h_k)}{|J_k|}\right\},
\]
which equals $\widehat\Sigma_{\rm cf}/n$ in \eqref{eq:sandwich}.
Both samples are drawn without replacement from a pool of $M$ observations and the target is the pool mean $\theta_M$, so we subtract $s_Y^2/M$, where $s_Y^2$ is the labeled sample variance (\Cref{supp:finite_pool}).
\Cref{cor:finite_pool} justifies this interval for the cross-fitted GOAL estimator.
PPI++, FPPI, SADA, and PPI-MOE each apply one correction $h$ to the whole sample, and their source variance is
\[
 \widehat V=\frac{\widehat\Var_{L}(Y-h)}{n}+\frac{\widehat\Var_{U}(h)}{N},
\]
with $h=0$ for Labeled-only.
MultiPPI uses its own variance estimate, $\wh V^{\rm MP}$ of \Cref{supp:sim_baselines}.
For every comparison method, we subtract the same term $s_Y^2/M$ from its source variance, and we give no separate theorem for these intervals.
For MultiPPI, the argument of \Cref{supp:finite_pool} applies to its disjoint groups, and the subtracted term is again $s_Y^2/M$, because the group sizes times the contributions that one observation would make in the groups add up to its response.

\clearpage
\part{Simulation details}

\section{Simulation details}
\label{supp:simulation}

This section gives the details of the two simulations of \Cref{sec:simulations} that the main paper does not state, and reports one further simulation with a logistic regression target.
The common protocol is given in \Cref{supp:sim_protocol}.

\subsection{Mean and regression targets}
\label{supp:sim_full}

The data, the two actions, and the two targets are defined in \Cref{sec:sim_full}.
Within each repetition, the two targets use the same observations, action outputs, outer folds, construction and valuation samples, and candidate gates.

\par\addvspace{6pt}\noindent\phantomsection\textbf{Selectors.}\label{supp:sim_full_design}
With $e_a=H_a-L$, the selector input is $Z_a=(Q,e_a)$, and the regressor vector of the risk model of \Cref{supp:sim_selectors} is
\[
b_a(Z_a)=(Q,e_a,Q^2,e_a^2,Qe_a)^{\mathsf T}.
\]
The candidate gates do not depend on the target.
The regions $Q\ge0$ and $Q<0$ are not supplied to any method.

\par\addvspace{6pt}\noindent\phantomsection\textbf{Estimation details.}\label{supp:sim_full_mean}\label{supp:sim_full_linear}
For the mean, no pilot is needed for the features.
For the regression, the labeled-only least-squares estimate $\wt\theta_k$ on $\mathcal F_k$ is the pilot, at which $\psi_\theta$ and $\Gamma_{a,\theta}$ are evaluated for the feature scales on $\mathcal F_k$ and for the empirical inferential values on $\mathcal V_k$.
Oracle uses the same samples $O_{\rm learn}$ and $O_{\rm mom}$ for the two targets, with a least-squares pilot fitted on $O_{\rm learn}$ for the regression.
MultiPPI is used for the mean only.
The two actions together cost $B=2$, so both of them can be acquired for every unlabeled observation, in which case the MultiPPI estimate takes the reduced form of \Cref{supp:sim_baselines}.

\par\addvspace{6pt}\noindent\phantomsection\textbf{Where the gates open.}\label{supp:empirical_full_comparisons}
GOAL selects both actions in every outer fold for both targets and gives each of them much less weight where it omits $Q$ and is noisy, which is where its gain over SADA comes from.
Averaged over the fits and the two actions, the gate of an action in the region where it is accurate rises from $0.906$ at $n=200$ to $0.936$ at $n=1000$ for the mean, and from $0.873$ to $0.930$ for regression.
In the other region, this average stays between $0.347$ and $0.364$ for the mean and between $0.347$ and $0.369$ for regression.

\par\addvspace{6pt}\noindent\textbf{Paired comparisons.}
GOAL has a lower MSE than every comparison method at every sample size for both targets.
Over the comparison methods and the sample sizes, the MSE ratio of GOAL to a comparison method ranges from $0.56$ to $0.77$ for the mean and from $0.56$ to $0.83$ for regression.
The upper end points of the paired $95\%$ Monte Carlo intervals are at most $0.788$ for the mean and $0.841$ for regression.
For regression at $n=200$, the joint coverage is $0.940$ for GOAL and between $0.922$ and $0.929$ for the comparison methods, and from $n=500$ on it is between $0.939$ and $0.949$ for the comparison methods (Panel B of \Cref{tab:sim_inference_compact} in the main paper).

\subsection{Cost-aware action selection}
\label{supp:sim_action_selection}

The data, the five actions, their costs, and the target are defined in \Cref{sec:sim_action_selection}.
Every action has the seven gates of \Cref{supp:sim_selectors}, with selector input $Z$ and regressor vector $b_a(Z)=(Z,Z^2)^{\mathsf T}$.
The regions $Z\ge0$ and $Z<0$ are not supplied to any method.
The features $g(Z)H_a$ do not depend on $\theta$, so no pilot is needed.
MultiPPI divides the budget of 2 per unlabeled observation among subsets of the five actions.
It gives $H_4$ alone to $34\%$, $44\%$, and $47\%$ of the unlabeled observations at $n=200$, $500$, and $1000$, and the pair $\{H_1,H_2\}$ to $26\%$, $37\%$, and $43\%$.

\par\addvspace{6pt}\noindent\textbf{Population values.}
The noise standard deviation of $H_1$ is $0.10$ for $Z\ge0$ and $3.00$ otherwise, and that of $H_2$ is $0.20$ for $Z<0$ and $3.00$ otherwise.
With standardized features and $\rho=0.05$, the population inferential value is $0.293$ for $H_4$ alone and $0.295$ for the pair $\{H_1,H_2\}$ without selectors; without ridge, these values are $0.308$ and $0.307$, so the ranking of the two ungated options depends on $\rho$.
With the ideal region indicators $\ind\{Z\ge0\}$ and $\ind\{Z<0\}$ as selectors, the value of the pair is $0.929$ ($0.976$ without ridge), which reaches $92.9\%$ ($97.6\%$ without ridge) of the efficiency bound $V^\ast_1=\Var(X_0)=1$ and is about three times that of $H_4$ at the same cost.
Because every gate of $H_4$ is a function of $Z$, which is independent of $(X_0,Y)$, no gate raises the value of $H_4$ above $0.293$, by part (iii) of \Cref{cor:supp_joint_ridge}.
The mean squared error $\E(Y-H_a)^2$ is $5.51$, $5.52$, $6.51$, $3.25$, and $8.17$ for $a=1,\ldots,5$, so a two-step choice by this criterion acquires $H_4$ and attains at most $0.293$.
The design meets the structure of \Cref{thm:joint} with $K=2$, $\pi_{\max}=1/2$, $v=1$, $\sigma_s=0.2$, $\sigma_g=1.5$, and $\sigma_b=3$, but not its condition $\sigma_b^2>K(v+\sigma_g^2)/(1-\pi_{\max})=13$.
For any fixed gate $g$, $\operatorname{Cov}\{Y,g(Z)H_5\}=0$, because $U_5$ is independent of $(X_0,\varepsilon,Z)$ and has mean zero, so every configuration based on $H_5$ has population value zero.

\par\addvspace{6pt}\noindent\phantomsection\textbf{Results.}\label{supp:empirical_action_comparison}
\Cref{tab:sim_action_selection_rmse,tab:sim_action_selection_ci} report the RMSE and the interval performance of all methods.
Over the comparison methods and the sample sizes, the MSE ratio of GOAL to a comparison method ranges from $0.68$ to $0.90$, and the upper end points of the paired $95\%$ Monte Carlo intervals are at most $0.918$.

\begin{table}[H]
\centering\small
\setlength{\tabcolsep}{8pt}
\caption{RMSE in the five-action experiment at budget 2 over 8,000 repetitions.}
\label{tab:sim_action_selection_rmse}
\begin{tabular}{lccc}
\toprule
Method&$n=200$&$n=500$&$n=1000$\\
\midrule
GOAL&0.085&0.054&0.037\\
Oracle&0.079&0.051&0.035\\
\midrule
Labeled-only&0.100&0.064&0.045\\
PPI++&0.094&0.060&0.042\\
FPPI&0.090&0.058&0.040\\
SADA&0.094&0.060&0.042\\
PPI-MOE&0.095&0.061&0.042\\
MultiPPI&0.092&0.059&0.041\\
\bottomrule
\end{tabular}
\end{table}

\begin{table}[H]
\centering\small
\setlength{\tabcolsep}{8pt}
\caption{Coverage / average length of nominal 95\% intervals in the five-action experiment at budget 2 over 8,000 repetitions.}
\label{tab:sim_action_selection_ci}
\begin{tabular}{lccc}
\toprule
Method&$n=200$&$n=500$&$n=1000$\\
\midrule
GOAL&0.952\,/\,0.337&0.950\,/\,0.207&0.953\,/\,0.145\\
Oracle&0.952\,/\,0.314&0.948\,/\,0.198&0.952\,/\,0.140\\
\midrule
Labeled-only&0.949\,/\,0.392&0.945\,/\,0.248&0.951\,/\,0.175\\
PPI++&0.946\,/\,0.367&0.944\,/\,0.233&0.952\,/\,0.165\\
FPPI&0.949\,/\,0.349&0.946\,/\,0.222&0.950\,/\,0.157\\
SADA&0.948\,/\,0.364&0.942\,/\,0.231&0.953\,/\,0.164\\
PPI-MOE&0.946\,/\,0.367&0.943\,/\,0.233&0.952\,/\,0.165\\
MultiPPI&0.948\,/\,0.358&0.947\,/\,0.227&0.952\,/\,0.161\\
\bottomrule
\end{tabular}
\end{table}

\subsection{A further simulation: logistic regression}
\label{supp:sim_full_logistic}

We also study a logistic regression target, in a setting in which each action is accurate in only one of two contexts.
The protocol is that of \Cref{sec:simulations}.
We generate independent $T\sim\operatorname{Unif}(-1,1)$, $Z$ uniform on $\{-1,1\}$, and $U_1,U_2\sim\operatorname{Unif}(-1,1)$, and set
\begin{equation}
 Y\mid T,Z\sim\operatorname{Bernoulli}\{\mu_0(T)+0.30Z\},\qquad
 \mu_0(T)=\operatorname{expit}(0.4T),\qquad
 \operatorname{expit}(t)=\frac{e^t}{1+e^t}.
\label{eq:sim_logit_dgp}
\end{equation}
The two actions have unit cost and return
\begin{equation}
 H_1=\mu_0(T)+0.30+0.02U_1,\qquad
 H_2=\mu_0(T)-0.30+0.02U_2.
\label{eq:sim_logit_actions}
\end{equation}
Action 1 is thus accurate when $Z=1$ and action 2 when $Z=-1$, and the budget $B=2$ allows both.

The selector of action $a$ has input $Z_a=(\wt\mu_k(T),Z,e_a)$, where $R(T)=(1,T)^{\mathsf T}$ is the regressor vector of the target below, $\wt\mu_k(T)=\operatorname{expit}\{R(T)^{\mathsf T}\wt\theta_k\}$ is the fit of the labeled-only estimate $\wt\theta_k$ on the construction sample, and $e_a=H_a-\wt\mu_k(T)$.
On the construction sample, a ridge regression of $(Y-H_a)^2$ on
\[
b_a(Z_a)=(\wt\mu_k(T),\wt\mu_k(T)^2,Z,Z\wt\mu_k(T),e_a,e_a^2,Ze_a)^{\mathsf T}
\]
estimates the squared error of the action given $Z_a$, and the gates are those of \Cref{supp:sim_selectors}.
The same $\wt\theta_k$ is the pilot for the feature scales and the empirical inferential values.

The target is the coefficient of the logistic regression of $Y$ on $R(T)$, with $\theta_0=(0,0.4)^{\mathsf T}$, $W=I_2$, and
\[
 \psi_\theta=R(T)\{Y-\operatorname{expit}(R(T)^{\mathsf T}\theta)\},\qquad
 \Gamma_{a,\theta}=R(T)\{H_a-\operatorname{expit}(R(T)^{\mathsf T}\theta)\}.
\]
The regression omits $Z$, and $\theta_0$ remains its population value because $\E\{R(T)Z\}=0$.
GOAL and Oracle use Exact selection \eqref{eq:exact}, and the comparison methods are Labeled-only, PPI++, FPPI, SADA, and PPI-MOE (\Cref{supp:sim_baselines}).
SADA has no accepted root in 15 of the 8,000 repetitions at $n=200$ and in one repetition at $n=500$, and its entries use the other 7,985 and 7,999 repetitions.

\begin{table}[H]
\centering\small
\setlength{\tabcolsep}{8pt}
\caption{RMSE in the logistic regression experiment over 8,000 repetitions.
The SADA entries at $n=200$ and $n=500$ use 7,985 and 7,999 repetitions.}
\label{tab:sim_full_logistic_methods}\label{tab:sim_full_logistic_rmse}
\begin{tabular}{lccc}
\toprule
Method&$n=200$&$n=500$&$n=1000$\\
\midrule
GOAL&0.259&0.157&0.110\\
Oracle&0.246&0.155&0.109\\
\midrule
Labeled-only&0.292&0.184&0.128\\
PPI++&0.292&0.184&0.128\\
FPPI&0.265&0.168&0.118\\
SADA&0.311&0.186&0.129\\
PPI-MOE&0.292&0.184&0.128\\
\bottomrule
\end{tabular}
\end{table}

\Cref{tab:sim_full_logistic_rmse} reports the RMSE of each method, and GOAL is the most accurate of the data-driven methods at every sample size.
Both actions are affordable here, so this experiment again isolates the contribution of the selectors.
SADA combines the same two actions without selectors, whereas the gates of GOAL average 0.90 to 0.94 in the context where an action is accurate and 0.07 to 0.16 in the other.
The RMSE of GOAL approaches that of Oracle as $n$ grows.
Over the comparison methods and the sample sizes, the MSE ratio of GOAL to a comparison method ranges from $0.69$ to $0.96$, and the upper end points of the paired $95\%$ Monte Carlo intervals are at most $0.976$.
\Cref{tab:sim_full_logistic_ci} reports the coverage and average length of the intervals.
GOAL gives the shortest intervals among the data-driven methods, and its coverage is close to the nominal level at every sample size.

\begin{table}[H]
\centering\small
\setlength{\tabcolsep}{8pt}
\caption{Coverage / average length of nominal 95\% intervals in the logistic regression experiment over 8,000 repetitions.
Coverage is for the joint Wald region and length is averaged over the two coefficients.
The SADA entries at $n=200$ and $n=500$ use 7,985 and 7,999 repetitions.}
\label{tab:sim_full_logistic_ci}
\begin{tabular}{lccc}
\toprule
Method&$n=200$&$n=500$&$n=1000$\\
\midrule
GOAL&0.953\,/\,0.687&0.951\,/\,0.419&0.950\,/\,0.294\\
Oracle&0.953\,/\,0.660&0.951\,/\,0.414&0.949\,/\,0.292\\
\midrule
Labeled-only&0.950\,/\,0.775&0.950\,/\,0.486&0.952\,/\,0.343\\
PPI++&0.950\,/\,0.772&0.948\,/\,0.486&0.952\,/\,0.343\\
FPPI&0.952\,/\,0.697&0.947\,/\,0.440&0.946\,/\,0.311\\
SADA&0.947\,/\,0.783&0.950\,/\,0.486&0.951\,/\,0.342\\
PPI-MOE&0.950\,/\,0.773&0.950\,/\,0.486&0.951\,/\,0.343\\
\bottomrule
\end{tabular}
\end{table}

\clearpage
\part{The two applications of the main paper}

\section{COCO protocol}
\label{supp:coco_details}

This section gives the protocol of the COCO application of \Cref{sec:real_coco}, and the selection frequencies, the paired comparisons, and the FPPI diagnostics cited there.

\subsection{Data, detectors, and costs}

The pool is the 5,000 images of the COCO 2017 validation set.
The response counts the person annotations (\texttt{category\_id=1}) with \texttt{iscrowd=0}, so the people in a crowd region (\texttt{iscrowd=1}) are not counted.
Images with no counted person make up $46.14\%$ of the pool, and $4.5\%$ of the images contain a crowd region.
The pool mean is $\theta_M=2.1554$.

The four TorchVision model builders are
\begin{quote}
\small\ttfamily\raggedright
ssdlite320\_mobilenet\_v3\_large;\\
fasterrcnn\_mobilenet\_v3\_large\_fpn;\\
maskrcnn\_resnet50\_fpn;\\
maskrcnn\_resnet50\_fpn\_v2.
\end{quote}
Each uses its \texttt{COCO\_V1} weights.
Inference uses TorchVision 0.26.0 and PyTorch 2.11.0 on one Apple MPS (Metal Performance Shaders) device, with batch size one.
The predicted count of a detector is its number of person detections with score at least $0.5$.
All statistical experiments use the cached detector outputs.
For FPPI, we compute 69 image summaries, namely an $8\times8$ gray thumbnail, the logarithm of one plus the pixel count, the aspect ratio, the gray mean and standard deviation, and the edge density.
Their mean extraction time is $2.106$ ms per image, without file reading and decoding.

The cost of a detector is its mean time over 200 single-image calls, which are two passes over 100 images of the \texttt{train2017} split, made before the detectors are run on the pool.
This split shares no source photograph with the pool.
Each timing covers model preprocessing, inference, postprocessing, and the reduction of the detections to the stored output, and it excludes downloading, model loading, the extraction of the image summaries, and statistical fitting.
The resulting costs in milliseconds, displayed to ten decimal places, are
\[
\begin{aligned}
\kappa_1&=118.0944309966, &\kappa_2&=67.6063789224,\\
\kappa_3&=255.8019345667, &\kappa_4&=293.3553964656.
\end{aligned}
\]
Computations use the stored values at full precision.
Here $a_1,\ldots,a_4$ denote the four detectors in the order listed above.
The three budgets equal the costs of $\{a_1,a_2\}$, $\{a_4\}$, and $\{a_1,a_2,a_3,a_4\}$.

\subsection{Sampling and selectors}

Each repetition randomly permutes the $M=5000$ images of the pool.
The first $n$ positions supply the labeled images and the next $N=3n$ positions supply the unlabeled images, with $n\in\{500,1000\}$.
For GOAL, the five outer folds of each sample are consecutive blocks of these positions.

The output $H_a\ge0$ of detector $a$ is its predicted count, and $H_{a,i}$ is its value for image $i$.
For outer fold $k$ and $q\in\{0.90,0.95\}$, the threshold of \Cref{sec:real_coco} is
\[
\widehat t_{a,k,q}
=Q_q\bigl(\{H_{a,i}:i\in I_k^c\}\bigr),
\]
the empirical quantile, with linear interpolation, of the predicted counts on the labeled training complement.
The responses of these observations are not used.
The gates are
\[
g_{a,k,q}(z)=
\begin{cases}
1, & z=0,\\
\min\{1,\widehat t_{a,k,q}/z\}, & z>0,
\end{cases}
\]
and a gate with $\widehat t_{a,k,q}\le10^{-8}$ is replaced by the constant gate.
The three features of detector $a$ are $H_a$, $\min\{H_a,\widehat t_{a,k,0.90}\}$, and $\min\{H_a,\widehat t_{a,k,0.95}\}$.
The predicted count is not centered before the gate is applied.
The thresholds use the same observations as the empirical values, and \Cref{supp:quantile_gates} shows that this does not change the rate of the value error.

\subsection{Comparison methods and evaluation}

The comparison methods follow \Cref{supp:app_comparators}.
FPPI uses the 69 image summaries as the covariates of its nearest-neighbor regression.
MultiPPI divides the budget among subsets of the four detectors as in \Cref{supp:sim_baselines}.
At the large budget, it runs all four detectors on almost every unlabeled image.
At the small and medium budgets, it runs different subsets on different images.
At the small budget, $51\%$ and $50\%$ of the unlabeled images receive a Mask R-CNN detector at $n=500$ and $n=1000$, and most of the others receive Faster R-CNN alone.
Both Mask R-CNN detectors cost more than this budget, and the mean cost of MultiPPI is $185.7$ ms per image.

The RMSE is computed from the 8,000 estimates of $\theta_M$ at each $n$.
Intervals use the variance of \Cref{supp:app_intervals} with $M=5000$.
No corrected variance is nonpositive, and no repetition is excluded for any method.

\subsection{Which detectors the methods use}
\label{supp:coco_selections}
\noindent\textbf{Which detectors GOAL acquires.}
GOAL rarely acquires SSDLite, and it caps the predicted count of most detectors that it uses.
The following shares are over the 40,000 outer-fold fits of GOAL at each $n$, given for $n=500$ and $n=1000$ in turn.
At the small budget, GOAL acquires Faster R-CNN in every fit and adds SSDLite in $3.1\%$ and $2.4\%$ of the fits, so its mean cost is $71.2$ and $70.4$ ms per image.
It caps the Faster R-CNN count in $97.7\%$ and $99.8\%$ of these fits.
At the medium budget, it acquires one of the two Mask R-CNN detectors alone in $99.7\%$ and more than $99.99\%$ of the fits, which is Mask R-CNN v2 in $80.3\%$ and $90.0\%$ and Mask R-CNN in $19.4\%$ and $10.0\%$.
At the large budget, it acquires Faster R-CNN, Mask R-CNN, and Mask R-CNN v2 without SSDLite in $99.2\%$ and $99.7\%$ of the fits, and its mean cost is $615.7$ and $617.2$ ms per image, below the $734.9$ ms cap.
Over all acquisitions at both sample sizes, GOAL uses the count capped at the 0.95 quantile for $89.4\%$ of the acquired detectors, the count capped at the 0.90 quantile for $2.5\%$, and the raw count for $8.1\%$.
For Faster R-CNN and the two Mask R-CNN detectors, most of the images with the largest predicted counts contain a crowd region.
Among the images whose predicted count exceeds its 0.95 quantile in the pool, $68\%$ contain a crowd region for Faster R-CNN, $77\%$ for Mask R-CNN, $75\%$ for Mask R-CNN v2, and $22\%$ for SSDLite, against $4.5\%$ of all images.

\par\addvspace{6pt}\noindent\textbf{Which detectors the comparison methods use.}
The shares below are over the 8,000 repetitions at each $n$, reported as $n=500$ / $n=1000$.
At the small budget, PPI++ selects Faster R-CNN in every repetition (100\% / 100\%), and SADA selects both SSDLite and Faster R-CNN in nearly every repetition (7,999 / 8,000 of the 8,000 repetitions).
At the medium budget, PPI++ selects Mask R-CNN v2 (45.6\% / 52.4\%), Mask R-CNN (26.5\% / 26.0\%), or Faster R-CNN (27.8\% / 21.6\%); SADA selects Mask R-CNN v2 alone (42.7\% / 48.4\%), SSDLite with Faster R-CNN (32.6\% / 27.6\%), or Mask R-CNN alone (24.7\% / 24.0\%).
Thus both methods fall back to the cheaper detectors in roughly one-fifth to one-third of the repetitions at the medium budget, whereas GOAL almost always acquires a Mask R-CNN detector.
At the large budget, PPI++ makes the same single-detector choices as at the medium budget, while SADA selects all four detectors in nearly every repetition (8,000 / 7,998 of the 8,000 repetitions).

\subsection{Paired comparisons and the bias of FPPI}
\label{supp:coco_comparisons}
\noindent\textbf{Paired comparisons.}
GOAL has the lowest RMSE in all six settings.
Of the 36 paired $95\%$ Monte Carlo intervals for the MSE ratio of GOAL to a comparison method, 35 lie below one.
The exception is MultiPPI at $n=500$ and the small budget, where the ratio is $0.979$ with interval $(0.955,1.002)$.
At $n=1000$ and the small budget, the ratio to MultiPPI is $0.958$ with interval $(0.930,0.986)$.
At the medium and large budgets, the ratio to MultiPPI is between $0.64$ and $0.79$.
The ratios to PPI++ and SADA are between $0.83$ and $0.89$ at the small budget and between $0.54$ and $0.77$ at the other two budgets.
GOAL also has the shortest average interval in all six settings.
The closest interval is that of MultiPPI at $n=500$ and the small budget, with average length $0.321$ against $0.319$ for GOAL.

\par\addvspace{6pt}\noindent\phantomsection\textbf{Bias of FPPI.}
\label{supp:coco_fppi}
FPPI has a bias between $-0.097$ and $-0.087$ people per image over the six settings, and its coverage is between $0.65$ and $0.79$.
The bias arises because its nearest-neighbor fit is in sample on the labeled images and out of sample on the unlabeled images (\Cref{supp:sim_baselines}).
The fit carries little information about the response.
Averaged over the repetitions, its correlation with $Y$ on the unlabeled images is $0.09$ at $n=500$ and $0.10$ at $n=1000$.
On the labeled images, where each image is one of its own 15 neighbors, this correlation is $0.30$ and $0.31$.
FPPI keeps the centered predicted count of a detector where this count has the same sign as the fit minus the labeled mean of $Y$.
This filter keeps $55\%$ to $57\%$ of the labeled images and $51\%$ to $52\%$ of the unlabeled images.
The filtered count then has a larger mean on the labeled images than on the unlabeled images.
For Faster R-CNN, the two means are $0.311$ and $0.160$ at $n=500$, and $0.329$ and $0.185$ at $n=1000$.
The FPPI estimate is the labeled mean of $Y$ plus $\wh\lambda_{a,\mathcal S}$ times the unlabeled mean of the filtered count minus its labeled mean, so with a positive coefficient this difference gives a negative bias.
The filter also removes information.
On the unlabeled images, the correlation with $Y$ is about $0.70$ for the filtered counts of Faster R-CNN and the two Mask R-CNN detectors, against about $0.90$ for their predicted counts.

\clearpage
\section{LUCAS protocol}
\label{supp:lucas_details}

This section gives the protocol of the LUCAS application of \Cref{sec:real_lucas}, its selectors, and the selection frequencies and paired comparisons cited there.
Each repetition draws $n$ labeled sites and $N=3n$ unlabeled sites from the pool without replacement, with $n\in\{500,1000\}$, in the same way as in COCO (\Cref{supp:coco_details}).

\par\addvspace{6pt}\noindent\textbf{Data and covariates.}
The response is $Y=1$ for the LUCAS woodland land-cover class C.
Woodland accounts for 25.04\% of the pool, and sites inside the Natura 2000 network for 9.83\%.
Elevation and slope come from the Copernicus digital elevation model GLO-30, and travel time to cities from the 2015 accessibility map.
Travel time $t$, in hours, enters as $\log(1+t)$.
These three covariates are standardized with constants computed on a separate unlabeled calibration set, the other columns of $R(X)$ are binary or constant, and Spain is the reference country.
This calibration set consists of 1,000 sites of the same survey that are not in the pool, drawn at random within each country, with 284, 280, 194, and 242 sites in Spain, Poland, Sweden, and Italy.
It is used only for these constants, for the costs, and for the constants of the selectors below, and its responses are not used.

\par\addvspace{6pt}\noindent\textbf{Products and costs.}
\Cref{tab:lucas_actions} lists the six products, their outputs, the confidences that their selectors use, and their costs.
MODIS counts the classes $11$--$16$, $21$, and $22$ of its Land Cover Classification System (LCCS1) layer as woodland.
The single-date Dynamic World product (DW single) uses the valid observation nearest the survey date, breaking date ties in favor of the earlier observation.
The annual composite (DW composite) averages the tree probabilities over the valid observations in 2022.
The cost of a product is computed from the number $q_a$ of satellite measurements behind one prediction, which is the number of temporal observations times the number of input bands times the number of pixels, averaged over the calibration set.
MODIS, CGLS, and WorldCover use one pixel per observation, the two Dynamic World products and Esri use a $64\times64$ patch, and Esri is given the same $q_a$ as DW composite.
The cost is $\kappa_a=1+\operatorname{round}\{\log_2(q_a/\min_bq_b)\}$, which gives $(1,2,2,7,13,13)$ in the row order of \Cref{tab:lucas_actions}.
Querying every product on the labeled sites is a separate one-time cost of $38n$.
\begin{table}[H]
\centering\small
\setlength{\tabcolsep}{4pt}
\caption{Satellite products of the LUCAS application: outputs, confidences, and costs.
Product names link to the source documentation.
Here $u_a=\min(H_a/c_a,1)$, and a dash indicates that the product has no confidence $w_a$.}
\label{tab:lucas_actions}
\begin{tabular}{>{\raggedright\arraybackslash}p{0.30\linewidth}>{\raggedright\arraybackslash}p{0.28\linewidth}>{\raggedright\arraybackslash}p{0.27\linewidth}r}
\toprule
Product and year & Output $H_a$ & Confidence $w_a$ & Cost \\
\midrule
\href{https://developers.google.com/earth-engine/datasets/catalog/MODIS_061_MCD12Q1}{MODIS MCD12Q1 v6.1}, 2022 & Woodland indicator & LCCS1 assessment / 100 & 1 \\
\href{https://developers.google.com/earth-engine/datasets/catalog/COPERNICUS_Landcover_100m_Proba-V-C3_Global}{CGLS-LC100 v3.0.1}, 2019 & Tree-cover fraction & $|2u_a-1|$ & 2 \\
\href{https://developers.google.com/earth-engine/datasets/catalog/ESA_WorldCover_v200}{ESA WorldCover v200}, 2021 & Tree-cover indicator & -- & 2 \\
\href{https://developers.google.com/earth-engine/datasets/catalog/GOOGLE_DYNAMICWORLD_V1}{DW single V1}, 2022 & Single-date tree probability & $|2u_a-1|$ & 7 \\
\href{https://developers.google.com/earth-engine/datasets/catalog/GOOGLE_DYNAMICWORLD_V1}{DW composite V1}, 2022 & Annual mean tree probability & $|2u_a-1|$ & 13 \\
\href{https://planetarycomputer.microsoft.com/dataset/io-lulc-annual-v02}{Esri annual v02}, 2022 & Tree-class indicator & -- & 13 \\
\bottomrule
\end{tabular}
\end{table}

\par\addvspace{6pt}\noindent\phantomsection\textbf{Selectors.}\label{supp:lucas_selectors}
Every product has the constant gate.
A product with a confidence $w_a\in[0,1]$ also has the gates $g(w)=w$, $g(w)=w^2$, and $g(w)=(1+w^2)/2$.
The first two give little weight to the sites where the product is unsure.
The third is the average of the constant gate and $w^2$, so it stays between one half and one, because an unsure prediction still carries information.
For MODIS, $w_a$ is the confidence that the product reports for its LCCS1 class, divided by 100.
The woodland indicator of MODIS is derived from this class.
CGLS and the two Dynamic World products have a continuous output and report no confidence for it.
The probability that CGLS reports refers to the class of its discrete map and not to its tree-cover fraction, so we do not use it.
A continuous output is a firm prediction near either end of its range and an unsure one near the middle, so we set
\[
w_a=|2u_a-1|,\qquad u_a=\min(H_a/c_a,1),
\]
where $c_a$ is the largest output of the product on the 1,000 calibration sites.
The three continuous outputs span different ranges on the calibration sites, so we divide each output by $c_a$ and cap the result at one.
On this scale, $w_a$ equals one at $H_a=0$ and at $H_a\ge c_a$, and equals zero at $H_a=c_a/2$.
The constants are $c_a=1$ for CGLS, $0.772$ for DW single, and $0.739$ for DW composite.

MODIS, WorldCover, and Esri return a binary output, which records only whether the land-cover class $C_a$ that the product assigns to the site is a woodland class.
This binary output need not be equally reliable in every class.
Each common class therefore has one gate, which is zero at the sites where $C_a$ equals that class and one elsewhere.
With it, GOAL can leave the product unused in that class.
A class is common if the product assigns it to at least $1\%$ of the 1,000 calibration sites.
For MODIS these are the LCCS1 classes 11, 14, 15, 21, 22, 31, and 43, which are the evergreen needleleaf, deciduous broadleaf, and mixed broadleaf and needleleaf forests, the open and sparse forests, dense herbaceous cover, and sparse shrublands.
For WorldCover they are the classes 10, 20, 30, 40, and 50, which are tree cover, shrubland, grassland, cropland, and built-up.
For Esri they are the classes 2, 5, 7, and 11, which are trees, crops, built area, and rangeland.
In the general notation of \Cref{sec:method}, the selector input $Z_a$ is $w_a$ for CGLS and the two Dynamic World products, $C_a$ for WorldCover and Esri, and $(w_a,C_a)$ for MODIS.
A class gate sets the feature $g_a(Z_a)\Gamma_{a,\theta}$ of the product to zero at the sites of the class.
These sites remain in both samples, and the other products are still used there.
MODIS thus has 11 gates, CGLS 4, WorldCover 6, DW single 4, DW composite 4, and Esri 5, which gives 34 configurations.
No gate uses the responses.

\par\addvspace{6pt}\noindent\textbf{Estimation details.}
A missing MODIS confidence is set to zero, which occurs at 44 sites of the pool.
For each method, we estimate the covariance of the labeled scores and the Jacobian of the method at its final estimate.
Labeled-only, GOAL, SADA, and PPI-MOE use the labeled Hessian, and PPI++ and FPPI use the Hessian of \texttt{ppi\_py} described in \Cref{supp:sim_baselines}.
The finite-pool correction of \Cref{cor:finite_pool} uses the same Jacobian.
With $\wh A$ this Jacobian, the variance of the Natura 2000 coefficient is reduced by $M^{-1}[\wh A^{-1}\wh S_\psi\wh A^{-\mathsf T}]_{\rm NN}$, where the subscript denotes the diagonal entry of that coefficient, $\wh S_\psi$ is the centered covariance of the labeled scores with divisor $n-1$, and $M=57{,}838$ is the pool size.
No corrected variance is nonpositive, and every method has 8,000 accepted roots in every setting.

\par\addvspace{6pt}\noindent\textbf{Comparison methods.}
The comparison methods follow the logistic-regression formulas of \Cref{supp:sim_baselines} with the weight $W=I_8$, which SADA and PPI-MOE use in their subset criteria.
In the PPI++ power and the FPPI coefficient, this weight enters as $\wh A_L^{-\mathsf T}I_8\wh A_L^{-1}$.
The SADA matrix weights and the PPI-MOE mixture coefficients do not depend on it.
FPPI uses its 15-nearest-neighbor fit on the seven regressors other than the intercept and on the longitude and latitude of the site.

\par\addvspace{6pt}\noindent\textbf{Which products GOAL acquires.}
GOAL acquires almost the same products at $B=13$ as at $B=12$ and rarely moves to an expensive product, and it adds both expensive products in most fits at $B=38$.
The following shares are over the 40,000 outer-fold fits of GOAL at each $n$, given for $n=500$ and $n=1000$ in turn.
At $B=12$, GOAL acquires WorldCover and DW single in $99.9\%$ and $100\%$ of the fits, CGLS in $86.0\%$ and $96.8\%$, and MODIS in $58.4\%$ and $62.3\%$.
At $B=13$, it acquires WorldCover and DW single in $98.4\%$ and $99.9\%$ of the fits, CGLS in $84.7\%$ and $96.6\%$, and MODIS in $57.3\%$ and $61.8\%$.
It acquires an expensive product in 622 and 45 of these fits, which is DW composite in 506 and 43 and Esri in 116 and 2.
At $B=38$, it acquires both expensive products in $76.1\%$ and $91.9\%$ of the fits.
At this budget it acquires DW composite in $98.0\%$ and more than $99.9\%$ of the fits, Esri in $77.9\%$ and $91.9\%$, WorldCover in at least $99.8\%$, DW single in $94.9\%$ and $99.5\%$, CGLS in $78.4\%$ and $87.4\%$, and MODIS in $64.1\%$ and $69.9\%$.

\par\addvspace{6pt}\noindent\textbf{Which products PPI++ and SADA use.}
PPI++ moves to a product of cost 13 in about half of the repetitions once the budget allows it, whereas SADA keeps the four cheaper products at $B=13$ in almost every repetition.
The shares are over the 8,000 repetitions at each $n$, again for $n=500$ and $n=1000$ in turn.
PPI++ uses one product in each repetition.
At $B=12$ this is DW single in $61.1\%$ and $70.1\%$ of the repetitions and WorldCover in most of the others.
At $B=13$ and $B=38$ it is DW composite or Esri in $48.5\%$ and $56.1\%$ of the repetitions.
SADA uses the four cheaper products together in every repetition at $B=12$ and in all but 17 and 2 repetitions at $B=13$, and it uses all six products in 7,988 and 8,000 repetitions at $B=38$.

\par\addvspace{6pt}\noindent\phantomsection\textbf{Which selectors GOAL uses.}\label{supp:lucas_selectors_used}
The following shares are over the fits at $B=12$ in which GOAL acquires the product, given for $n=500$ and $n=1000$ in turn.
For WorldCover, GOAL uses the gate that is zero at the sites of the shrubland class in $61.0\%$ and $67.3\%$ of these fits, and the constant gate in $27.1\%$ and $24.8\%$.
For DW single, it uses a nonconstant gate in $72.6\%$ and $76.1\%$ of these fits, which is $(1+w^2)/2$ in $31.4\%$ and $48.6\%$, $w^2$ in $24.3\%$ and $13.4\%$, and $w$ in $16.9\%$ and $14.2\%$.
For CGLS, it uses a nonconstant gate in $61.9\%$ and $62.1\%$ of these fits.
For MODIS, it uses a class gate in $95.8\%$ and $96.6\%$ of these fits, most often that of the evergreen needleleaf forests ($26.9\%$ and $43.1\%$) or that of the sparse forests ($27.5\%$ and $17.7\%$).
At $B=38$, GOAL uses a nonconstant gate for DW composite in $80.3\%$ and $86.5\%$ of the fits that acquire it, and a class gate for Esri in $82.4\%$ and $80.7\%$.
These are shares of fits and not of sites, since a class gate is zero only at the sites that the product assigns to the class.

\par\addvspace{6pt}\noindent\phantomsection\textbf{Paired comparisons and intervals.}\label{supp:lucas_comparisons}
GOAL has the lowest RMSE in all six settings, and all 30 paired $95\%$ Monte Carlo intervals for the MSE ratio of GOAL to a comparison method lie below one.
The closest comparison method is PPI++ at $n=500$, with ratios $0.943$, $0.968$, and $0.939$ at $B=12$, $13$, and $38$, and SADA at $n=1000$, with ratios $0.976$, $0.977$, and $0.955$.
The largest upper end point of the 30 intervals is $0.989$.
Over the six settings, the ratio of GOAL to SADA is between $0.88$ and $0.98$.
SADA has the shortest intervals in all six settings, but their coverage is between $0.919$ and $0.939$.
Because SADA fits unconstrained multi-product matrix weights on all $n$ labeled sites without cross-fitting or regularization and evaluates its variance on the same labeled sample, in-sample overfitting causes its plug-in variance to underestimate finite-sample uncertainty, most noticeably at $n=500$ and $B=38$ when all six products enter.
The coverage of FPPI is between $0.935$ and $0.943$, and that of GOAL is between $0.951$ and $0.956$.
The coverage of Labeled-only, PPI++, and PPI-MOE is at least $0.950$, and among these three methods and GOAL, GOAL has the shortest intervals in five settings.
At $n=500$ and $B=13$, the average length is $1.347$ for PPI++ and $1.356$ for GOAL, a difference of $0.6\%$.


\begingroup
\small
\begin{thebibliography}{99}
\addcontentsline{toc}{section}{References}

\bibitem[Angelopoulos et~al.(2023)]{angelopoulos2023ppi}
Angelopoulos, A. N., Bates, S., Fannjiang, C., Jordan, M. I., and Zrnic, T. (2023).
Prediction-powered inference. \textit{Science} \textbf{382}, 669--674.

\bibitem[Angelopoulos et~al.(2026)]{angelopoulos2023ppiplus}
Angelopoulos, A. N., Duchi, J. C., and Zrnic, T. (2026).
PPI++: Efficient prediction-powered inference.
\textit{The Annals of Applied Statistics} \textbf{20}(3), 2235--2252.

\bibitem[Angelopoulos et~al.(2025)]{angelopoulos2025costoptimal}
Angelopoulos, A. N., Eisenstein, J., Berant, J., Agarwal, A., and Fisch, A. (2025).
Cost-optimal active AI model evaluation. \textit{arXiv:2506.07949}.

\bibitem[Brawand et~al.(2026)]{brawand2026amppi}
Brawand, N., Leclerc, N., Ngo, A., Peterson, M., Vishwanath, S., Alhussein, L., and Wellner, B. (2026).
Active multiple-prediction-powered inference. \textit{arXiv:2605.08429}.

\bibitem[Chakrabortty and Cai(2018)]{chakrabortty2018semisupervised}
Chakrabortty, A. and Cai, T. (2018).
Efficient and adaptive linear regression in semi-supervised settings.
\textit{Annals of Statistics} \textbf{46}, 1541--1572.

\bibitem[Chen et~al.(2025)]{chen2025surrogate}
Chen, J., Wang, H., Lumley, T., Dai, X., and Chen, Y. (2025).
Surrogate-powered inference: Regularization and adaptivity.
\textit{arXiv:2512.21826}.

\bibitem[Cowen-Breen et~al.(2026)]{cowenbreen2026multiprediction}
Cowen-Breen, C., Agarwal, A., Bates, S., Cohen, W. W., Eisenstein, J., Globerson, A., and Fisch, A. (2026).
Multiple-prediction-powered inference. In \textit{International Conference on Learning Representations}, 132989--133033.

\bibitem[European Environment Agency(n.d.)]{eeanatura2022}
European Environment Agency (n.d.).
Natura 2000 (vector), version 2022 [dataset].
\url{https://sdi.eea.europa.eu/catalogue/srv/api/records/95e717d4-81dc-415d-a8f0-fecdf7e686b0}.

\bibitem[Eurostat(n.d.)]{eurostatlucas}
Eurostat (n.d.).
LUCAS: Land use and coverage area frame survey, 2022 microdata.
\url{https://ec.europa.eu/eurostat/web/lucas/information-data}.

\bibitem[Eyre and Madras(2025)]{eyre2025ridge}
Eyre, B. and Madras, D. (2025).
Regression for the mean: Auto-evaluation and inference with few labels through post-hoc regression.
In \textit{Proceedings of the 42nd International Conference on Machine Learning}, PMLR \textbf{267}, 15596--15612.

\bibitem[Fisch et~al.(2024)]{fisch2024stratified}
Fisch, A., Maynez, J., Hofer, R. A., Dhingra, B., Globerson, A., and Cohen, W. W. (2024).
Stratified prediction-powered inference for effective hybrid evaluation of language models.
\textit{Advances in Neural Information Processing Systems} \textbf{37}, 111489--111514.

\bibitem[Gan et~al.(2024)]{gan2024pdc}
Gan, F., Liang, W., and Zou, C. (2024).
Prediction de-correlated inference: A safe approach for post-prediction inference.
\textit{Australian \& New Zealand Journal of Statistics} \textbf{66}, 417--440.

\bibitem[Gilardi et~al.(2023)]{gilardi2023annotation}
Gilardi, F., Alizadeh, M., and Kubli, M. (2023).
ChatGPT outperforms crowd workers for text-annotation tasks.
\textit{Proceedings of the National Academy of Sciences} \textbf{120},
e2305016120.

\bibitem[Gorodetsky et~al.(2020)]{gorodetsky2020control}
Gorodetsky, A. A., Geraci, G., Eldred, M. S., and Jakeman, J. D. (2020).
A generalized approximate control variate framework for multifidelity uncertainty quantification.
\textit{Journal of Computational Physics} \textbf{408}, 109257.

\bibitem[Gu et~al.(2026)]{gu2026moe}
Gu, Y., Kong, L., and Xia, D. (2026).
Prediction-powered inference by mixture of experts. \textit{arXiv:2604.27892}.

\bibitem[Jakubik et~al.(2023)]{jakubik2023geospatial}
Jakubik, J., Roy, S., Phillips, C. E., Fraccaro, P., Godwin, D., Zadrozny, B.,
et~al. (2023).
Foundation models for generalist geospatial artificial intelligence.
\textit{arXiv:2310.18660}.

\bibitem[Ji et~al.(2026)]{ji2025reppi}
Ji, W., Lei, L., and Zrnic, T. (2026).
Predictions as surrogates: Revisiting surrogate outcomes in the age of AI.
\textit{Biometrika}, asag053.

\bibitem[Khuller et~al.(1999)]{khuller1999budgeted}
Khuller, S., Moss, A., and Naor, J. (1999).
The budgeted maximum coverage problem.
\textit{Information Processing Letters} \textbf{70}, 39--45.

\bibitem[Kluger and Bates(2026)]{kluger2026multiwave}
Kluger, D. M. and Bates, S. (2026).
M-estimation under two-phase multiwave sampling with applications to prediction-powered inference.
\textit{arXiv:2602.16933}.

\bibitem[Lee and Kim(2026)]{lee2026optimality}
Lee, S. Y. and Kim, J. K. (2026).
Statistical optimality of prediction-powered inference.
\textit{arXiv:2606.08730}.

\bibitem[Leskovec et~al.(2007)]{leskovec2007cost}
Leskovec, J., Krause, A., Guestrin, C., Faloutsos, C., VanBriesen, J., and Glance, N. (2007).
Cost-effective outbreak detection in networks.
In \textit{Proceedings of the 13th ACM SIGKDD International Conference on Knowledge Discovery and Data Mining}, 420--429.

\bibitem[Li et~al.(2025)]{li2025robustasi}
Li, P., Zrnic, T., and Cand\`es, E. J. (2025).
Robust sampling for active statistical inference.
\textit{Advances in Neural Information Processing Systems} \textbf{38}.

\bibitem[Li and Ding(2017)]{li2017finite}
Li, X. and Ding, P. (2017).
General forms of finite population central limit theorems with applications
to causal inference. \textit{Journal of the American Statistical Association}
\textbf{112}, 1759--1769.

\bibitem[Lin et~al.(2014)]{lin2014coco}
Lin, T.-Y., Maire, M., Belongie, S., et~al. (2014).
Microsoft COCO: Common Objects in Context.
\emph{Computer Vision--ECCV 2014}, 740--755.
\url{https://doi.org/10.1007/978-3-319-10602-1_48}.

\bibitem[Ma and Cand\`es(2026)]{ma2026opal}
Ma, V. L. and Cand\`es, E. J. (2026).
Optimized labeling resource allocation for prediction-assisted inference via OPAL.
\textit{arXiv:2606.03211}.

\bibitem[Mallows(1973)]{mallows1973}
Mallows, C. L. (1973).
Some comments on $C_P$.
\textit{Technometrics} \textbf{15}, 661--675.

\bibitem[Marks-Anglin et~al.(2025)]{marksanglin2025sampling}
Marks-Anglin, A., Chen, J., Luo, C., Hubbard, R., and Chen, Y. (2025).
Optimal surrogate-assisted sampling for cost-efficient validation of electronic health record outcomes.
\textit{Statistics in Medicine} \textbf{44}(10--12), e70095.

\bibitem[Miao et~al.(2025)]{miao2025pspa}
Miao, J., Miao, X., Wu, Y., Zhao, J., and Lu, Q. (2025).
Assumption-lean and data-adaptive post-prediction inference.
\textit{Journal of Machine Learning Research} \textbf{26}(179), 1--31.

\bibitem[Motwani and Witten(2023)]{motwani2023revisiting}
Motwani, K. and Witten, D. (2023).
Revisiting inference after prediction. \textit{Journal of Machine Learning
Research} \textbf{24}(394), 1--18.

\bibitem[Norouzzadeh et~al.(2018)]{norouzzadeh2018camera}
Norouzzadeh, M. S., Nguyen, A., Kosmala, M., Swanson, A., Palmer, M. S., Packer, C., and Clune, J. (2018).
Automatically identifying, counting, and describing wild animals in camera-trap images with deep learning.
\textit{Proceedings of the National Academy of Sciences} \textbf{115}, E5716--E5725.

\bibitem[Peherstorfer et~al.(2016)]{peherstorfer2016multifidelity}
Peherstorfer, B., Willcox, K., and Gunzburger, M. (2016).
Optimal model management for multifidelity Monte Carlo estimation.
\textit{SIAM Journal on Scientific Computing} \textbf{38}(5), A3163--A3194.

\bibitem[Robins et~al.(1994)]{robins1994estimation}
Robins, J. M., Rotnitzky, A., and Zhao, L. P. (1994).
Estimation of regression coefficients when some regressors are not always
observed. \textit{Journal of the American Statistical Association}
\textbf{89}, 846--866.

\bibitem[S\"arndal et~al.(1992)]{sarndal1992modelassisted}
S\"arndal, C.-E., Swensson, B., and Wretman, J. (1992).
\textit{Model Assisted Survey Sampling}. Springer.

\bibitem[Shan et~al.(2026)]{shan2026sada}
Shan, J., Chen, Z., Dong, Y., Wang, Y., and Zhao, J. (2026).
SADA: Safe and adaptive aggregation of multiple black-box predictions in semi-supervised learning.
\textit{The Annals of Applied Statistics}, to appear.

\bibitem[Song et~al.(2024)]{song2024mestimation}
Song, S., Lin, Y., and Zhou, Y. (2024).
A general M-estimation theory in semi-supervised framework.
\textit{Journal of the American Statistical Association} \textbf{119},
1065--1075.

\bibitem[Wang et~al.(2020)]{wang2020correcting}
Wang, S., McCormick, T. H., and Leek, J. T. (2020).
Methods for correcting inference based on outcomes predicted by machine
learning. \textit{Proceedings of the National Academy of Sciences}
\textbf{117}, 30266--30275.

\bibitem[Xu and Sun(2026)]{xu2026fppi}
Xu, S. and Sun, W. W. (2026).
Do more predictions improve statistical inference? Filtered prediction-powered inference.
\textit{arXiv:2602.10464}.

\bibitem[Xu et~al.(2025)]{xu2025unified}
Xu, Z., Witten, D., and Shojaie, A. (2025).
A unified framework for semiparametrically efficient semi-supervised learning.
\textit{arXiv:2502.17741}.

\bibitem[Zhang et~al.(2019)]{zhang2019semisupervised}
Zhang, A., Brown, L. D., and Cai, T. T. (2019).
Semi-supervised inference: General theory and estimation of means.
\textit{Annals of Statistics} \textbf{47}, 2538--2566.

\bibitem[Zrnic and Cand\`es(2024a)]{zrnic2024active}
Zrnic, T. and Cand\`es, E. J. (2024a).
Active statistical inference. In \textit{Proceedings of the 41st International Conference on Machine Learning}, \textbf{235}, 62993--63010.

\bibitem[Zrnic and Cand\`es(2024b)]{zrnic2024crossppi}
Zrnic, T. and Cand\`es, E. J. (2024b).
Cross-prediction-powered inference. \textit{Proceedings of the National
Academy of Sciences} \textbf{121}, e2322083121.

\end{thebibliography}
\endgroup
\end{document}